%% file: main.tex
\input{style}
\input{macros}
\hypersetup{pdftitle={Polynomial-Time Continuous Updates for Global Nash Convergence in Finite Games},pdfauthor={Qinyou Wang},pdfsubject={Native and one-circle Nash point-convergent dynamics with explicit local computation models},pdfkeywords={Nash equilibrium, finite games, polynomial-time updates, PPAD, FIXP, computable analysis, piecewise affine dynamics, auxiliary state, point convergence},bookmarksnumbered=true,bookmarksdepth=2}
\title{Polynomial-Time Continuous Updates\\for Global Nash Convergence in Finite Games}
\author{Qinyou Wang}
\date{}
\begin{document}
\maketitle
\begin{abstract}
Given a rational bimatrix game, we construct in polynomial time a
polynomial-size circuit for a continuous rational piecewise-affine update
on its original mixed-strategy space. From every real initial profile,
the iterates converge to a Nash equilibrium that may depend on that
profile. The same update admits exact evaluation at rational inputs in
time polynomial in the game and query lengths, and real-oracle evaluation
to absolute error $2^{-p}$ in time polynomial in the game length and $p$.
Suppose that in every rational $n\times n$ bimatrix game with payoffs in $[0,1]$,
the update reaches an additive $1/n$-Nash equilibrium from some pure
initial profile within a number of steps polynomial in the game length.
Then $\PPAD\subseteq\FP$.

For finite normal-form games with explicitly listed rational payoffs,
adjoining one fixed polygonal circle permits polynomial-time compilation
with both evaluation guarantees. From every real augmented initial state, the strategy
converges to a Nash equilibrium and the circle coordinate also converges.
On the original strategy space we give two further all-game constructions.
One admits polynomial-time absolute-precision evaluation. The other has
finite total variation along every orbit and admits exact rational
evaluation in time polynomial in the game and current query lengths.
Under this exact-query interpretation of local tractability for these
games, the implication conjectured by Biggar,
Papadimitriou and Piliouras is equivalent to $\PPAD\subseteq\FP$.
\end{abstract}
\input{sections/introduction}
\input{sections/foundations}
\input{sections/proof_overview}
\input{sections/universal_approx}
\input{sections/universal_rational}
\input{sections/bimatrix}
\input{sections/auxiliary_circle}
\input{sections/representation_limits}
\input{sections/bpp_conclusions}
\FloatBarrier
\appendix
\input{sections/weighted_recovery}
\input{sections/masked_recovery}

\input{sections/cyclic_descent}
\input{sections/boundaries}
\FloatBarrier
\phantomsection
\addcontentsline{toc}{section}{References}
\input{references}

\end{document}

%% file: style.tex
\documentclass[11pt,letterpaper]{article}
\usepackage[left=0.88in,right=0.88in,top=0.80in,bottom=0.74in,footskip=24pt]{geometry}
\usepackage[T1]{fontenc}
\usepackage[utf8]{inputenc}
\usepackage[dvipsnames]{xcolor}
\IfFileExists{newtxtext.sty}{\usepackage{newtxtext}}{\usepackage{times}}
\usepackage{amsmath,amssymb,amsthm,mathtools}
\IfFileExists{newtxmath.sty}{\usepackage{newtxmath}}{\usepackage{txfonts}}
\usepackage[scaled=0.92]{helvet}
\DeclareMathAlphabet{\mathsf}{OT1}{phv}{m}{n}
\SetMathAlphabet{\mathsf}{bold}{OT1}{phv}{b}{n}
\usepackage{bm,mathrsfs}
\DeclareFontFamily{U}{rsfs}{}
\DeclareFontShape{U}{rsfs}{m}{n}{<-6>rsfs5<6-8>rsfs7<8->rsfs10}{}
\usepackage{booktabs,tabularx,array,longtable}
\usepackage{microtype,graphicx}
\usepackage{tikz}
\usetikzlibrary{arrows.meta,calc,positioning}
\usepackage{pgfplots}
\pgfplotsset{compat=1.18}
\definecolor{pSevenInk}{HTML}{24343B}
\definecolor{pSevenBlue}{HTML}{285877}
\definecolor{pSevenTeal}{HTML}{087569}
\definecolor{pSevenGray}{HTML}{78838A}
\usepackage{placeins,float,needspace}
\usepackage[shortlabels]{enumitem}
\usepackage{titlesec,etoolbox}
\usepackage[font=small,labelfont=bf,labelsep=period]{caption}
\usepackage[numbers,sort&compress]{natbib}
\usepackage{xurl}
\usepackage[hidelinks,breaklinks=true]{hyperref}
\hypersetup{pdfdisplaydoctitle=true}
\numberwithin{equation}{section}
\titleformat{\section}{\normalfont\fontsize{12}{14}\selectfont\bfseries}{\thesection}{0.75em}{}
\titleformat{\subsection}{\normalfont\normalsize\bfseries}{\thesubsection}{0.75em}{}
\titleformat{\subsubsection}{\normalfont\normalsize\itshape}{\thesubsubsection}{0.75em}{}
\titlespacing*{\section}{0pt}{2.0ex plus .4ex minus .2ex}{0.8ex plus .2ex}
\titlespacing*{\subsection}{0pt}{1.6ex plus .3ex minus .2ex}{0.6ex plus .2ex}
\titlespacing*{\subsubsection}{0pt}{1.3ex plus .3ex minus .2ex}{0.5ex plus .2ex}
\titlespacing*{\paragraph}{0pt}{1.4ex plus .2ex}{0.75em}
\makeatletter
\renewcommand{\@maketitle}{%
  \begin{center}
    {\fontsize{19}{22}\selectfont\bfseries\@title\par}
    \vskip 12pt
    {\normalsize\@author\par}
  \end{center}\vskip 9pt}
\makeatother
\setlist{nosep,leftmargin=*}
\newcolumntype{Y}{>{\raggedright\arraybackslash}X}
\newcolumntype{L}[1]{>{\raggedright\arraybackslash}p{#1}}
\allowdisplaybreaks[1]
\newtheorem{theorem}{Theorem}[section]
\newtheorem{proposition}[theorem]{Proposition}
\newtheorem{lemma}[theorem]{Lemma}
\newtheorem{corollary}[theorem]{Corollary}

\theoremstyle{definition}
\newtheorem{definition}[theorem]{Definition}
\newtheorem{example}[theorem]{Example}
\theoremstyle{remark}

\newcommand{\protectenv}[1]{\AtBeginEnvironment{#1}{\Needspace{3\baselineskip}}}
\forcsvlist{\protectenv}{theorem,proposition,lemma,corollary,counterexample,definition,example,remark}

%% file: macros.tex
\newcommand{\NE}{\operatorname{NE}}
\newcommand{\Fix}{\operatorname{Fix}}

\newcommand{\aff}{\operatorname{aff}}
\newcommand{\argmin}{\operatorname*{arg\,min}}
\newcommand{\R}{\mathbb R}
\newcommand{\Q}{\mathbb Q}

\newcommand{\FP}{\mathsf{FP}}
\newcommand{\PPAD}{\mathsf{PPAD}}

\newcommand{\Aap}{A_{\mathrm{approx}}}
\newcommand{\Arat}{A_{\mathrm{rat}}}
\newcommand{\Aboth}{A_{\mathrm{both}}}
\newcommand{\Acirc}{A_{\mathrm{circ}}}
\newcommand{\Aaux}{A_{\mathrm{aux},1}}
\newcommand{\Aloc}{A_{\mathrm{loc}}}

\newcommand{\clip}{\operatorname{clip}}

\newcommand{\padfigurebounds}[1][3pt]{%
  \path ([xshift=-#1]current bounding box.west)
        ([xshift=2pt]current bounding box.east);%
}

%% file: sections/introduction.tex
\section{Introduction}
\label{sec:introduction}

How much computation does one step of a globally convergent game
dynamic require? We consider a deterministic continuous update that may
read the complete rational payoff table. The state consists of the
players' mixed strategies, possibly augmented by one auxiliary phase.
From each real initial state the strategy must converge to a Nash
equilibrium, which may depend on that state. This includes boundary
starts and games with continua of equilibria.

\subsection{The four results and their representations}

\begin{table}[htbp]
\centering\small
\begin{tabularx}{\linewidth}{@{}L{.20\linewidth}L{.17\linewidth}L{.16\linewidth}Y@{}}
\toprule
Result & Games & Persistent space & Uniform local guarantee\\
\midrule
Theorem~\ref{thm:universal-approx} & All finite rational & $X_G$ & Polynomial absolute-precision evaluation and a finite exact circuit for each fixed game.\\[4pt]
Theorem~\ref{thm:universal-rational} & All finite rational & $X_G$ & Polynomial exact rational evaluation in game length plus current query length.\\[4pt]
Theorem~\ref{thm:compact-bimatrix} & All rational bimatrix & $X_G$ & Polynomial-time compilation of a rational PL map with both evaluators.\\[4pt]
Theorem~\ref{thm:one-circle-all} & All finite rational & $X_G\times S$ & Polynomial-time compilation of a map with both evaluators on the augmented space.\\
\bottomrule
\end{tabularx}
\caption{For every real initial state in the indicated space, the strategy converges to a Nash equilibrium. In the last row the auxiliary phase also converges.}
\label{tab:main-results}
\end{table}

For every fixed bound $D_{\rm fix}$ on the intrinsic dimension
$D=\sum_i(|A_i|-1)$ of the strategy space, a polynomial-time compiler
produces a polynomial-size circuit on $X_G$ with both evaluation
guarantees whenever $D\le D_{\rm fix}$
(Lemma~\ref{circle:lem-fixed-dimension}). Whether such a compiler exists
on $X_G$ for arbitrary finite rational games remains open.
The first two constructions in Table~\ref{tab:main-results} also admit
convergent displacement flows.

The central compact result is a native bimatrix compiler
(Theorem~\ref{thm:compact-bimatrix}). In polynomial time it constructs
a rational piecewise-affine successor on the original strategy space.
Every real orbit converges to a Nash equilibrium. The same circuit
supports both exact rational queries, with the current query length
charged, and real-oracle queries to requested absolute precision.
When one player has at least five actions, four coordinates in that
player's strategy simplex carry a finite computation. A local recognizer
identifies rational target representatives, an acyclic cone carrier
handles every real computational state, and a moving computational
window releases these coordinates into their equilibrium values.
If the Nash set is finite, every Nash profile is fixed.

For arbitrary player counts we prove an augmented compact theorem
(Theorem~\ref{thm:one-circle-all}). One fixed polygonal circle suffices
in addition to the original strategy profile. Existing probabilities
provide distributed registers. During output, a probability becomes
the clock and the circle becomes the output stack. A finite bridge
and a four-pulse protocol restore the last borrowed probability.
A bound on the cumulative excess over the fiber minimum controls
phase advance during convex refinement. An orbit
captured on the refinement plateau converges by Fej\'er monotonicity.
At the stopping interval, a semialgebraic descent argument gives
point convergence. Both the strategy and the circle have point limits
from every real augmented initial state.

Two further theorems treat all finite games on their native strategy
spaces. Theorem~\ref{thm:universal-approx} gives
one all-game family with uniform polynomial-time absolute-precision
evaluation. A computation-dependent small displacement hides unfinished
algebraic preprocessing below the requested resolution. Theorem~
\ref{thm:universal-rational} gives a different all-game family with
uniform polynomial-time exact rational evaluation. Short rational
queries receive locally prescribed updates, while sufficiently long
queries pay for the finite algebraic data. An explicit simultaneous
clearance lemma and a closed-box routing argument show that every
real orbit of this second family has finite total variation.
Consequently, for normal-form games with explicitly listed rational payoffs
and exact rational displacement queries charged by game and query length,
Conjecture~5.1 of Biggar, Papadimitriou and Piliouras~\cite{bpp}
is equivalent to $\PPAD\subseteq\FP$. Under $\PPAD\not\subseteq\FP$
this interpretation of the implication is false. Sections~\ref{sec:foundations}
and~\ref{sec:discussion} specify the convergence clauses and compare
this interpretation with bounded-encoding, finite-arrival hypotheses.

\subsection{What the constructions add to existing tools}
Ko and Friedman relate the complexity of evaluating a real function to
the difficulty of finding its roots~\cite{ko}. Simulating a machine
with a low-dimensional map and encoding a long computation in its orbit
are classical constructions~\cite{moore,kcg,bbkt}. Trajectory length
also gives a measure of computation independent of a particular time
parametrization~\cite{bgp}. In the two universal native constructions
here, the quantitative issue is where the cost of obtaining algebraic
equilibrium data enters an evaluation. The respective resources are
the requested precision and the length of the current rational input.

Bimatrix Nash search is PPAD-complete~\cite{cdt}. Exact multiplayer
equilibrium search leads to FIXP, and Linear-FIXP corresponds to
PPAD~\cite{ey}. Geometric reductions encode End-of-Line paths in
a Brouwer function so that a fixed point reveals a solution~\cite{dgp}.
The compiler here must also bring every real orbit to an endpoint,
including orbits started between encoded configurations, and restore
the borrowed probabilities to a Nash profile. The cone and the
moving window perform these two operations. Query lower bounds for
Brouwer fixed points concern oracle access to a map~\cite{hpv}.
Proposition~\ref{prop:orbit-hitting-barrier} instead bounds the number
of updates of an explicitly available circuit. It applies even if one
may choose the best pure start for each game.

Govindan and Wilson trace a continuation path to a Nash
equilibrium~\cite{gw}; the compiler supplies an autonomous update on
a specified state space for every initial profile. Exponential
Lemke--Howson paths~\cite{svs} and complexity results for the equilibria
selected by particular algorithms~\cite{gps} motivate the separate
hitting-time and selection questions in Section~\ref{sec:representation-limits}.
Uncoupled learning restricts the payoff information available to each
player~\cite{hart03,hart06,germano,toonsi23}. Our compiler reads the
entire payoff table when constructing the joint rule. In the compact
constructions, strategy coordinates can store intermediate values at
profiles where a player has a profitable deviation.

The obstruction of Milionis, Papadimitriou, Piliouras and Spendlove
uses a degenerate $3\times3$ game whose Nash set is a circle. Their
published theorem combines Nash stationarity with a strict Lyapunov
function constant on each connected Nash component~\cite{mpps}; their
earlier formulation uses chain recurrence~\cite{mpps-long}. On that
very game, \eqref{bima:small} fixes a finite set of representatives,
so many points of the Nash circle move. Every orbit still converges
to a Nash point. This example distinguishes pointwise convergence from
the requirement that the entire Nash circle be the global attractor.
Biggar, Papadimitriou and Piliouras distinguish the intervening
Lyapunov and stationarity conditions explicitly~\cite{bpp}.

\subsection{Organization by proof dependency}
After the definitions, Figure~\ref{fig:proof-routes} traces each
construction from the game table to its point limit.
Sections~\ref{sec:universal-approx} and~\ref{sec:universal-rational}
give the universal native updates for absolute-precision and exact
rational evaluation, respectively. Readers interested in polynomial-time
compilation can go directly from Section~\ref{sec:foundations} to
Sections~\ref{sec:bimatrix} and~\ref{sec:distributed-circle}.
Sections~\ref{sec:representation-limits} and~\ref{sec:discussion}
give the representation boundaries, the hitting-time result and the
comparison with the conjecture. Appendices~\ref{sec:weighted-recovery}
and~\ref{sec:masked-recovery} give conditional native reductions for a
supplied base map. Appendix~\ref{sec:cyclic-geometry} studies the
obstruction to factoring the specified circle map through native
strategies. Appendix~\ref{sec:boundaries} separates vanishing regret
from convergence to a point.

%% file: sections/foundations.tex
\section{Games, convergence and local computational models}
\label{sec:foundations}

\subsection{Explicit finite games and the native state}
The input is a finite normal-form game $G$ with nonempty action sets
$A_i$, $1\le i\le N$. Each payoff table $u_i:\prod_j A_j\to\Q$ lists
one binary-encoded rational for every pure action profile.
Its description length is $L=|G|$. We write
\[
 X=X_G=\prod_{i=1}^N\Delta(A_i),\qquad
 d=\sum_i|A_i|,\qquad D=\sum_i(|A_i|-1).
\]
Thus $d$ counts probability coordinates and $D$ is the intrinsic dimension.
Deleting singleton action blocks preserves the equilibrium problem on
the remaining state coordinates. A positive affine normalization of each
payoff table puts the payoffs in $[0,1]$ in polynomial time. A constant
table can be replaced by zero. This normalization preserves the Nash set.
We use payoffs in $[0,1]$ for the constructions and measure additive
error in the payoff units of the game under consideration.

Expected payoffs use the product of the players' mixed strategies. Define
\begin{align}
 g_{ia}(x)&=u_i(a,x_{-i})-u_i(x),\\
 J(x)&=\max_{i,a}[g_{ia}(x)]_+,\\
 V(x)&=\sum_{i,a}[g_{ia}(x)]_+^2,
 \qquad \Phi(x)=V(x)/d.\label{eq:residuals}
\end{align}
Here $J(x)$ is the maximum unilateral regret. For $\varepsilon\ge0$,
a profile is an additive $\varepsilon$-Nash equilibrium exactly when
$J(x)\le\varepsilon$. The merit function $V$ sums the squares of the
positive deviation gains, and $\Phi$ is the normalized squared-regret
residual. The Nash set $E=\NE(G)$ is the common zero set of these residuals in $X$.
It is nonempty, compact and semialgebraic. For payoffs in $[0,1]$,
each positive deviation gain is at most one, so
\begin{equation}
 0\le J,\Phi\le1,\qquad J^2/d\le\Phi\le J^2,
 \label{eq:residual-comparison}
\end{equation}
where the comparison with $J^2$ follows by bounding the sum of the $d$
squares between its largest term and $d$ times that term.
In the auxiliary construction, $V$ controls phase advance during
refinement. Native fiber recovery uses $\Phi/2$ as a weight in $[0,1/2]$.

\begin{definition}[Native Nash point convergence]\label{def:native-convergence}
A continuous selfmap $T_G:X_G\to X_G$ is Nash point-convergent if
\begin{equation}
 \forall x_0\in X_G\quad \exists e=e(G,x_0)\in\NE(G)
       \quad T_G^n(x_0)\longrightarrow e.\label{eq:main-target}
\end{equation}
We call the update \emph{native} (unaugmented) when the strategy profile
$x\in X_G$ is its entire persistent state.
An evaluator may use temporary workspace within one update. The
quantifier in \eqref{eq:main-target} includes boundary profiles and
all real values of coordinates used to encode computations.
\end{definition}

The limit $e$ may depend on $x_0$. Continuity gives $T_G(e)=e$ at every
such limit. For a given successor, the associated displacement flow
solves $\dot x=T_G(x)-x$.

\subsection{Two evaluators and a compiler}
The standard binary encoding of a rational coordinate consists of a signed
numerator and a positive denominator. Write $b(r)$ for the bit length of
the supplied encoding of a rational query $r$. In particular the denominator of $2^{-M}$ takes $M+1$ bits. A real
coordinate oracle returns a dyadic approximation with error at most $2^{-q}$
on request $q$, and its requested precision is charged. Vector error is measured
in $\ell_\infty$ unless stated otherwise.

\begin{definition}[Uniform access and synthesis]\label{def:models}
For every game in the stated input class, (i)--(iv) require native Nash
point convergence as in Definition~\ref{def:native-convergence}.
Condition (v) specifies the corresponding convergence on an augmented space.
\begin{enumerate}[label=\textup{(\roman*)}]
\item $\Aap$: one oracle algorithm, on input $(G,p)$ and a real oracle
for $x\in X_G$, computes $T_G(x)$ to absolute error $2^{-p}$ in time
and oracle precision polynomial in $L+p$.
\item $\Arat$: the family is rational-preserving and one algorithm
writes $T_G(r)$ exactly in time polynomial in $L+b(r)$.
\item $\Aboth$: the same family of functions admits both evaluators.
\item $\Acirc$: a deterministic algorithm, on input $G$ alone, outputs
in polynomial time a polynomial-size circuit for the same native family,
using rational affine operations, multiplication, minimum and maximum,
with explicitly encoded rational literals of polynomial bit length. The family also has both
evaluation guarantees in (iii).
\item $\Aaux$: the compact synthesis and both evaluation requirements
hold instead on $X_G\times S$, where $S$ is a fixed rational polygonal
circle, and every real augmented initial state converges to a point
$(e,s_*)$ with $e\in\NE(G)$.
\end{enumerate}
All polynomial bounds are uniform over the input class. A circle has one
additional intrinsic dimension in its two-coordinate perimeter
representation. In (iv)--(v), exact evaluation concerns the output of
the represented function. An evaluator may omit an intermediate
expansion whenever it certifies that the output on the current branch
is independent of the masked value.
\end{definition}

An evaluator's budget grows with the current query length or requested
precision. A compiler's budget depends on $L$ alone. Circuit size and
output length also measure different resources. For instance, $m$
squarings of $1/2$ produce $2^{-2^m}$, whose reduced denominator
has $2^m+1$ bits.

\begin{proposition}[Implications and evaluation bridges]\label{prop:model-bridges}
For a fixed game class,
\[
 \Acirc\ \Longrightarrow\ \Aboth\ \Longrightarrow\
 (\Aap\land\Arat),\qquad \Acirc\ \Longrightarrow\ \Aaux.
\]
An exact rational evaluator together with a known uniform polynomial
modulus of continuity yields a uniform polynomial real evaluator.
Conversely, a polynomial real evaluator of a rational-preserving map,
together with a known polynomial bound on the bit length of the reduced
output denominators at rational queries, yields a polynomial exact rational evaluator.
\end{proposition}
\begin{proof}
The first two arrows forget requirements. For the last, put
$\widehat T_G(x,s)=(T_G(x),s_0)$ for a fixed rational $s_0\in S$.
For the first evaluation bridge, approximate the input at the precision
given by the modulus, project onto $X_G$, evaluate exactly and round.
Projection is nonexpansive, and conversion between Euclidean and maximum
norm costs only logarithmically many guard bits. The resulting rational
query has polynomial length. For the other bridge, let $Q=2^{q(L+b(r))}$
bound every reduced output denominator. Distinct such rationals differ
by at least $Q^{-2}$. Approximate below $1/(4Q^2)$ and recover the unique
bounded-denominator rational coordinate by continued fractions.
\end{proof}

The conjunction $\Aap\land\Arat$ has two existential witnesses, which
may differ. To establish $\Aboth$, both evaluators must act on one
family of successors.

\paragraph{Cost and convergence convention.}
Evaluation bounds apply to one call at the current query. Point
convergence concerns the exact iterates $x_{n+1}=T_G(x_n)$ from every
real initial state in the specified domain. A fixed-precision rounding
map $Q$ gives the iteration $x_{n+1}=Q(T_G(x_n))$, which requires
its own convergence analysis. Convergence rates and game-only bounds on future rational state lengths
lie outside the scope of these one-step bounds.

\subsection{Elementary circuit operations}
Payoffs and gains have polynomial-size arithmetic circuits of polynomial
total degree in the actual probability inputs. Derivatives needed below
are obtained by differentiating these explicit multilinear formulas.
Projection onto a simplex is a rational piecewise-affine map: sort the
coordinates $y_{(1)}\ge\cdots\ge y_{(m)}$, compute
\[
 \theta=\max_{1\le k\le m}
       \frac{\sum_{j=1}^k y_{(j)}-1}{k},\qquad
 (\Pi_{\Delta_m}y)_j=[y_j-\theta]_+.
\]
Compare-exchange operations use only minimum and maximum; the divisors
$1/k$ are fixed rational literals. For a mass inequality simplex
$Q(s)=\{q\ge0:\mathbf1^\top q\le s\}$ replace the displayed threshold
by its maximum with zero and replace $1$ by $s$. Projection onto a product
is blockwise. These formulas supply uniform polynomial-size circuits,
polynomial exact rational cost, and polynomial requested-precision cost.

\begin{lemma}[Rational piecewise-affine circuit costs]\label{lem:pl-costs}
A rational affine/min/max circuit of binary description length $m$ can
be evaluated exactly on a rational query $r$ in time polynomial in
$m+b(r)$. If such a circuit is generated from $G$ in polynomial time,
its restriction to $X_G$ admits real-oracle evaluation to absolute
error $2^{-p}$ in time polynomial in $|G|+p$.
\end{lemma}
\begin{proof}
At a fixed rational input, select an attaining argument at each minimum
or maximum. Every wire then expands as a sum over directed paths from an
input coordinate or the constant $1$. Each path uses each affine
coefficient occurrence at most once. Thus every wire denominator in
lowest terms divides the product of the input denominators and the
denominators of all literal occurrences, including affine constants.
This product has bit length polynomial in $m+b(r)$. Let $s$ count the
edges of the resulting acyclic graph, including parallel edges and edges
from the constant $1$. A path is determined by its edges, so at most
$2^s$ directed paths end at a given wire.
Each path contributes a product of literals times one input coordinate
or $1$, of magnitude at most $2^{\mathrm{poly}(m+b(r))}$. The path
count and the denominator bound give polynomial bit length for each
wire value. Gate-by-gate exact evaluation and comparison therefore take
polynomial time.

For an affine gate $g(u)=a_0+\sum_j a_j u_j$, put
$B_g=\max\{1,\sum_j|a_j|\}$. The product $B$ of these bounds over all
affine gates has $\log_2 B$ polynomially bounded in $m$. It is a
global Lipschitz bound in the maximum norm: each affine gate amplifies
errors by at most $B_g$, and minimum and maximum are $1$-Lipschitz
even when the attaining argument changes.
Request a dyadic input to precision $p+1+\lceil\log_2 B\rceil$,
evaluate the circuit exactly there, and round the output to precision
$p+1$. On $X_G\subseteq[0,1]^d$ the dyadic query has polynomial
length, and the two errors sum to at most $2^{-p}$.
\end{proof}

\subsection{Relation to the local-tractability question}
\label{sec:bpp-comparison}
Biggar, Papadimitriou and Piliouras consider discrete iterates and
continuous-time trajectories, with emphasis on discrete time and on
two-player games \cite[Sec.~2]{bpp}. Write $\phi_t(x)$ for either
trajectory, with integer or real time respectively. In their
Definition~2.1, (A) requires $\lim_{t\to\infty}\phi_t(x)\in\NE(G)$
for every $x$. Clause (B) adds a Lyapunov function $W:X_G\to[0,1]$, taken continuous,
satisfying $W(\phi_t(x))<W(x)$ for every $x\notin\NE(G)$ and every
$t>0$. The plus sign in (A+) and (B+) requires every Nash point to be
stationary. Clause (C) adds to (B+) constancy of $W$ on each connected
component of $\NE(G)$. All five clauses concern the original strategy
space. Table~\ref{tab:bpp-clauses} records which properties the
constructions satisfy.

Their Conjecture~5.1 asks whether a locally tractable (A) dynamic for
every game implies $E_{\rm search}:\PPAD\subseteq\FP$, the total-search
interpretation of their notation $P=PPAD$. The local object on p.~1 is
the update or its displacement in discrete time, and the vector field in
continuous time. The cost is stated in terms of game length. To ask for
an exact binary answer at a rational profile $r$, we charge its explicit
encoding as well. Thus one uniform bound in $L+b(r)$ gives a polynomial
in $L$ on every polynomial-length query family. This convention also
specifies what an adaptive polynomial-time Turing machine can query.
An oracle for arbitrary real inputs with a requested absolute precision
defines the separate model $\Aap$.

With exact rational queries, Theorem~\ref{thm:bpp-rational-interface}
supplies an (A+) dynamic for every explicit finite rational game, in
both time conventions. Consequently the implication in
Conjecture~5.1, instantiated with these queries and this game class, is
equivalent to $E_{\rm search}$ and is false if $\PPAD\not\subseteq\FP$.
Section~\ref{sec:discussion} distinguishes this conclusion from the
finite-arrival circuit model of \cite[Sec.~4.4]{bpp}.

%% file: sections/proof_overview.tex
\subsection{Proof overview}
For general games the two native evaluators begin with a finite algebraic
description of a Nash point. In Section~\ref{sec:universal-approx}
the number of preprocessing steps sets the scale of the entire
displacement. A coarse query can return the current profile to the
requested accuracy. In Section~\ref{sec:universal-rational} the
map prescribes rational outputs on short inputs and joins them by
continuous local corrections. Proving convergence requires control of
the resulting real orbits, including box exits at their faces.

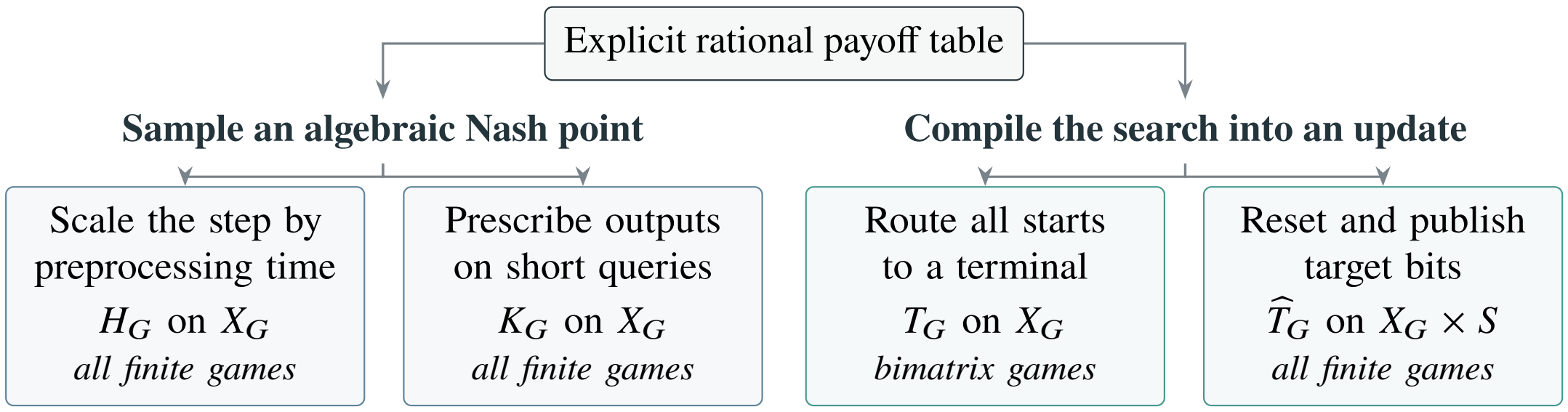
\begin{figure}[htbp]
\centering
\begin{tikzpicture}[font=\small,
  top/.style={draw=pSevenInk,rounded corners=2pt,fill=pSevenInk!4,inner sep=5pt},
  head/.style={font=\small\bfseries, text=pSevenInk,align=center},
  card/.style={draw=#1!75,fill=#1!4,inner sep=5pt,rounded corners=2pt,
        align=center,text width=.170\linewidth,minimum height=1.78cm},
  flow/.style={-{Stealth[length=1.8mm]},semithick,draw=pSevenGray}]
\node[top] (game) at (0,0) {Explicit rational payoff table};
\node[head] (eval) at (-3.65,-.80) {Sample an algebraic Nash point};
\node[head] (comp) at (3.65,-.80) {Compile the search into an update};
\node[card=pSevenBlue] (h) at (-5.45,-2.30)
  {Scale the step by\\preprocessing time\\[2pt]$H_G$ on $X_G$\\{\footnotesize\itshape all finite games}};
\node[card=pSevenBlue] (k) at (-1.83,-2.30)
  {Prescribe outputs\\on short queries\\[2pt]$K_G$ on $X_G$\\{\footnotesize\itshape all finite games}};
\node[card=pSevenTeal] (t) at (1.83,-2.30)
  {Route all starts\\to a terminal\\[2pt]$T_G$ on $X_G$\\{\footnotesize\itshape bimatrix games}};
\node[card=pSevenTeal] (s) at (5.45,-2.30)
  {Reset and publish\\target bits\\[2pt]$\widehat T_G$ on $X_G\times S$\\{\footnotesize\itshape all finite games}};
\draw[flow] (game.west) -| (eval.north);
\draw[flow] (game.east) -| (comp.north);
\draw[flow] (eval.south) -- ++(0,-.12) -| (h.north);
\draw[flow] (eval.south) -- ++(0,-.12) -| (k.north);
\draw[flow] (comp.south) -- ++(0,-.12) -| (t.north);
\draw[flow] (comp.south) -- ++(0,-.12) -| (s.north);
\padfigurebounds
\end{tikzpicture}
\caption{Where equilibrium search enters the four constructions.
The first two charge precision or input length for access to sampled
data. In the compiled updates an orbit performs the search, and the
limiting strategy contains its answer. Here $T_G$ covers rational bimatrix games, while
$H_G$, $K_G$, and $\widehat T_G$ apply to all finite rational games.}
\label{fig:proof-routes}
\end{figure}

The two compilers start without a preselected equilibrium. The native
bimatrix construction reads a legal endpoint from a finite path and
moves toward its projected representative. The window can also close at
a different recognizable center, which has its own Nash completion.
The circle compiler handles general algebraic equilibria by publishing
a sufficiently accurate approximation and using descent for the final
limit. Its reset and terminal-region proofs cover inconsistent register
contents and arbitrary initial phases.

The common symbols used below are $L$ for the binary length of the
game, $b(r)$ for rational query length, $d$ for the number of probability
coordinates, $D$ for intrinsic dimension, $J$ for maximum unilateral
regret, and $\Phi=V/d$ for mean squared positive gain. The four update
symbols in Figure~\ref{fig:proof-routes} specify the persistent space
and the construction throughout.
\FloatBarrier

%% file: sections/universal_approx.tex
\section{Universal convergence with polynomial absolute-precision evaluation}
\label{sec:universal-approx}

The first construction uses an algebraic equilibrium to define a
contraction. The time required to compute the algebraic data sets the
scale of the displacement and hence the precision at which it becomes
observable.
Throughout this section, $L=|G|$, $d=\sum_i|A_i|$, and the payoffs have
been normalized into $[0,1]$. Write $J=J_G$ for the maximum positive
pure-deviation gain. Thus
\begin{equation}\label{approx:regret}
 0\le J(x)\le1,\qquad J^{-1}(0)=\NE(G),\qquad
 |J(x)-J(y)|\le 2d\|x-y\|_\infty.
\end{equation}
The last estimate follows by telescoping the multilinear expectations
one probability block at a time. Both normalization and exact evaluation
of $J$ at a rational profile have polynomial bit cost under the explicit
payoff-table encoding, including when the number of players varies.

\begin{theorem}[Universal absolute-precision evaluation]
\label{thm:universal-approx}
There are uniform algorithms which, on every explicit finite rational
game $G$, define a Lipschitz selfmap $H_G:X_G\to X_G$ and a continuous
function $L_G:X_G\to[0,1]$ with the following properties.
\begin{enumerate}
\item $\Fix(H_G)=\NE(G)$. For every real $x_0\in X_G$, the sequence
      $H_G^n(x_0)$ has a single limit in $\NE(G)$.
\item The displacement flow $\dot x=H_G(x)-x$ exists uniquely for all
      nonnegative times in $X_G$, and every such trajectory converges
      to a single Nash point.
\item Both dynamics strictly decrease $L_G$ away from $\NE(G)$.
\item Given coordinate approximation oracles for $x$ and a precision
      request $p$, the values of $H_G(x)$ and $L_G(x)$ can be
      approximated within $2^{-p}$ in time polynomial in $L+p$.
\end{enumerate}
For each fixed $G$, both functions preserve rational inputs and admit finite
circuits with rational affine, binary multiplication, minimum and maximum gates.
\end{theorem}

\subsection{A rational description of an algebraic contraction}

\begin{lemma}\label{approx:algebraic-contraction}
A fixed terminating algorithm, on input $G$, produces dense rational
piecewise-polynomial data for a function $f$, a rational-circuit map
$U:X_G\to X_G$, a point $z\in\NE(G)$ specified by algebraic data, and
a rational $\kappa<1$, such that
\[
 U(z)=z,\qquad \|U(x)-U(y)\|_2\le\kappa\|x-y\|_2,
 \qquad \operatorname{Lip}_2(\nabla f)\le\tfrac12.
\]
For $v=U(x)-x$ one also has
\begin{equation}\label{approx:projection-descent}
 \nabla f(x)\cdot v\le-\|v\|_2^2,\qquad |f(x)|\le d/2.
\end{equation}
The resulting formulas admit exact rational evaluation in time
polynomial in the length of the dense data and the rational query length.
\end{lemma}

\begin{proof}
The Nash conditions form a nonempty compact semialgebraic set over the
rationals. Real-algebraic sampling supplies a real univariate representation:
a real root $\theta$ selected by a Thom encoding and polynomials
$h_0,\ldots,h_d$ with $h_0(\theta)\ne0$ and
$z_j=h_j(\theta)/h_0(\theta)$ \cite{bpr,basu}.
For each coordinate, eliminate the parameter, take the square-free part
$p_j$ of an integer annihilating polynomial, and isolate the root
specified by the representation in a rational interval $I_j=[\ell_j,r_j]$.
Square-freeness gives $p_j'(z_j)\ne0$ for every selected coordinate,
including those of a degenerate equilibrium.
After refining each interval and changing the sign of its polynomial
when necessary, compute rational bounds
\[
 0<m_j\le p_j'(s)\le M_j\qquad (s\in I_j).
\]
This process terminates by continuity of the derivative at a simple
root. The isolating intervals lie in the ambient real line, so the
construction also applies to boundary coordinates. A rational
coordinate can use a linear polynomial.

Choose rational $\eta_j>0$ with $\eta_jM_j\le1/2$. Define
\[
 c_j(s)=\min\{r_j,\max\{\ell_j,s\}\},\qquad
 g_j(s)=\eta_jp_j(c_j(s))+\tfrac12(s-c_j(s)).
\]
Every secant slope of $g_j$ belongs to $[m,1/2]$, where
\[
 m=\min_j\{\tfrac12,\eta_jm_j\}>0.
\]
Indeed the derivative has these bounds on each of the three pieces;
continuity transfers the same bounds to secants crossing a breakpoint.
Also $g_j(z_j)=0$, so $|g_j(s)|\le1/2$ on $[0,1]$. Put
\[
 g=(g_1,\ldots,g_d),\qquad
 f(x)=\sum_{j=1}^d\int_0^{x_j}g_j(s)\,ds,
 \qquad U(x)=\Pi_{X_G}(x-g(x)),
\]
where $\Pi_{X_G}$ is Euclidean projection. Integrating the dense
univariate pieces and matching constants at their rational breakpoints
gives a rational piecewise-polynomial primitive vanishing at zero
for each $g_j$. The derivative bounds give
$\operatorname{Lip}_2(g)\le1/2$ and show that $x\mapsto x-g(x)$ is a
contraction of factor $\kappa=1-m$. Projection is nonexpansive and
$g(z)=0$, proving the assertions about $U$.

The simplex projection circuit of Section~\ref{sec:foundations} uses
min/max comparators and literal reciprocals. Together with clipping,
dense polynomial evaluation and the piecewise primitives, it gives
finite rational circuits for these expressions.

The projection variational inequality, applied with comparator $x$,
yields $(x-g(x)-U(x))\cdot(x-U(x))\le0$. Rearranging gives
\eqref{approx:projection-descent}. The integral bound follows from
$|g_j|\le1/2$ on $[0,1]$. Finally, dense degrees and coefficient heights
are charged to the written data. Dense rational arithmetic,
including the fixed number of rational breakpoints in each coordinate,
has polynomial bit complexity in those data and in the query length.
\end{proof}

Fix once and for all a deterministic machine implementing
Lemma~\ref{approx:algebraic-contraction}. It writes all coordinate
polynomials, isolators, slope bounds, scaling constants and primitive
coefficients. Let $T=T(G)\ge1$ be its complete transition count, including
the output-writing time. In particular, the total output length is
$O(L+T)$. Define
\begin{equation}\label{approx:definition}
 \delta_G=2^{-T-2},\qquad a_G(x)=\delta_GJ_G(x),\qquad
 H_G(x)=x+a_G(x)(U(x)-x),
 \qquad L_G(x)=\delta_G\left(\frac12+\frac{f(x)}d\right).
\end{equation}
For each game these formulas fix both the map and its potential.

\subsection{Feasibility, strict descent and convergence to a point}

Since $0\le a_G\le1$, the update is a convex combination of $x$ and
$U(x)$ and is feasible. Every Nash point is fixed. Conversely, if
$J_G(x)>0$ and $H_G(x)=x$, then $U(x)=x$, so the contraction implies
$x=z\in\NE(G)$, a contradiction. Thus
$\Fix(H_G)=\NE(G)$. Also $L_G\in[0,\delta_G]\subseteq[0,1]$.

The descent lemma for the $1/2$-Lipschitz gradient of $f$, together
with \eqref{approx:projection-descent}, gives, for $v=U(x)-x$ and
$a=a_G(x)$,
\begin{equation}\label{approx:strict-descent}
 f(x+av)-f(x)
 \le a\,\nabla f(x)\cdot v+\tfrac14a^2\|v\|_2^2
 \le-(a-a^2/4)\|v\|_2^2.
\end{equation}
Off Nash both $a>0$ and $v\ne0$, so this inequality is strict. Along
the displacement flow,
$\frac{d}{dt}f(x(t))\le-a_G(x(t))\|U(x(t))-x(t)\|_2^2$.
The same strict inequalities hold for the positive rescaling $L_G$.

A finite-length estimate gives convergence to a point even on a Nash
continuum. For an orbit $x_{n+1}=H_G(x_n)$ put $h_n=\|x_n-z\|_2$ and
$a_n=a_G(x_n)$. Contraction and convexity give
\[
 h_{n+1}\le[1-(1-\kappa)a_n]h_n,
 \qquad \|x_{n+1}-x_n\|_2\le(1+\kappa)a_nh_n.
\]
Consequently
\begin{equation}\label{approx:finite-length}
 \sum_{n=0}^{\infty}\|x_{n+1}-x_n\|_2
 \le \frac{1+\kappa}{1-\kappa}\|x_0-z\|_2<\infty.
\end{equation}
The orbit is Cauchy, and its limit is fixed by continuity of $H_G$.
It therefore belongs to $\NE(G)$. Each equilibrium, including any
equilibrium distinct from $z$, is itself a possible limit because
$J_G$ vanishes there.

For the flow, fixed-game Lipschitz continuity gives uniqueness. One
convenient ambient extension is
$\dot x=H_G(\Pi_{X_G}x)-x$. Variation of constants expresses its
solution, starting in $X_G$, as a convex integral combination of $x_0$
and points of $X_G$, proving forward invariance. Boundedness on the
compact domain gives existence for all nonnegative times. For
$h(t)=\|x(t)-z\|_2$ the upper right derivative satisfies
\[
 D^+h(t)\le-(1-\kappa)a_G(x(t))h(t),\qquad
 \|\dot x(t)\|_2\le(1+\kappa)a_G(x(t))h(t).
\]
These statements hold at $z$ as well, because the field vanishes there.
Integration gives the continuous analogue of
\eqref{approx:finite-length}. Hence the trajectory has a point limit.
A limit of a trajectory of a continuous autonomous field is a zero of
that field: otherwise a signed coordinate of the field would have a
fixed positive lower bound in a neighborhood of the limit. Thus this
limit is Nash.

\subsection{Uniform absolute-precision evaluation}

The absolute-precision evaluator uses the damping principle of
Lemma~\ref{approx:padding} below, with baseline $(x,0)$. The two
corrections before scaling are $J_G(x)(U(x)-x)$ and $1/2+f(x)/d$.
Both have maximum norm at most one. Simulate the algebraic-data machine
for $p+3$ transitions. While its data are unavailable, the baseline
approximates $(H_G,L_G)$ with error at most $\delta_G\le 2^{-p-6}$.
Reading $x$ to error $2^{-p-2}$ leaves the total error below $2^{-p}$.

If the computation is complete, $T\le p+3$. The dense data and
the denominator of $\delta_G$ have binary length polynomial in $L+p$. Contraction of $U$ implies
$\operatorname{Lip}_\infty U\le\sqrt d$, and
$\|U(x)-x\|_\infty\le1$. Therefore
\begin{equation}\label{approx:modulus}
 \operatorname{Lip}_\infty H_G
 \le1+\delta_G(2d+\sqrt d+1),
 \qquad \operatorname{Lip}_\infty L_G\le\delta_G/2.
\end{equation}
The latter follows directly from the coordinate derivative bound for
$f$. Approximate the oracle coordinates to $p+O(\log(d+1))$ bits,
then project the resulting rational vector onto the product of
simplexes. Nonexpansiveness of projection adds at most the factor
$\sqrt d$ in conversion to maximum norm. Using guard bits so that
this input error, multiplied by \eqref{approx:modulus}, is at most
$2^{-p-2}$, evaluate the rational formulas exactly and round the result
to within another $2^{-p-2}$.

The simulation, oracle queries, projection, dense evaluation and
rounding all have polynomial bit cost in $L+p$. Equation~
\eqref{approx:modulus} controls the required input precision, and
rational arithmetic evaluates the formulas exactly at the rounded
input. The dense output and $T\le p+3$ bound the degrees. This completes the proof
of Theorem~\ref{thm:universal-approx}.

\begin{corollary}[Precision-dependent circuits]
\label{approx:precision-circuits}
Given $(G,1^p)$, a polynomial-time algorithm outputs circuits
$C_{G,p}:X_G\to X_G$ and $L_{G,p}:X_G\to[0,1]$ over rational affine,
multiplication, minimum and maximum gates with
\[
 \sup_{x\in X_G}\|C_{G,p}(x)-H_G(x)\|_\infty\le2^{-p},
 \qquad
 \sup_{x\in X_G}|L_{G,p}(x)-L_G(x)|\le2^{-p}.
\]
The update $C_{G,p}$ fixes every Nash equilibrium. For $p\ge T(G)$,
$C_{G,p}=H_G$ and $L_{G,p}=L_G$ on all of $X_G$.
\end{corollary}
\begin{proof}
Simulate preprocessing for $p+3$ transitions. If the machine has not
halted, emit the identity update and the zero potential. Their errors
are bounded by $\delta_G\le2^{-p-6}$. If it has halted, emit the two
exact formulas in \eqref{approx:definition}. Their dense data and
rational literals have length polynomial in $L+p$. This branch is reached
whenever $p+3\ge T(G)$, in particular for $p\ge T(G)$.
\end{proof}

\begin{lemma}[Exponential damping for absolute-precision evaluation]\label{approx:padding}
Suppose an algorithm on input $I$ of length $L$ halts after $T(I)$ steps
with data $D_I$. Let $b_I(x)$ be uniformly evaluable in time polynomial
in $L+p$ at absolute precision $2^{-p}$. Suppose
$\|v_{I,D_I}(x)\|_\infty\le1$ and, given $D_I$, the correction $v_{I,D_I}$
is uniformly evaluable in time polynomial in $L+|D_I|+p$ at the same
precision. Then $b_I+2^{-T(I)-2}v_{I,D_I}$ has a uniform evaluator of
cost polynomial in $L+p$.
\end{lemma}
\begin{proof}
Evaluate $b_I$ within $2^{-p-2}$ and simulate preprocessing for $p+3$
steps. If it has not halted, omitting the correction costs at most
$2^{-p-6}$. Otherwise $T(I)\le p+3$, so both the data and the binary
denominator of the scaling factor have length $O(L+p+1)$. Evaluate
$v_{I,D_I}$ within $2^{-p-2}$ and add the scaled result.
\end{proof}

\paragraph{Displacement and time to reach a regret threshold.}
Every step of $H_G$ has maximum norm at most $\delta_G$. If
$J_G(x_0)>\eta$ and $J_G(H_G^n(x_0))\le\eta$, then
\eqref{approx:regret} and the triangle inequality give
\[
 n\ge\frac{J_G(x_0)-\eta}{2d\,\delta_G}.
\]
The same bound holds for elapsed flow time because
$\|\dot x\|_\infty\le\delta_G$. For instance, take a one-player game
with payoffs $(1,2^{-m},0)$, $m\ge1$, and start at the third pure
action. With the denominator $2^m$ written in binary, $L=\Theta(m)$
while $d=3$ and the initial regret is one.
Reaching $J_G\le1/2$ takes at least $1/(4d\,\delta_G)$ steps.
Consider a fixed preprocessing machine that inserts $2^L$ idle transitions
before returning its data. This artificial delay ensures $T(G)\ge 2^L$
on the entire family, so exponential damping gives
$\delta_G\le 2^{-2^L-2}$. Theorem~\ref{thm:universal-approx} still applies. A polynomial bound on
$\log\operatorname{Lip}_\infty H_G$ is compatible with this slowdown by
\eqref{approx:modulus}. A displacement lower bound of the form
$\|H_G(x)-x\|_\infty\ge 2^{-q(L)}J_G(x)^{k(L)}$, for a fixed polynomial
$q$ and $k(L)>0$, fails for this choice of machine at the initial
profiles for all sufficiently large $L$, since $J_G=1$ there.

%% file: sections/universal_rational.tex
\section{Universal convergence with polynomial exact rational evaluation}
\label{sec:universal-rational}

We construct a continuous map by prescribing its values at short
rational profiles and joining them to a terminal contraction.
At each rational query at most one local prescription is active. The
exact evaluator can identify that prescription from the query.

\begin{theorem}[Universal exact rational evaluation]
\label{thm:universal-rational}
There is one algorithm which, for every explicit finite rational game
$G$ and every rational strategy profile $r$ given in binary, returns
exactly $K_G(r)$ in time polynomial in the game length $|G|$ and the supplied query length $b(r)$,
where $K_G:X_G\to X_G$ has the following properties.
\begin{enumerate}
\item For each fixed $G$, the map $K_G$ is Lipschitz and has a finite circuit
      with rational affine, binary multiplication, minimum and maximum gates.
      With $T=T(G)$ the preprocessing
      time defined below, the explicit circuit description has length at
      most $2^T\operatorname{poly}(|G|+T)$.
\item $\Fix(K_G)=\NE(G)$, and every real orbit $K_G^n(x_0)$
      converges to one point of $\NE(G)$ and satisfies
      $\sum_{n=0}^{\infty}\|K_G^{n+1}(x_0)-K_G^n(x_0)\|_2<\infty$.
\item Every solution of $\dot x=K_G(x)-x$ starting in $X_G$ exists
      uniquely for all nonnegative times, has finite arc length, and
      converges to one Nash point.
\end{enumerate}
\end{theorem}

\subsection{Short profiles and their prescribed successors}

Delete singleton action blocks and omit the last probability in every
remaining block. The resulting reduced coordinates identify $X_G$ affinely
with a full-dimensional rational polytope $X\subseteq[0,1]^D$. We measure
small boxes in the maximum norm on reduced coordinates and contraction in
the Euclidean norm on full coordinates. Each omitted coordinate
difference is the negative sum of the differences in its block. Thus
the full $\ell_2$ norm is at most the full $\ell_1$ norm, which is at
most $2D$ times the reduced maximum norm. Conversely, each reduced
coordinate is one full coordinate. We use $c_D=2(D+1)$ throughout.

If $D\le1$, there is at most one player with a nontrivial choice. Choose
a pure payoff maximizer $z$ by comparing the explicit rational payoffs,
and set $K(x)=x+J_G(x)(z-x)$. The orbit moves monotonically along the
segment to $z$, hence has finite total variation and a point limit.
Its fixed points are exactly Nash, so the limit is Nash. The flow has
the same segment property and finite arc length.
All its evaluation costs are polynomial. We henceforth assume $D\ge2$.

Use the fixed algebraic-data machine of
Lemma~\ref{approx:algebraic-contraction}. Write $T\ge1$ for its full
transition count, and $z,U,\kappa$ for its output. In particular,
\begin{equation}\label{rat:contraction}
 z\in\NE(G),\qquad U(z)=z,
 \qquad \|U(x)-U(y)\|_2\le\kappa\|x-y\|_2,
 \quad \kappa<1.
\end{equation}
The dense data have length $O(L+T)$. This machine outputs only
the algebraic-contraction data. The geometric constants below are
constructed after its full running time has been observed.

Fix a canonical binary encoding of a rational profile in reduced coordinates:
each coordinate is written in lowest terms with positive denominator,
using self-delimiting lengths of linear overhead. Write $b_{\mathrm{red}}(r)$
for the length of this canonical encoding and $b(r)$ for the supplied query
length of Section~\ref{sec:foundations}. The short centers are
\begin{equation}\label{rat:short-centers}
 C=\{r\in X\cap\Q^D:b_{\mathrm{red}}(r)<T\}.
\end{equation}
The set $C$ is finite. At $r\in C\cap\NE(G)$ prescribe $s_r=r$.
At $r\in C\setminus\NE(G)$ prescribe the following feasible profile:
its first reduced coordinate is $2^{-b_{\mathrm{red}}(r)-1}$, the remaining mass of
that player is placed on its omitted action, and every other player is
pure on its omitted action. Then
\begin{equation}\label{rat:strict-height}
 b_{\mathrm{red}}(s_r)>b_{\mathrm{red}}(r)\qquad(r\in C\setminus\NE(G)).
\end{equation}
Indeed, the denominator $2^{b_{\mathrm{red}}(r)+1}$ alone needs more than
$b_{\mathrm{red}}(r)$ bits. From the canonical reduced coordinates, testing
the rational Nash inequalities and writing $s_r$ take time polynomial in
$L+b_{\mathrm{red}}(r)$.
Every reduced numerator and denominator of a short $r$ or its $s_r$
has bit length at most $T+1$.

\subsection{Effective simultaneous clearance}

We use the reduced coordinates and short centers of Section~4.1.
Write \(\bar x\) for the full strategy profile corresponding to \(x\in X\).
The constant \(c_D\) from Section~4.1 gives
\(\|\bar x-\bar y\|_2\le c_D\|x-y\|_\infty\) and also bounds the
diameter of the full strategy space.

The fixed algebraic-data machine additionally outputs, for each
reduced coordinate of the selected Nash point \(z\), a square-free
integer polynomial \(p_j\) and a rational isolating interval for its
selected root \(z_j\). Every coordinate of a short center \(r\in C\)
and of its prescribed successor \(s_r\) has numerator and denominator
at most \(2^T\).

For a fully explicit size parameter, let \(B_{\rm data}\) be the total binary
length of the written algebraic data and of the normalized payoff
table, and put
\[
 S=2+L+T+D+d+B_{\rm data}.
\]
This is computable after the algebraic machine halts and is polynomially
bounded in \(L+T\). In particular \(S\ge2\), \(D,d,T\le S\), and
every \(p_j\) has degree at most \(S\) and integer coefficients of
absolute value at most \(2^S\). 
Let \(A_G\) be the product of the positive denominators in the
normalized payoff table and put \(h_G=\operatorname{bits}(A_G)\).
Write $m_i=|A_i|$ for the remaining block sizes. Define the following
parameters in the displayed order:
\begin{align*}
 a&=4S^3+L+10,& R&=2^{-a},\\
 q&=a+\lceil\log_2 c_D\rceil+10,&\eta&=2^{-q},\\
 Q_0&=2^{2q}\prod_i m_i,& b_0&=\operatorname{bits}(Q_0),\\
 k&=2q+b_0+4S+2D+20,&t&=2^{-k},\\
 H&=4S+b_0+Dk+2,&e&=h_G+DT+6,&\epsilon&=2^{-e}.
\end{align*}
Set
\begin{align*}
 p=\max\{&H+4,\ a+\lceil\log_2c_D\rceil+4,\ 2S+4,\ 2T+4,\\
         &e+\lceil\log_2(4D)\rceil+2\},
 \qquad \sigma=2^{-p}.
\end{align*}
Only the dyadic lower approximation used to form \(w_0\) remains
to be specified; it is determined below using \(q\).

\begin{lemma}[Effective simultaneous clearance]
\label{rat:clearance}
Using the preceding data and parameters, one can construct an interior
rational \(w\in X\), in time polynomial in \(L+T\), with:
\begin{enumerate}
\item \(\|\bar w-\bar z\|_2<R/16\), and the closed full-coordinate
      Euclidean ball of radius \(16R\) about \(z\) contains no member
      of \(C\setminus\{z\}\).
\item The closed boxes
      \(B_r=X\cap\{x:\|x-r\|_\infty\le\sigma\}\) are pairwise
      disjoint, their full-coordinate radii are less than \(R\), and
      \(\|w-r\|_\infty>2\sigma\) for every \(r\in C\).
\item For every \(r\in C\), \(v\in\{r,s_r\}\), and
      \(r'\in C\) with \(r'\ne v\),
      \[
       \operatorname{dist}_\infty([v,w],r')>4\sigma.
      \]
\item \(\sigma<1/(4\,2^{2T})\),
      \(4D\sigma\le\epsilon/4\), and
      \(J_G(x)>\epsilon\) throughout every short non-Nash box.
\end{enumerate}
Every constructed rational has binary encoding length polynomial in
\(L+T\). The construction does not enumerate \(C\).
\end{lemma}

\begin{proof}
\par\medskip\noindent\textbf{1. Effective separation from the selected algebraic point.}
Let \(p\in\mathbb Z[u]\) be one of the coordinate polynomials,
of degree \(m\le S\), and let \(\alpha\in[0,1]\) be its selected
root. For \(v=a/b\in[0,1]\) in reduced form with \(b\le2^S\),
if \(p(v)\ne0\) then \(b^m p(v)\) is a nonzero integer. Since
\[
 \sup_{[0,1]}|p'|\le S^2 2^S,
\]
the mean value theorem gives
\[
 |v-\alpha|\ge\frac{2^{-Sm}}{S^2 2^S}
             \ge2^{-2S^2}.
\]
The last inequality follows from
\(S^2+S+2\log_2S\le2S^2\) for \(S\ge2\).

If \(p(v)=0\) but \(v\ne\alpha\), the roots are distinct.
Here is an elementary bound that also covers a nonminimal
square-free coordinate polynomial. All complex roots \(\alpha_i\)
have absolute value at most \(1+2^S\le2^{S+1}\). For \(m\ge2\),
the nonzero integer discriminant obeys
\[
 1\le |\operatorname{Disc}(p)|
   =|a_m|^{2m-2}\prod_{i<j}|\alpha_i-\alpha_j|^2.
\]
Isolate the factor corresponding to \(v,\alpha\), and bound all
other root differences by \(2^{S+2}\). It follows that
\[
 |v-\alpha|\ge
  2^{-S(m-1)-(S+2)(m(m-1)/2-1)}
  \ge2^{-2S^3}.
\]
For \(m=1\), this case is impossible. Both cases therefore imply
\( |v-\alpha|\ge2^{-4S^3}\) whenever \(v\ne\alpha\).
This argument includes rational selected coordinates, zero and one,
and other rational roots of the same polynomial. A center different
from \(z\) differs in a reduced coordinate, hence is at full
Euclidean distance at least \(2^{-4S^3}>16R\).

\par\medskip\noindent\textbf{2. A feasible interior approximation with a known denominator.}
Compute dyadic lower approximations
\[
 y_j=2^{-q}\lfloor2^q z_j\rfloor,
 \qquad 0\le z_j-y_j<2^{-q}.
\]
Exact zero and one are allowed. Nonnegativity and block sums imply
\(y\in X\). Let \(a^0\) be the uniform profile and set
\[
 w_0=(1-\eta)y+\eta a^0.
\]
Every full probability of \(w_0\) is at least
\(\eta/m_i\ge\eta/(D+1)\), and
\[
 \|\bar w_0-\bar z\|_2
   \le c_D2^{-q}+c_D\eta\le R/512.
\]
The positive integer \(Q_0=2^{2q}\prod_i m_i\) clears the denominators of all reduced
coordinates of \(w_0\). It is not necessary to reduce these fractions.
Moreover \(\prod_i m_i\le2^D\), so \(b_0\le2q+D+1\).

The dyadic floors can be found by \(q+1\) exact comparisons per
coordinate against dyadic rationals, using the polynomial and its
selected-root isolator. Sturm/subresultant root comparison or rational
isolator refinement has polynomial bit complexity in the dense data
length and \(q\); roots exactly on a dyadic endpoint are detected
by exact polynomial evaluation and the isolator. Thus every dyadic floor is determined exactly.

\par\medskip\noindent\textbf{3. One moment perturbation avoids every relevant line.}
Put
\[
 w=w_0+(t,t^2,\ldots,t^D),\qquad t=2^{-k}.
\]
This construction uses reduced coordinates. The total probability
increase in each block is at most \(Dt\), and our choice of \(k\)
gives \(Dt<\eta/(4(D+1))\). Therefore every omitted probability
remains positive. The full perturbation norm is at most
\(c_Dt\le c_D2^{-q}\le R/1024\), so
\(\|\bar w-\bar z\|_2\le3R/1024<R/16\).

Consider any distinct points \(v,r'\) whose coordinates have
numerators and denominators at most \(2^S\). Choose \(i\) with
\(r'_i\ne v_i\), and any \(j\ne i\). Define
\[
 \mathcal D(w)=(r'_i-v_i)(w_j-v_j)
              -(r'_j-v_j)(w_i-v_i).
\]
The product \(Q\) of the four denominators of
\(v_i,v_j,r'_i,r'_j\) clears the coefficients of this affine form;
\(Q\le2^{4S}\). The resulting integer affine form
\(\mathcal L=Q\mathcal D\) has its two linear coefficients bounded
by \(Q\), its constant coefficient bounded by \(2Q\), and a
nonzero coefficient of \(w_j\). Consequently
\[
 P(t)=\mathcal L(w_0+(t,t^2,\ldots,t^D))
\]
is a nonzero polynomial: its \(t^j\) coefficient is nonzero and
\(i\ne j\). Every coefficient has denominator dividing \(Q_0\),
and absolute value at most \(3M_{\rm coef}\), where
\(M_{\rm coef}=2^{4S+2}\).

Let \(\ell\) be the first index of a nonzero coefficient. Its
magnitude is at least \(1/Q_0\). Since our value of \(k\) satisfies
\[
 t<\frac1{12(D+1)Q_0M_{\rm coef}},
\]
the sum of the terms of higher degree has absolute value at most
\(t^\ell/(2Q_0)\). Thus \(P(t)\ne0\), simultaneously for all
of the pairs under consideration. The same reasoning applies to
the affine forms \(w_1-r_1\), after clearing the denominator of
\(r_1\); their \(t\) coefficient is nonzero. It follows that
\(w_1\ne r_1\) for all centers. Only this common coefficient bound enters the definition of \(k\).

\par\medskip\noindent\textbf{4. From nonvanishing to a uniform distance.}
All reduced coordinates of \(w\) have denominator dividing
\(Q_0 2^{Dk}\). Hence the nonzero determinant above has a denominator
dividing \(Q Q_0 2^{Dk}\), and
\[
 |\mathcal D(w)|>2^{-(4S+b_0+Dk)}=4\,2^{-H}.
\]
For \(u\in[v,w]\), subtracting a multiple of \(w-v\) from
\(r'-v\) leaves the determinant unchanged. Since all coordinates of
\(w-v\) have absolute value at most one,
\[
 |\mathcal D(w)|
   \le2\|r'-u\|_\infty.
\]
Taking the infimum over the closed segment gives distance strictly
greater than \(2^{1-H}>4\sigma\). This proves the claim uniformly
also for \(v=s_r\). If \(s_r\) equals a short center, only that
center is exempted; all the other centers still satisfy the bound.
The endpoints of the segment are included in the argument.

Distinct centers have a differing rational coordinate with difference
at least \(2^{-2S}\), while \(2\sigma<2^{-2S}\). The closed
boxes are therefore disjoint. Likewise \(w_1-r_1\ne0\) has
denominator at most \(2^S Q_0 2^{Dk}\), giving
\(\|w-r\|_\infty>2^{-H}>2\sigma\). Finally
\(c_D\sigma\le R/16<R\) bounds each box's full-coordinate radius.
These assertions include \(r=z\) if the selected Nash point is a
short rational profile; its box is subsequently omitted from the
active bump sum, but the clearance construction itself remains valid.

\par\medskip\noindent\textbf{5. Regret and recognition margins.}
For \(r\in C\), the product of the denominators of its reduced coordinates
is at most \(2^{DT}\), and also clears every omitted probability
block. Thus all expected payoffs and pure-deviation gains have a
common denominator dividing \(A_G\) times that product. At a
non-Nash center,
\[
 J_G(r)\ge2^{-h_G-DT}=64\epsilon.
\]
Telescoping the multilinear expectations block by block gives a Lipschitz bound of \(4D\)
for \(J_G\) in the maximum norm on reduced coordinates.
Consequently \(J_G(x)\ge64\epsilon-4D\sigma>\epsilon\) on
the whole closed non-Nash box. The choices of \(p\) also give
\(\sigma<1/(4\,2^{2T})\), as required by rational recognition.

\par\medskip\noindent\textbf{6. Bit complexity.}
The exponents satisfy \(a,q,b_0,k=O(S^3)\),
\(H,p=O(S^4)\), and \(e=O(S^2)\).
All the dyadic denominators are written explicitly in binary;
their lengths, including that of \(t^D\), are polynomial in \(S\).
The only algebraic work is polynomially many root comparisons at
polynomial precision. Remaining operations are dyadic rounding,
rational mixing, integer products and additions. This proves the stated uniform polynomial cost in \(L+T\).
\end{proof}

\subsection{The map and its fixed points}

Define the terminal interpolation
\begin{equation}\label{rat:terminal}
 \tau(x)=\min\left\{1,\max\left\{0,
       \frac{R^2-\|x-w\|_2^2}{R^2-(R/2)^2}\right\}\right\},
 \qquad V(x)=(1-\tau(x))w+\tau(x)U(x),
\end{equation}
where the squared norm is in full probability coordinates. Set
\begin{align}
 F(x)&=V(x)+\sum_{r\in C\setminus\{z\}}
     [1-\|x-r\|_\infty/\sigma]_+(s_r-w),
                                      \label{rat:F}\\
 \lambda(x)&=\min\{1,J_G(x)/\epsilon\},\qquad
 K_G(x)=x+\lambda(x)(F(x)-x).            \label{rat:K}
\end{align}
The sum omits $z$ whenever $z$ is a short rational profile. Each bump
is rational and the sum is finite. Rational affine, multiplication,
minimum and maximum gates compute both
the squared Euclidean norm in full coordinates and the maximum norm in
reduced coordinates. All divisors are fixed positive rational literals.

No active box meets
\[
 Z=\{x\in X_G:\|x-z\|_2\le2R\}.
\]
On an active box, $V=w$: its center is at least $16R$ from $z$, its
full radius is below $R$, and $w$ is within $R/16$ of $z$. The only
active summand therefore makes $F(x)$ a convex combination of $w$ and
$s_r$. Elsewhere $F=V$, also feasible. Hence $F$ and $K_G$ are
Lipschitz selfmaps with finite rational circuits. There are fewer than
$2^T$ binary words of length below $T$, so the displayed sum has fewer
than $2^T$ terms. Each term uses polynomially many gates and
polynomially many literal bits in $L+T$, as do the dense contraction
and the remaining formulas. This gives the description-length bound of
Theorem~\ref{thm:universal-rational} for the displayed construction.

For $x\in Z$ the bumps vanish and
\begin{equation}\label{rat:terminal-distance}
 \|V(x)-z\|_2\le
       \max\{R/16,\kappa\|x-z\|_2\}.
\end{equation}
If $h=\|x-z\|_2\ge R/3$, the right side is at most $(1-c)h$, where
$c=\min\{1/2,1-\kappa\}>0$. If $h\le R/3$, then
$\|x-w\|_2\le19R/48<R/2$, so $V=U$ and the same contraction bound
holds. Thus $Z$ is invariant under every relaxation in
\eqref{rat:K}, and $F$ has exactly one fixed point in $Z$, namely $z$.
Outside $Z$ and all active boxes the cutoff in \eqref{rat:terminal}
is zero, so $F=w$.

In a short non-Nash box, the image segment $[s_r,w]$ has clearance from
that same box because $s_r\ne r$. Such a box contains no fixed point of
$F$. In a short Nash box write
\[
 u=x-r,\qquad v=w-r,\qquad A=\|v\|_\infty>2\sigma.
\]
Since $s_r=r$, one has
\begin{equation}\label{rat:nash-displacement}
 F(x)-x=(\|u\|_\infty/\sigma)v-u.
\end{equation}
Taking maximum norms shows that its only zero is $u=0$.
These facts, together with $\lambda^{-1}(0)=\NE(G)$, prove
\begin{equation}\label{rat:fixed-set}
 \Fix(K_G)=\NE(G).
\end{equation}

Figure~\ref{fig:short-routing} shows where one update sends each
maximum-norm contour of a short non-Nash box.

\input{figures/short_routing}

\subsection{Global acyclic routing for all real initial states}

We assign every face and corner to its \emph{closed} box $B_r$.
A visit means that an actual iterate belongs to the box; an exit
means that the next iterate is strictly outside it. On a box boundary
the bump is zero and the formula agrees with the exterior formula,
so this convention changes no update. The center $z$, when short,
has no active box and is covered by the terminal region.

\begin{theorem}[Global acyclic routing and finite-length convergence]
\label{rat:global-routing}
Every real orbit of $K_G$ has finite total variation and converges
to one point of $\NE(G)$. After an optional initial exterior stage,
non-Nash box visits form a finite strictly increasing-length chain.
There is then at most one Nash-box stage, followed by a terminal
or exterior tail if that box is exited.
\end{theorem}
\begin{proof}
\emph{Terminal tails.}
For $x_n\in Z$, put $h_n=\|x_n-z\|_2$ and
$\lambda_n=\lambda(x_n)$. By \eqref{rat:terminal-distance} and the contraction bound
following it, with $c=\min\{1/2,1-\kappa\}>0$, we have
\[
 h_{n+1}\le(1-c\lambda_n)h_n,
 \qquad
 \|x_{n+1}-x_n\|_2\le(2-c)\lambda_n h_n.
\]
Hence
\begin{equation}\label{rat:terminal-length}
 \sum_{n\ge n_0}\|x_{n+1}-x_n\|_2
 \le\frac{2-c}{c}\|x_{n_0}-z\|_2<\infty
 \qquad(x_{n_0}\in Z).
\end{equation}
This telescoping bound covers every relaxation sequence, including
arrest at another Nash point. The point limit is fixed by continuity
and thus Nash by \eqref{rat:fixed-set}.

\emph{Exterior tails.}
Outside $Z$ and the active closed boxes,
$x_{n+1}-w=(1-\lambda_n)(x_n-w)$. Until another region is visited,
the points therefore lie on one segment with a monotone scalar
parameter. If this stage lasts forever, its total length is at most
the initial distance to $w$, and its limit is Nash by continuity
and \eqref{rat:fixed-set}. Otherwise it is a finite prefix ending
at a closed box or $Z$.

\emph{Non-Nash successor chains.}
On a short non-Nash closed box, $\lambda=1$, so one update lies
on $[s_r,w]$. Clearance excludes $B_r$ and every other active
box except possibly $B_{s_r}$. If $s_r$ is not an active center,
there is no box to visit. Otherwise convexity gives
\[
 \{t\in[0,1]:(1-t)s_r+tw\in B_{s_r}\}=[0,t_*],
 \qquad t_*<1.
\]
The successor either lies in this box immediately, including its
boundary, or lies beyond $t_*$. In the latter case every subsequent
exterior relaxation increases the segment parameter, so the box
can never be entered. Thus the next box visited, if any, must be $B_{s_r}$, and
entry occurs at the next iterate. Its center has strictly larger
canonical length by \eqref{rat:strict-height}.
There are fewer than $T$ possible positive integer lengths below
$T$, so the non-Nash chain is finite.

\emph{A stay in a Nash box.}
Write $u_n=x_n-r$, $v=w-r$, $A=\|v\|_\infty>2\sigma$ and
$h_n=\|u_n\|_\infty$. In the closed box,
\begin{equation}\label{rat:nash-iteration}
 u_{n+1}-u_n=\lambda_n\bigl((h_n/\sigma)v-u_n\bigr).
\end{equation}
Choose a coordinate $j$ and a sign $e\in\{-1,1\}$ with $ev_j=A$.
Then
\[
 e(u_{n+1,j}-u_{n,j})\ge(A/\sigma-1)\lambda_n h_n,
 \qquad
 \|u_{n+1}-u_n\|_\infty\le(A/\sigma+1)\lambda_n h_n.
\]
If the orbit remains in the closed box, the signed coordinate is
nondecreasing and bounded between $-\sigma$ and $\sigma$. Therefore
\begin{equation}\label{rat:nash-length}
 \sum_{n\ge n_0}\|x_{n+1}-x_n\|_\infty
 \le2\sigma\frac{A+\sigma}{A-\sigma}<6\sigma.
\end{equation}
Norm equivalence gives finite full-coordinate Euclidean length.
The limit is again Nash. This includes face and corner starts,
zero relaxation, and arrest at a Nash point other than the center.

\emph{A strict Nash-box exit.}
Suppose $x=r+u\in B_r$ and $y=K_G(x)\notin B_r$. Set
$t=\|u\|_\infty/\sigma\in[0,1]$ and $\lambda=\lambda(x)$.
The exit formula is
\begin{equation}\label{rat:exit-formula}
 y=r+(1-\lambda)u+\lambda t v.
\end{equation}
The point $y$ is within $\sigma$ of $r+\lambda t v\in[r,w]$.
Moreover every $(1-a)y+aw$, $a\in[0,1]$, has error
$(1-a)(1-\lambda)u$ from a point of $[r,w]$. The whole subsequent
segment to $w$ is therefore in this $\sigma$-tube, which has distance
greater than $3\sigma$ from all other active centers by
Lemma~\ref{rat:clearance}. It misses all other boxes.

Strict exit supplies a coordinate $k$ and a sign $e'$ with
$e'(y_k-r_k)>\sigma$. Since $e'u_k\le\sigma$,
\eqref{rat:exit-formula} forces $e'tv_k>\sigma$, hence
$e'v_k>\sigma$. Both $y$ and $w$ lie strictly beyond the same
signed face of the old box, so their entire segment misses it.
Until it enters the invariant terminal region, the orbit thus
has an exterior tail and cannot visit any active box. Boundary
equality is not an exit: it remains covered by the closed-box
estimate until a strict exit occurs or the orbit stays forever.

Every initial state is covered by these alternatives. An optional
finite exterior prefix is followed by finitely many increasing-length
non-Nash box visits, at most one Nash-box stage, and a terminal,
exterior, or in-box tail of finite length. Every finite stage adds
only finitely many bounded steps. The entire orbit therefore has
finite length and a point limit, which is Nash by
\eqref{rat:fixed-set}. 
\end{proof}

\subsection{The displacement flow}

We prove the flow conclusion independently. First consider
$\dot x=F(x)-x$. Composing $F$ with Euclidean projection to $X_G$
gives an ambient Lipschitz extension. Its variation-of-constants
formula is
\[
 x(t)=e^{-t}x(0)+\int_0^t e^{-(t-s)}F(x(s))\,ds.
\]
The nonnegative weights sum to one; convexity gives invariance of
$X_G$, and existence and uniqueness are global. In $Z$ the radial
inequality $\frac{d}{dt}\|x-z\|_2\le-c\|x-z\|_2$, together
with $\|F(x)-x\|_2\le(2-c)\|x-z\|_2$, proves convergence to
$z$ and finite length. Outside $Z$ and the active closed boxes, the solution relaxes
exponentially toward $w$ along one segment.

Consider any open exterior time interval after a box visit, with
left endpoint $a$ on $\partial B_r$. On that interval the formula
$x(t)=w+e^{-(t-a)}(x(a)-w)$ stays in the $\sigma$-tube of $[r,w]$,
so it misses every other active box. The intersection of its segment
with $B_r$ is an initial closed parameter interval containing zero.
Because the solution is exterior for parameters immediately above
zero, that intersection contains only zero. The exterior interval
cannot end by reentry into $B_r$. Its only possible end is entry
into $Z$, which occurs in finite time since its limit $w$ lies in
the interior of $Z$. This argument also rules out accumulating
outward-and-inward boundary contacts without a transversality
assumption.

A trajectory cannot stay forever in a non-Nash box. Throughout such
a stay, its forcing values $F(x(t))$ would lie in the convex segment
$[s_r,w]$. Variation of constants makes the distance to that segment
decay exponentially, contradicting its positive clearance from $B_r$.
In a Nash box the signed-coordinate derivative is at least
$(A/\sigma-1)\|x-r\|_\infty$, while the speed is at most
$(A/\sigma+1)\|x-r\|_\infty$. A trajectory staying there forever
therefore has finite length. Its limit is a zero of the continuous
field: otherwise one velocity coordinate would retain a fixed nonzero
sign and magnitude near the limit. This zero is the center $r$.
Thus every unscaled trajectory has
a Nash point limit and finite length. Unlike a discrete jump,
a continuous box exit cannot start a successor-box chain.

The actual field is $\lambda(x)(F(x)-x)$. A Nash initial point is
stationary. Any other trajectory is the unscaled trajectory at
accumulated time
\[
 s(t)=\int_0^t\lambda(x(u))\,du.
\]
If $s(t)\to\infty$, the preceding Nash limit applies. If
$s(t)\to s_*<\infty$, continuity of the global unscaled solution
gives a point endpoint at time $s_*$. There $\lambda=0$, since
a positive limiting value would force $s(t)$ to diverge. The endpoint
is again Nash. A nondecreasing time change cannot increase the total
length of the unscaled trajectory. This proves the flow assertion,
including finite arc length.

\subsection{A single exact evaluator and its bit cost}
\label{rat:exact-costs}

The algebraic preprocessing is one fixed deterministic binary machine
$\mathcal M$. Its input is the game, and its output consists of the dense
coordinate polynomials, their isolating intervals, and the algebraic
contraction data of Lemma~\ref{approx:algebraic-contraction}, including its slope and scaling constants.
It does not output $R,\sigma,w$ or $\epsilon$; these are constructed
after its transition count has been observed.
Its full transition count, including writing its output, is $T=T(G)$.
The machine is fixed independently of the game and of the strategy query.
It is a terminating real-algebraic sampling procedure. In this section $S$ is the explicit
size envelope of the simultaneous-clearance construction, which is
polynomially bounded in $L+T$.

\paragraph{Canonical inputs and the short prescription.}

From the supplied full profile, delete the redundant probabilities and
reduce the remaining fractions by integer gcd to obtain the canonical
encoding of Section~4.1. This takes polynomial time in $L+b(r)$.
The encoding contains $D$ coordinates, each with explicit numerator
and denominator, so $D=O(b_{\mathrm{red}}(r))$. Reduction and deletion
do not increase the total number of integer bits. The self-delimiting
lengths add only linear overhead, giving
$b_{\mathrm{red}}(r)=O(L+b(r))$.

For a short center $r$ with $b_{\mathrm{red}}(r)<T$, its exact rational
Nash test uses the payoff table and its reduced coordinates. If it is
Nash, return $s_r=r$. Otherwise the prescription in Section~4.1 gives
a first reduced coordinate with denominator $2^{b_{\mathrm{red}}(r)+1}$.
It takes $b_{\mathrm{red}}(r)+2$ bits to write this denominator and
polynomial time in $L+b_{\mathrm{red}}(r)$ to form the full output.

The denominator product $A_G$, its bit length $h_G$, and the
cutoff $\epsilon=2^{-h_G-DT-6}$ are defined in the simultaneous-clearance
construction. Lemma~\ref{rat:clearance}(4) gives $J_G(x)>\epsilon$
throughout every closed short non-Nash box. Consequently
$\lambda=1$ on that box, including its boundary.

\paragraph{A bounded simulation with two exact branches.}

On a rational query $r$, canonicalize it and simulate $\mathcal M(G)$
for at most $b_{\mathrm{red}}(r)$ transitions, testing whether it has halted by then.
The evaluator does not need to know $T$ to perform this simulation.
A universal simulation of this fixed machine, with a binary step
counter, has polynomial overhead in $L+b(r)$.

If it has not halted, then $b_{\mathrm{red}}(r)<T$. The query itself is one of the
short centers. Return $r$ if its exact Nash test succeeds, and return
the explicit $s_r$ otherwise. In the Nash case $\lambda(r)=0$.
In the non-Nash case its unique bump has value one, the terminal
cutoff is zero, and $\lambda(r)=1$, so $K_G(r)=s_r$ exactly.
The exceptional center $z$, if rational and short, is Nash and is
handled by the first branch.

If the machine has halted, count its actual transitions to obtain
$T\le b_{\mathrm{red}}(r)$. All written algebraic data now have length $O(L+T)$.
The explicit simultaneous-clearance construction costs a fixed
polynomial in $S$; it is therefore affordable in a fixed polynomial
in $L+b(r)$. Every dyadic constant that it expands has exponent
polynomial in $S$. In particular, the explicit binary representations of
$2^T$, $R$, $t$, $w$, $\sigma$ and $\epsilon$ all fit this budget.

\paragraph{Finding the unique possible active center.}

Set $Q_{\rm rec}=2^T$ and use $\sigma<1/(4Q_{\rm rec}^2)$.
Distinct reduced rationals with denominators at most $Q_{\rm rec}$
differ by at least $Q_{\rm rec}^{-2}$. Hence a query coordinate has
at most one such rational within distance $\sigma$.

If $a/q$ is a candidate, then
\[
 \left|r_j-\frac aq\right|\le\sigma
 <\frac1{4Q_{\rm rec}^2}<\frac1{2q^2}.
\]
If the numbers are unequal, the strict continued-fraction convergent
criterion shows that $a/q$ is a convergent of $r_j$. If they are
equal, it is the final convergent of the finite expansion. Compute
all convergents by the Euclidean algorithm and test their reduced
denominators and exact distances. This includes the coordinates zero
and one. The number of convergents and all arithmetic costs are
polynomial in the query's binary length.

If one coordinate has no candidate, no bump can be active. Otherwise
combine the unique coordinate candidates into a vector $c$, and test
its feasibility, the canonical condition $b_{\mathrm{red}}(c)<T$, and
$\|r-c\|_\infty\le\sigma$. Equality with $z$ is decidable from the
coordinate polynomials and their isolating intervals: a rational
candidate must be the isolated selected root in every coordinate.
Other roots of the same polynomial are excluded by the isolators.
If $c=z$, omit its bump. A candidate at distance exactly $\sigma$
has zero bump and gives the same value as the exterior formula.

There is at most one surviving bump. Evaluate that bump and the
terminal formula, then form $\lambda(r)$ and $K_G(r)$.

\paragraph{Intermediate and output lengths.}

The previous statements are binary bit-cost statements. For clarity,
let $A$ bound the total written preprocessing data, the clearance
constants, and their dense degrees. Then $A\le S^{c_0}$ for a fixed
construction-dependent exponent $c_0$. A degree-$m$ dense polynomial
with coefficient data of length at most $A$, evaluated at a rational
argument of length $B$, has numerator and denominator lengths
$O(A+m(A+B))$. Horner evaluation obtains this bound directly, or one
may use the product of coefficient denominators times the $m$th
power of the input denominator as a common denominator.

Each coordinate of $U$ uses such a univariate evaluation, clipping,
and a simplex projection. The projection sorts polynomially many
rational values and divides only by literal integers bounded by the
number of actions. The terminal squared norm, the single possible
bump, and the final relaxation use a polynomial number of further
arithmetic operations of polynomial total degree. Expected payoff
evaluation similarly uses at most the explicitly supplied table
length times the number of players in rational products and sums.
All intermediate integers have bit length polynomial in $L+b(r)$,
so binary integer arithmetic gives polynomial bounds on the running
time and the length of the exact output.

This proves the uniform bound
\[
 \operatorname{Time}_{\mathcal A}(G,r)
 \le (L+b(r)+1)^{c'}
\]
for a fixed exponent $c'$. The short branch requires only the bounded
simulation and its local prescription. In the long branch
$T(G)\le b_{\mathrm{red}}(r)=O(L+b(r))$ before the evaluator expands
the preprocessing data.

Both branches evaluate the same continuous map $K_G$.

This completes the proof of Theorem~\ref{thm:universal-rational}.

\subsection{The distinction between the two universal families}

For $H_G$, computation time enters through the size of its displacement.
At a pure non-Nash profile $x$, some coordinate of $H_G(x)$ differs
from $x_j\in\{0,1\}$. Writing this output coordinate as $a/b$ in
lowest terms gives $1/b\le |a/b-x_j|\le\delta_G=2^{-T-2}$. The
denominator alone takes at least $T+3$ bits, although at precision
$2^{-p}$ with $p\le T$ the identity approximates $H_G$ uniformly.

For $K_G$, computation time enters through the length of the query.
When $b_{\mathrm{red}}(r)<T$, the evaluator performs a Nash test. After a
negative test the successor depends only on this canonical length and the
action sets. When $b_{\mathrm{red}}(r)\ge T$, the budget covers the preprocessing and at most
one bump in \eqref{rat:F}. Convergence from arbitrary real profiles
also uses the separation of the closed boxes and their routing estimates.

The same one-player games $(1,2^{-m},0)$ give an explicit precision
requirement for this second construction. For all sufficiently large
$m$ with the artificially delayed machine of Section~\ref{sec:universal-approx},
the third pure action $r=(0,0)$ in reduced coordinates is a short
non-Nash center. Its successor has first coordinate $2^{-b_{\mathrm{red}}(r)-1}\le1/4$.
The point $y=(\sigma,0)$ is feasible and lies on the boundary of its
box. There $\lambda(y)=1$ and the bump vanishes, so $K_G(y)=w$. The
unique equilibrium plays the first action, hence $w_1>1-R/16$.
Thus $\|K_G(y)-K_G(r)\|_\infty>1/2$ while
$\|y-r\|_\infty=\sigma$. It follows that
\[
 \log_2\operatorname{Lip}_\infty K_G\ \ge\ \log_2(1/\sigma)-1
 \ \ge\ 2T+3 .
\]
In this implementation $T\ge2^L$, so a requirement of polynomial
logarithmic Lipschitz growth excludes this family. The argument uses
a separated pair of output values in addition to a narrow box.
The theorems establish $\Aap$ and $\Arat$ by different native maps.

%% file: figures/short_routing.tex
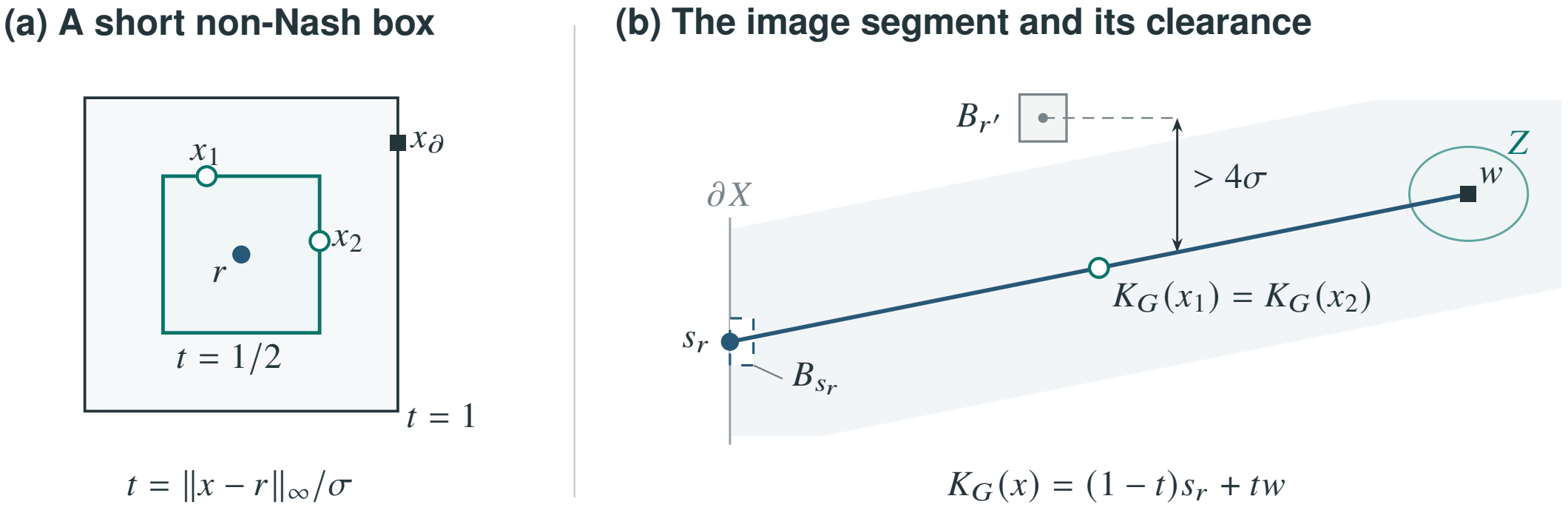
\begin{figure}[htbp]
\centering
\begin{tikzpicture}[
    x=1cm,y=1cm,font=\footnotesize,text=pSevenInk,
    panel/.style={font=\small\sffamily\bfseries,anchor=west,inner sep=0pt},
    labelnode/.style={inner sep=2pt},
    startpoint/.style={circle,inner sep=0pt,minimum size=4.6pt,fill=pSevenBlue},
    shellpoint/.style={circle,inner sep=0pt,minimum size=4.8pt,draw=pSevenTeal,
                       fill=white,line width=.8pt},
    edgepoint/.style={rectangle,inner sep=0pt,minimum size=4.1pt,fill=pSevenInk},
    guide/.style={draw=pSevenGray,line width=.45pt,densely dashed}]
  \node[panel] at (0,4.32) {(a) A short non-Nash box};
  \node[panel] at (5.47,4.32) {(b) The image segment and its clearance};
  \draw[pSevenGray!45,line width=.4pt] (5.11,.10) -- (5.11,4.32);

  \coordinate (r) at (2.13,2.27);
  \draw[draw=pSevenInk,line width=.7pt,fill=pSevenBlue!4]
    (.73,.87) rectangle (3.53,3.67);
  \draw[draw=pSevenTeal,line width=.9pt,fill=pSevenTeal!6]
    (1.43,1.57) rectangle (2.83,2.97);
  \node[startpoint] at (r) {};
  \node[labelnode,anchor=north east] at (2.09,2.24) {$r$};
  \node[shellpoint] at (1.82,2.97) {};
  \node[labelnode,above] at (1.82,2.99) {$x_1$};
  \node[shellpoint] at (2.83,2.39) {};
  \node[labelnode,anchor=west] at (2.87,2.39) {$x_2$};
  \node[edgepoint] at (3.53,3.27) {};
  \node[labelnode,anchor=west] at (3.57,3.27) {$x_{\partial}$};
  \node[labelnode,anchor=north] at (2.02,1.56) {$t=1/2$};
  \node[labelnode,anchor=north west] at (3.53,1.02) {$t=1$};
  \node at (2.12,.20) {$t=\|x-r\|_\infty/\sigma$};

  \coordinate (s) at (6.50,1.49);
  \coordinate (w) at (13.10,2.81);
  \coordinate (mid) at ($(s)!.5!(w)$);
  \coordinate (foot) at (10.50,2.29);
  \coordinate (other) at (9.30,3.49);
  \begin{scope}
    \clip (6.50,.50) rectangle (14.10,3.86);
    \fill[pSevenBlue!6] (5.66,.65) -- (7.34,.65) --
      (13.94,1.97) -- (13.94,3.65) -- (12.26,3.65) --
      (5.66,2.33) -- cycle;
  \end{scope}
  \draw[pSevenGray!75,line width=.55pt] (6.50,.57) -- (6.50,2.60);
  \node[anchor=south,labelnode,text=pSevenGray] at (6.50,2.62) {$\partial X$};
  \draw[draw=pSevenBlue,dashed,line width=.60pt,fill=white] (6.50,1.28) rectangle (6.71,1.70);
  \draw[pSevenGray,line width=.45pt] (6.71,1.28) -- (6.97,1.16);
  \node[labelnode,anchor=west] at (6.97,1.16) {$B_{s_r}$};
  \draw[draw=pSevenTeal!65,line width=.55pt,fill=pSevenTeal!7]
    (13.106,2.812) ellipse [x radius=.53cm,y radius=.42cm];
  \node[labelnode,anchor=south west,text=pSevenTeal] at (13.37,3.09) {$Z$};

  \draw[pSevenGray,line width=.6pt,fill=pSevenGray!9]
    (9.09,3.28) rectangle (9.51,3.70);
  \fill[pSevenGray] (other) circle[radius=1.25pt];
  \node[labelnode,anchor=east] at (9.03,3.49) {$B_{r'}$};
  \draw[guide] (other) -- (10.50,3.49);
  \draw[pSevenInk,line width=.55pt,{Stealth[length=1.25mm]}-{Stealth[length=1.25mm]}]
    (foot) -- (10.50,3.49);
  \node[labelnode,anchor=west] at (10.56,2.97) {$>4\sigma$};
  \draw[pSevenBlue,line width=1.05pt] (s) -- (w);
  \node[startpoint] at (s) {};
  \node[shellpoint] at (mid) {};
  \node[edgepoint] at (w) {};
  \node[labelnode,anchor=east] at (6.42,1.49) {$s_r$};
  \node[labelnode,anchor=north west] at (9.84,2.11) {$K_G(x_1)=K_G(x_2)$};
  \node[labelnode,anchor=south west] at (13.12,2.83) {$w$};
  \node at (9.96,.20) {$K_G(x)=(1-t)s_r+tw$};

\padfigurebounds[6pt]
\end{tikzpicture}
\caption{One-step routing from a short non-Nash box.
In (a), the center $r$ maps to $s_r$, the inner contour to the midpoint of $[s_r,w]$,
and the outer contour to $w$.
In (b), the pale band is the $4\sigma$ neighborhood of $[s_r,w]$ in
the maximum norm on reduced coordinates, clipped to the feasible region.
Lemma~\ref{rat:clearance} places every other short center $r'\ne s_r$
outside this band. The only possible next active box is $B_{s_r}$,
with $b_{\mathrm{red}}(s_r)>b_{\mathrm{red}}(r)$. The outline at $w$ represents the terminal region $Z$.}
\label{fig:short-routing}
\end{figure}

%% file: sections/bimatrix.tex
\section{Compact native dynamics for bimatrix games}
\label{sec:bimatrix}

For two players, exact equilibria admit rational representatives with
polynomially bounded encoding length.  This permits a construction in
which the original strategy coordinates carry a finite computation and
subsequently encode its output.

\begin{theorem}[Compact native bimatrix convergence]
\label{thm:compact-bimatrix}
There is a deterministic polynomial-time algorithm which, given an
explicit rational bimatrix game $G$, produces a polynomial-size circuit
for a continuous rational piecewise-affine map
\[
 T_G:X_G\longrightarrow X_G
\]
such that, for every real $x_0\in X_G$, there is
$e=e(G,x_0)\in\NE(G)$ with $T_G^n(x_0)\to e$.
The circuit uses rational affine operations, minimum, and maximum, with
rational literal coefficients of polynomial bit length.  The same map admits
exact rational evaluation in time polynomial in $|G|$ and the actual
input encoding length, and real-oracle evaluation to absolute error
$2^{-p}$ in time polynomial in $|G|+p$.
If $\NE(G)$ is finite, then $\Fix(T_G)=\NE(G)$.
\end{theorem}

In a degenerate game the update can move a Nash point. For example, in
the zero-payoff $2\times2$ game every profile is Nash, while the update
in \eqref{bima:small} fixes only the finitely many chosen representatives.

The proof has three components.  First, locally recognizable rational
Nash representatives determine where a computational window may close.
Second, a four-dimensional piecewise-affine carrier sends every real
point to a legal terminal of a finite directed computation.  Third, a
moving-window construction couples terminal decoding to strategy
motion, while retaining the carrier's eventual terminal choice.  All
four carrier coordinates are drawn from a chart of one player's
original simplex.

\subsection{Canonical targets and elementary implementation tools}

Write the players' payoff matrices as $A$ and $B$, and their mixed
strategies as $x$ and $y$.  A support pair $(I,J)$ is \emph{realized} if
an equilibrium has exactly these supports.  Consider the rational
polytope in $(x,y,t)$ defined by
\begin{align*}
 &x\in\Delta(I),\quad y\in\Delta(J),\quad 0\le t\le1,
       \qquad x_i\ge t\ (i\in I),\quad y_j\ge t\ (j\in J),\\
 &(Ay)_i=(Ay)_{i'}\ge(Ay)_k
       &&(i,i'\in I,\ k\in A_1),\\
 &(x^{\mathsf T}B)_j=(x^{\mathsf T}B)_{j'}
                       \ge(x^{\mathsf T}B)_k
       &&(j,j'\in J,\ k\in A_2).
\end{align*}
Maximize $t$ and select a vertex of the optimal face lexicographically.
Accept the support precisely when the optimum is positive.  Projecting
an accepted vertex onto $(x,y)$ gives its canonical representative.

\begin{lemma}[Finite targets of bounded height]
\label{bima:targets}
The canonical representatives form a nonempty finite set $Z\subseteq
\NE(G)$ containing a representative of every realized support pair.
There is a polynomially computable bound $b_{\rm rep}=\operatorname{poly}(|G|)$
on all their numerator and denominator lengths.  A representative can
be computed in polynomial time from its support pair.  Moreover an
End-of-Line instance and a polynomial-time decoder can be constructed
from $G$ so that every legal answer decodes to a canonical
representative.
\end{lemma}
\begin{proof}
All displayed conditions are linear.  A positive optimum is equivalent
to realization of the proposed exact support.  Existence of an
equilibrium gives nonemptiness.  A vertex of an optimal face is a vertex
of the original polytope.  Determinant bounds therefore give a
polynomial encoding bound, uniformly over supports, without enumerating
them.  Lexicographic optimization uses polynomially many rational
linear programs \cite{gls}.  For the last assertion use the exact
bimatrix-to-End-of-Line reduction and rational decoding
\cite{ey,cdt}; read the support of the decoded equilibrium and apply
the preceding canonicalization.  The search reduction is used solely
for this endpoint contract.
\end{proof}

The following three circuit constructions implement the local operations.

\begin{lemma}[Affine implementation]
\label{bima:implementation}
The following operations admit polynomial-size rational
 affine/min/max circuits, uniformly in the polynomial-size data
specified below.
\begin{enumerate}
\item Euclidean projection onto a product of probability simplexes.
\item A continuous piecewise-affine function on a compact rational
polytope when a polynomial list of its rational affine pieces and
polyhedral domains is given, with polynomial coefficient lengths.
\item A local affine formula chosen by a polynomial-time Boolean
calculation on an inverse-exponentially accurate read, provided every
reliable read gives the same final value at the original real input,
all coefficient encodings have polynomial length, and the affine
coefficients are either drawn from a list of polynomial size or represented by
integers over a fixed common denominator.
\end{enumerate}
\end{lemma}
\begin{proof}
For a simplex, sort the input coordinates by a comparison network.
The projection is $[z_i-\theta]_+$, where
\[
 \theta=\max_{1\le k\le m}
       \frac{\sum_{j=1}^k z_{(j)}-1}{k}.
\]
Here $z_{(j)}$ are sorted in decreasing order; the divisions are by
literal integers.  Apply this separately to each block.

For the second assertion, let the $i$th domain be $A_i u\le b_i$ and
the formula be $f_i(u)$.  For a scalar output a sufficiently large
rational $K$ gives
\begin{equation}
 f(u)=\max_i\left(f_i(u)-K\sum_j[(A_i u-b_i)_j]_+\right).
 \label{bima:penalty}
\end{equation}
Indeed the penalty vanishes on the correct domain. For each
competing piece $i$, cut each true domain by the signs of all
inequalities defining the domain of $i$.  At a vertex of any resulting bounded rational
cell, either the violation is zero, when continuity gives equality,
or its positive value is at least $2^{-\operatorname{poly}(|G|)}$.
The difference of the two affine values is bounded by
$2^{\operatorname{poly}(|G|)}$.  A determinant bound thus supplies one
$K=2^{\operatorname{poly}(|G|)}$ that works at every such vertex and
hence throughout every cell.  The compiler chooses $K$ from this bound
and applies the formula componentwise.

For the third assertion normalize the read coordinates into $[0,1]^d$.
For requested read error $0<\delta\le1$, use mesh width
$h=2^{-k}$, $k=\lceil\log_2(1/\delta)\rceil$, and let $m_{\rm sh}$ be the least
power of two at least $2d+1$. Use the $2d+1$ offsets $jh/m_{\rm sh}$,
$0\le j\le2d$, applying the same offset in every coordinate. For one
coordinate the strips of half-width $\tau=h/(4m_{\rm sh})$ about the boundaries
of distinct shifted meshes are disjoint. Thus at most $d$ reads meet
a strip, including at the ends of the cube if the meshes are continued
past its boundary.

For a shifted coordinate $y=x_i+jh/m_{\rm sh}$, extract the first $k+1$
fractional binary digits of $y/2\in[0,1)$ by repeated doubling and
subtraction of the extracted bit. Use a piecewise-linear comparator
at $1/2$ with transition half-width $\tau/4$. Every bit boundary
pulls back to a boundary of the shifted mesh. On a read outside its
strips the first comparison has margin at least $\tau/2$ whenever
its threshold is relevant, and successive exact doublings only increase
this minimum margin. Induction gives all bits of $\lfloor y/h\rfloor$
exactly. Subtract the offset from the midpoint of the indicated cell
and clip to $[0,1]$ to obtain $\widehat x_i$ within $h$ of $x_i$.
Both the mesh depth and the bit length of its offsets are polynomial
for the inverse-exponential read accuracies below.
Unroll the specified Boolean algorithm on each fixed-length word,
using $\min$, $\max$, and $1-b$ for Boolean gates.  Time bounds and
clipping make all branches total, including unreliable ones.
Evaluate its proposed affine formula at the \emph{original input},
then take a coordinatewise median.  A strict majority equals the
intended answer exactly.

On a bounded nonnegative wire $u\le M$ and an exact bit $b$,
$ub=\min(u,Mb)$.  Signed wires are separated into positive and
negative parts.  Binary expansion therefore implements multiplication
by a decoded integer, and selection among polynomially many literal
affine maps.  In the fixed-denominator case a single literal reciprocal
supplies the scale.
\end{proof}

The compiler first inspects the two action counts. A player with $m$
actions supplies $m-1$ independent probability coordinates. Four window
coordinates therefore require at least five actions in that block.
If both players have at most four actions, there are at most
$(2^4-1)^2$ nonempty support pairs, so Lemma~\ref{bima:targets}
allows a bounded enumeration of all supports.  Choose $z_0\in Z$ and
put
\begin{equation}
 a(x)=\min_{z\in Z}\|x-z\|_\infty,\qquad
 T(x)=\Pi_{X_G}\bigl(x+
        \operatorname{clip}_{[-a(x),a(x)]}(z_0-x)\bigr).
 \label{bima:small}
\end{equation}
Outside $Z$ the preprojection step moves at least one coordinate
strictly toward $z_0$ and none away from it.  Projection cannot
increase distance to $z_0$.  Thus $\|x-z_0\|_2^2$ decreases strictly
outside $Z$.  Compactness and continuity force every accumulation
point into $Z$.  The displacement tends to zero, and a sequence with
vanishing displacement whose accumulation set is finite has a single
limit.  This proves the theorem in this bounded-action case, including
zero-dimensional factors.

\subsection{A native chart and exact local completion}

In the remaining case one player has at least five actions.  Four
successive simplex-to-prism changes of coordinates give
\begin{equation}
 \Psi:P\times[0,1]^4\longrightarrow X_G,
 \label{bima:chart}
\end{equation}
a rational PL homeomorphism. The base coordinates $p\in P$ include
the opponent's entire strategy, and $\dim P=\dim X_G-4$.

A single change maps the standard ordered triangulation
of $\Delta^{j-1}\times[0,1]$ onto $\Delta^j$.  Let $B_i,T_i$ be
its lower and upper vertices, $b_i$ the old simplex vertices, and $e$
the new vertex.  Set
\[
 B_i\mapsto b_i,\qquad T_0\mapsto e,\qquad
 T_i\mapsto(e+b_i)/2\quad(i>0).
\]
The ordered prism simplexes map to the successive subdivision of the
edges $[e,b_i]$.  Their interiors are disjoint and their union is the
simplex.  Both directions have rational affine formulas.  Four is a
fixed number, so the number of pieces after composition is polynomial.
Lemma~\ref{bima:implementation} compiles both directions.

Choose a polynomial bit bound $b_{\rm chart}\ge b_{\rm rep}$ covering the canonical
representatives, their chart images, the common denominators of their
projected coordinates, all chart coefficients, and all affine
completion formulas constructed below.  Let $Z_P$ be the finite set
of distinct projections of $\Psi^{-1}(Z)$, and write each
$z\in Z_P$ canonically as $N_z/D_z$, with an integer vector $N_z$
and a positive integer $D_z$.  Distinct centers are separated in
maximum norm by at least $2^{-2b_{\rm chart}}$, after enlarging $b_{\rm chart}$ if necessary.

\begin{lemma}[Recognizable centers and a finite family of affine completions]
\label{bima:recognition}
One can compile continuous rational PL maps
$r:P\to[0,1]$ and $c:P\to[0,1]^4$, with polynomial-size circuits
and rational coefficients of polynomial bit length, such that
\begin{gather}
 r(p)=\min\{1,\min_{z\in Z_P}C\|D_zp-N_z\|_\infty\},
 \qquad r^{-1}(0)=Z_P,                                      \label{bima:r}\\
 0\le c_i(p)\le1-r(p),\qquad
 \Psi(z,c(z))\in\NE(G)\quad(z\in Z_P).                      \label{bima:c}
\end{gather}
Here $C=2^{\operatorname{poly}(|G|)}$ is computed without listing
$Z_P$.  Whenever $r(p)<1$, a local Boolean calculation also identifies
the canonical integer word of the active center and a preferred
representative above it.
\end{lemma}
\begin{proof}
Let $K_\Psi\ge1$ bound the maximum row-sum norm of the linear parts of
all affine chart formulas, including their extensions off their cells.
Choose a power of two $C$ with $4/C<2^{-2b_{\rm chart}}$ and
$3K_\Psi/C<2^{-b_{\rm chart}-2}$. These bounds have polynomial binary length.
Use $\delta=1/(4C)$ in Lemma~\ref{bima:implementation}. For each
reliable read $\widehat p$ and each affine chart piece,
enumerate the sign cells of
\[
 \Psi_i(\widehat p,q)-2^{-b_{\rm chart}-1},\qquad q\in\mathbb R^4.
\]
An arrangement of polynomially many affine hyperplanes in fixed
dimension four has polynomially many cells; rational linear
feasibility tests enumerate their sign patterns.  Constant expressions
and lower-dimensional cells may be retained.  Each sign pattern
proposes a support.  Apply the support LP to that support, compute its
canonical representative and projected center, and retain centers
within $2/C$ of the read.  All inputs and outputs in this calculation
have polynomial bit length.

If $r(p)<1$, its active center $z$ satisfies $\|p-z\|_\infty<1/C$.
Hence $\|\widehat p-z\|_\infty<5/(4C)$, and no other center passes the
$2/C$ filter. For each representative above $z$, take its completion
$q_*$ and any chart cell containing $(z,q_*)$. At that point each
positive probability is at least $2^{-b_{\rm chart}}$, and all others are zero.
The affine formula of this cell, evaluated at $(\widehat p,q_*)$,
changes each value by at most $5K_\Psi/(4C)<2^{-b_{\rm chart}-2}$, even if the
new point lies outside the cell. The signs relative to $2^{-b_{\rm chart}-1}$
therefore reproduce this support exactly. Enumeration uses the whole
affine extension in $q$, so this sign pattern is tested. Extra patterns
are harmless: each is checked by the original support LP and the
projected-center filter. Every reliable read consequently recovers the
same set of representatives above $z$ and selects the same
lexicographically preferred one. When $r(p)=1$, a retained center gives scale one after clipping at
the original $p$, and the empty-list branch returns the same scale.
The completion cap $1-r(p)$ is then zero, giving $c(p)=0$.

To construct the completion, fix a chart and the preferred canonical
LP vertex above $z$.  On the slice $p=z$, this point is a vertex in
the five variables $(q,t)$ of the support LP intersected with the
chart.  Otherwise a nonzero direction annihilating the active rows
would give two opposite feasible displacements in that chart, whose
affine images contradict extremality of the original LP vertex.
Thus five independent tight rows determine $(q,t)$.  The possible
rows consist of chart inequalities, probability-zero rows,
probability-margin rows, the bound on $t$, and payoff-tie or
best-response rows.  Over all supports this is a polynomial list:
pairwise comparisons of actions suffice for the last group.
Because the game has two players and $p$ includes the opponent's entire
strategy, the coefficients of $q,t$ in these rows depend only on the game
and the chart. The right-hand sides are affine in $p$.

Enumerating all five-row subsets and discarding singular ones gives a
family of polynomially many rational affine formulas $q=L_j(p)$. The
inverse matrices have rational entries of polynomial bit length.
A deterministic choice of tight rows selects a formula for which
$L_j(z)$ equals the preferred completion.
Set
\[
 c(p)=\operatorname{clip}_{[0,1-r(p)]^4}L_j(p)
\]
in its active neighborhood, and set $c=0$ where $r=1$.
Different active centers have disjoint neighborhoods, and clipping
forces $c\to0$ on their boundaries.  Thus $c$ is continuous, and at
$r=0$ it is exactly the required completion.

Finally apply the shifted-read and median construction of
Lemma~\ref{bima:implementation}.  All reliable branches calculate the
same $r,c$ at the original $p$.  The products $D_zp_i$ use decoded
integer bits, and $L_j$ is selected from the finite family of affine formulas.
The resulting affine/min/max circuit computes both maps exactly.  If $P$ has dimension zero, it has one center and
$r=0$; its completion is obtained by the same fixed-dimensional LP
procedure.
\end{proof}

\subsection{Acyclic directed computation}

An End-of-Line instance provides predecessor and successor circuits
on $N=2^\ell$ labels, with edges checked in both directions, a known
source $0$, and a decoder at every other nonisolated endpoint.  An
immediate failure of the promised source condition is tested first
and represented by a two-vertex path carrying its decoded answer.
Let $\operatorname{Ans}(v)$ test whether $v$ is a legal original answer other than $0$.

A base point on a directed cycle would follow the cycle forever.
We remove such components before constructing the all-start carrier.

\begin{lemma}[Local cycle elimination]
\label{bima:acyclic}
A polynomial-time transformation produces a graph of finite disjoint
directed paths and isolated vertices, with an explicitly specified source and
a polynomial-time decoder at every other nonisolated endpoint.
\end{lemma}
\begin{proof}
Use labels $(v,j)$ with $0\le j\le N$.  For $j<N$ include
\[
 (v,j)\longrightarrow(v+1\bmod N,j+1)
 \quad\text{if and only if }\operatorname{Ans}(v)=0.
\]
At level $N$ return to level zero along the original edges:
$(v,N)\to(w,0)$ when $v\to w$ is an original edge.  If $v$ was
originally isolated, add $(v,N)\to(v,0)$.  Each level transition is
a partial injection, so indegree and outdegree are at most one.
A missing scan edge exposes the answer $v$ at one of its endpoints.
A missing return edge exposes an original source or sink; the added
returns handle originally isolated labels.  Vertices isolated on both
sides may be ignored.  The sole nonisolated endpoint exempt from
decoding is $(0,0)$.

A directed cycle would have to traverse a complete scan from level
zero to level $N$, visiting all original labels.  At least one legal
answer occurs on the original path from $0$, and the corresponding
scan edge has been removed.  Hence no cycle survives.  Labels,
edge tests, and endpoint decoders have polynomial length and size.
\end{proof}

Let $N_{\rm lab}$ bound the number of transformed labels and
choose a power of two $M>2(N_{\rm lab}+1)$.  Its logarithm is polynomial.
Number the possible labels and assign the node position
$(l_v,l_v,M/2)$, where $l_v=v+1$.  Route $v\to w$ by the
axis-aligned segments shown in Figure~\ref{fig:cone-routing},
\[
 (l_v,l_v,M/2)\to(l_v,l_v,3M/4)
 \to(l_v,l_w,3M/4)\to(l_v,l_w,M/4)
 \to(l_w,l_w,M/4)\to(l_w,l_w,M/2).
\]
Split at integer lattice points and scale spatial coordinates by
$M^{-1}$.  The resulting union of polygonal paths is denoted
$\Gamma\subset[0,1]^3$.  Nonincident grid features are separated
by at least $M^{-1}$.  Upper shelves identify their outgoing label
by the first coordinate; lower shelves identify their incoming label
by the second.  The only interior vertical column of $v\to w$ is indexed by
$(l_v,l_w)$. It can meet an upper horizontal segment only with the
same outgoing label, and a lower horizontal segment only with the same
incoming label. Each such label has at most one edge of the relevant
type. Diagonal columns $(l_v,l_v)$ belong only to the two incident
half-segments at node $v$. Thus the routes intersect only at shared
endpoints. A constant-size grid neighborhood is decoded by a bounded
number of predecessor and successor queries.

\input{figures/cone_routing}

\subsection{A discrete cone carrier from every real initial point}

For $v\in\Gamma$ and $0\le s\le1$ write $v[s]=(sv,s)$, and set
\[
 K=\{v[s]:v\in\Gamma,\ 0\le s\le1\}\subset[0,1]^4.
\]
The point at $s=0$ is the common apex.  Denote the designated source
by $c_*$.  The legal terminal set consists of every sink at height
one and every non-designated source at height $1/2$.

\begin{lemma}[All-start discrete carrier]
\label{bima:carrier}
There is a uniformly compiled rational affine/min/max map
$H:[0,1]^4\to[0,1]^4$ such that every real initial point reaches
one legal terminal after finitely many iterates. The terminal
neighborhoods have a common inverse-exponential radius $\omega>0$,
are pairwise disjoint, and have the following properties:
\begin{enumerate}
\item Near a sink $\xi$, $H$ is identically $\xi$.
\item Near a non-designated source $\xi=v[1/2]$, if $s$ is the height of
      the retracted input, then $H(a)=v[2s-1/2]$.
\item Terminal labels, their dyadic coordinates, and a distance tent
      supported in these neighborhoods are locally readable by
      polynomial circuits.
\end{enumerate}
The compiler and literal sizes are polynomial in the succinct graph
description.
\end{lemma}
\begin{proof}
\emph{Retraction.}  Take a regular spatial grid triangulation containing
all path edges, and barycentrically subdivide it.  At a barycenter of
a face lying in $\Gamma$, assign the value $(b,1)$; at every other
barycenter assign zero.  Extend affinely over each subdivided simplex,
calling the result $J_\Gamma$.  The marked faces in a simplex form a nested
chain.  Their barycenters therefore lie on one path edge, or at one
path vertex.  Consequently $J_\Gamma$ takes values in $K$ and is the
identity on the path at height one.  For $(u,s)\in[0,1]^3\times[0,1]$
first clip $u$ into $[0,s]^3$, then take the perspective of $J_\Gamma$:
\[
 R(u,s)=sJ_\Gamma\!\left(\operatorname{clip}_{[0,s]^3}(u)/s\right)
 \quad(s>0),\qquad R(u,0)=0.
\]
This is a retraction onto $K$.  If an affine/min/max circuit computes
$J_\Gamma$, its perspective is computed by replacing constants by those
constants times $s$ and input wires by the clipped $u$.  At $s=0$
all scaled wires are zero.

\emph{Layer map.}  Define a PL map $F:K\to K$ on four layers.
The apex and $c_*[1/4]$ go to $c_*[1]$, while every other path
vertex $v[1/4]$ goes to the apex.  At the heights $3/4,7/8,1$ send
$v$ respectively to its predecessor, itself, and its successor, all
at height one, truncating at endpoints.  Below $1/4$, interpolate
on the cone triangles.  For each oriented edge $v\to w$, triangulate
the three successive frusta by the diagonals
\[
 v[3/4]w[1/4],\qquad
 w[3/4]v[7/8],\qquad
 w[7/8]v[1].
\]
Here is the complete interpolation check. Write $a=1/4$, $b=3/4$,
$c=7/8$ and $d=1$ in the following table only. Let $O$ be the apex,
$P$ the predecessor of $v$, and $N$ the successor of $w$, truncated
at path endpoints. Write $C_*=c_*[1]$ and $E=C_*$ if $v=c_*$,
$E=O$ otherwise. A bare path vertex in the image column denotes the
corresponding point at height one. Since $w$ has a predecessor,
$w\ne c_*$. Figure~\ref{fig:native-window}(a) shows the three diagonals.
\begin{center}
\begin{tabular}{@{}lll@{}}
\toprule
Input triangle & Vertex images, in order & Containing face or edge\\
\midrule
$O,v[a],w[a]$       & $C_*,E,O$ & designated ray\\
$v[a],w[a],v[b]$    & $E,O,P$   & ray to $P$\\
$w[a],v[b],w[b]$    & $O,P,v$   & cone over $[P,v]$\\
$v[b],w[b],v[c]$    & $P,v,v$   & base edge $[P,v]$\\
$w[b],v[c],w[c]$    & $v,v,w$   & base edge $[v,w]$\\
$v[c],w[c],v[d]$    & $v,w,w$   & base edge $[v,w]$\\
$w[c],v[d],w[d]$    & $w,w,N$   & base edge $[w,N]$\\
\bottomrule
\end{tabular}
\end{center}
In the second row, $E=C_*$ implies $P=v=c_*$, so its image still lies
on a single ray. On an edge shared by triangles, the two affine maps
interpolate the same two endpoint images. This also covers radial
edges shared by consecutive path segments. All rows thus define one
continuous map into $K$. Set $H=F\circ R$.

\emph{Termination.} At heights $s\ge3/4$ the image is on the base.
There, each oriented edge maps affinely onto the next edge, truncated
at the sink, so every point reaches its sink. At $s\le1/4$ the image
is on the designated ray. Every point on that ray maps to the base:
all its layer vertices have base images, on the edge from $c_*$ to its
successor. The two middle triangles over the first edge of the
designated path also map entirely to that ray, because $P=v=c_*$.
For every other middle frustum the lower vertices map to height zero
and the upper vertices to height one, giving
\begin{equation}
 s^+=2s-\tfrac12.                                      \label{bima:height}
\end{equation}
Thus $|s-1/2|>0$ doubles at each middle-band step until the orbit
leaves that band or reaches the designated first edge.

On the remaining slice $s=1/2$ take an edge $v_j\to v_{j+1}$ with
$j\ge1$, indexed from the source $v_0$. Write $\theta\in[0,1]$ for
its normalized edge fraction. In affine coordinates $(s,s\theta)$ the
middle diagonal joins $(3/4,0)$ to $(1/4,1/4)$, meeting the slice at
$\theta=1/4$. For $\theta\le1/4$ the second table row gives
$v_{j-1}[1/2]$. For $\theta\ge1/4$ the barycentric weight at
$w[1/4]$ is $1/2$; if $\lambda$ is the weight at $w[3/4]$, then
$\theta/2=1/8+3\lambda/4$. The output has height $1/2$ and normalized
fraction $2\lambda=(4\theta-1)/3$ on $[v_{j-1},v_j]$. In both cases
the new path index is at most $j+\theta-1$. The two formulas agree
at $\theta=1/4$ and at shared path vertices. Thus the orbit reaches
the first edge after finitely many steps. There both middle triangles
map to the source ray. A non-designated source gives height $1/2$, a
legal terminal; the designated ray leads to the base as above.

\emph{Terminal neighborhoods.} The retraction is a rational PL circuit
as detailed below. Obtain an upper bound $L_R\ge1$ on its global
maximum-norm Lipschitz constant by the row-sum bound of
Lemma~\ref{lem:pl-costs}; choose a power of two for $L_R$.
Set $\beta=1/(64M)$ and $\omega=\beta/(2L_R)$. For a terminal $\xi$,
$\|a-\xi\|_\infty\le\omega$ implies
$\|R(a)-\xi\|_\infty\le\beta$. Write $R(a)=(sy,s)$ and
$\xi=(s_0v,s_0)$, $s_0\in\{1/2,1\}$. Then
$\|y-v\|_\infty\le2\beta/(s_0-\beta)<5\beta$.
Grid separation puts $y$ on the unique incident edge (or at $v$).
At a source $s$ lies in the middle band and the image is exactly
$v[2s-1/2]$. At a sink $s>15/16$; the edge fraction measured back from
the sink is at most $5M\beta<1/2$. In the top frustum, the triangle
with vertices $w[7/8],v[1],w[1]$ adjacent to the sink contains the half-edge nearest
$w$ at every $s\ge15/16$: its normalized width from $w$ is
$(s-7/8)/(s/8)\ge1/2$. Its vertex images all equal the sink.
This proves the two neighborhood formulas, including endpoints on
the boundary of the cube.

Distinct terminal centers are separated by at least $1/(2M)$.
Use the tents $[1-\|a-\xi\|_\infty/\omega]_+$ in the input cube.
For a reliable mesh read of accuracy $\omega/4$, enumerate the
terminal candidates within $2\omega$ of the read. The sink and source
heights are fixed, and their first coordinates are $l/M$ and
$l/(2M)$, respectively, so a constant number of integer labels
suffices; test the endpoint condition locally. Each active tent is
found uniquely, and any candidate outside its tent contributes zero
at the original input. This implements the tents by the median rule.
Using a wider plateau equal to one on the closed $\omega$-ball,
with support in the $2\omega$-ball, gives continuous extensions of
all terminal bits: take the smaller of the candidate's bit and the
plateau value. These extensions are exact throughout the active tent. Use a
read of accuracy $\omega/4$ and candidate radius $3\omega$ for
this wider plateau.
\par
\emph{Succinct compilation.}  Spatial dimension is three, so one
constant-size grid patch contains all faces relevant to any local
interpolant.  Polynomial-time Boolean queries identify those faces
and their vertex images.  The shifted-read construction of
Lemma~\ref{bima:implementation} evaluates the corresponding local
affine templates at the original input and takes medians of final
outputs.  For the spatial triangulation take read accuracy $1/(8M)$ and
include the read's grid cube and all its immediate neighbors. Every
reliable patch then contains the true input, including any face
incident to it. Within the patch use the polyhedral-domain formula
\eqref{bima:penalty} at the true input. Reliable reads may name different
patches but give the same interpolated value there. After translating
the grid label and scaling by $M$, the grid simplexes and their
barycentric subdivisions have finitely many fixed rational templates.
For a frustum over an axis edge the corresponding coordinates are
$s$ and the signed edge component of $Mu-sj$, where $j$ is its start
vertex in grid units. Its fixed rational triangles are the ones in the
table. Their denominators, powers of $M$ and the literal scales have a
common multiple of polynomial bit length. Integer labels and vertex
coordinates are implemented by bit-gated affine operations.

For the layer map at height at least $1/8$, use the perspective of a
spatial read.  A reliable decoded bit is now $sb$; the expression
$\operatorname{clip}_{[0,1]}(8sb)$ recovers $b$ exactly.  Local
physical coordinates such as $Mu-sj$, with an integer patch label
$j$, are computed by bit gating.  Selection among the finitely many
local faces uses \eqref{bima:penalty}.  Below height $1/4$, the image
is $c_*[1]$ times
\[
 1-4s+4s\chi(v),
\]
where $\chi$ is the barycentric hat of the designated source on the
path; its perspective is an affine/min/max expression.  On the
overlap the two formulas agree. Clip each candidate output
componentwise to $[0,1]$, which preserves its value on its region of
validity. The two formulas can then be glued componentwise by
$\min(v,1-\gamma)+[w-1+\gamma]_+$ as a clipped transition
$\gamma$ changes from zero to one.  Outside the overlap this selects
the applicable formula; inside it returns the common value.
Medians of reliable patch formulas give exact values at all seams.
\end{proof}

\subsection{Transport in a moving native computational window}

We now couple the carrier to the base coordinates $p$.
For $(p,q)\in P\times[0,1]^4$ put
\begin{equation}
 u=\operatorname{clip}_{[0,r(p)]^4}(q-c(p)).              \label{bima:u}
\end{equation}
For the analysis at $r=r(p)>0$, write $a=u/r$. The circuit computes
$rH(a)$ and each scaled carrier read directly from $u$ and $r$ by
homogeneous lifting.  Let $g(a)$ be the terminal distance tent, supported in the
neighborhoods of Lemma~\ref{bima:carrier}, and put $h=rg(a)$.
A positive tent has one legal decoded terminal $\xi$, with associated
projected target $z\in Z_P$.

\begin{lemma}[Safe decoded strategy motion]
\label{bima:motion}
For a sufficiently small rational $\kappa>0$ of polynomial bit length, one can
compile a continuous PL displacement $d$ such that
\begin{enumerate}
\item $|d_i|\le\kappa h$, and $d=0$ off the terminal tents;
\item whenever $h>0$, each nonzero $d_i$ has the sign of $z_i-p_i$
      and satisfies $|d_i|\le|z_i-p_i|$;
\item at an exact terminal and positive scale, at least one $d_i$
      is nonzero;
\item for $p'=\Pi_P(p+d)$ and $r'=r(p')$,
      $3r/4\le r'\le5r/4$.
\end{enumerate}
All coefficients and the circuit size have polynomial bounds.
\end{lemma}
\begin{proof}
Choose a dyadic $\epsilon>0$ with
\[
 4\epsilon C\max_zD_z<\tfrac12.
\]
The denominator bound of Lemma~\ref{bima:targets} supplies this choice
without knowing $Z_P$. Use mesh width at most $\epsilon$ in
Lemma~\ref{bima:implementation}. Using three shifted bit reads of the single coordinate $p_i$ and bit
gating by $r$, form an approximation to $rp_i$ with absolute error
at most $\epsilon r$. At least two reads satisfy this bound, so their
median satisfies it as well. These approximate branch values need not
agree exactly; here the median preserves an error bound, whereas the
center-recognition median in Lemma~\ref{bima:recognition} joins exact
matching formulas.  A dyadic approximation to the terminal's
coordinate gives $rz_i$ with the same error bound.  Their difference
has error at most $2\epsilon r$ relative to $r(z_i-p_i)$.
Remove the dead band $[-2\epsilon r,2\epsilon r]$ by soft
thresholding and cap by $\kappa h$.  The result has the correct sign,
never overshoots, and is nonzero whenever $|p_i-z_i|>4\epsilon$
and $h>0$.  This operation uses affine/min/max gates: bits of a
rational target are generated by the polynomial endpoint decoder,
and the only real scaling is by a decoded bit.

If all coordinate differences are at most $4\epsilon$, then
$r<1/2$.  The local recognition of Lemma~\ref{bima:recognition}
recovers this same center.  Where its canonical integer word agrees
with the terminal's target word, also permit the movement
\[
 \eta(N_{z,i}-D_zp_i),\qquad \eta\max_zD_z\le1,
\]
capped in magnitude by $\min\{\kappa h,1-r,r\}$.  It is sign-correct
and nonovershooting, and at positive scale is nonzero in a coordinate
unless $p=z$.  Equality of two scaled bit words with entries zero or
$r$ is recognized by
\[
 [r-\max_j|b_j-b'_j|]_+.
\]
An extra gate cap by this value disables the exact movement when the
words disagree. On $r<1$ the center word is determined by every
reliable read of $p$; evaluate the displayed affine movement at $p$
with that unscaled word. On $h>0$ the terminal word is also uniquely
determined. If $r=1$ or $h=0$ the cap makes this second movement
zero for every proposal. Thus the corresponding median joins
identical final values, including on the boundaries. For
sign-compatible proposed coordinate displacements $a,b$, take
$\max\{0,a,b\}-\max\{0,-a,-b\}$. This continuous PL formula selects
the larger magnitude with its sign, including ties and zero.

The scale in \eqref{bima:r} has a computable Lipschitz bound at most
$C\max_zD_z$ in maximum norm.  Projection is nonexpansive in
Euclidean norm. Let $d_P$ count the coordinates in the chosen
representation of $p$. Since $\|d\|_2\le\sqrt{d_P}\,\kappa r$, choosing
a positive dyadic $\kappa\le(4C\,2^{b_{\rm chart}}\max\{1,d_P\})^{-1}$ ensures
$|r(p')-r(p)|\le r/4$.  This proves the last assertion, including
strict positivity of the next scale when the current scale is positive.
\end{proof}

We now transport an exact terminal across a change of window scale.  Let $b_{ij}$ be soft
scaled bits of the dyadic terminal coordinate $\xi_i$, equal to $r$
times its exact bits whenever its tent is active.  They may be bounded
arbitrary extensions when it is inactive.  Define
\[
 A_i(t)=\sum_j2^{-j}\min\{t,2b_{ij}\}.
\]
There are polynomially many bits.  For an active terminal and
$t=r,r'$, the scale bound gives $A(t)=t\xi$.
The complete update is
\begin{align}
 p'&=\Pi_P(p+d),                                           \label{bima:pupdate}\\
 q'&=c(p')+\operatorname{clip}_{[0,r']^4}
       \bigl(rH(a)+A(r')-A(r)\bigr) \quad(r>0),             \label{bima:qupdate}\\
 (p',q')&=(p,c(p))\quad(r=0).                              \label{bima:zero}
\end{align}
Both $c(p')$ and the clipped summand have nonnegative coordinates
whose sum per coordinate is at most one.  Thus this is a selfmap of
$P\times[0,1]^4$.  Homogeneous lifting and the scale bound make the
formula continuous at $r=0$ and affine/min/max computable.

Figure~\ref{fig:native-window} shows the critical slice of the carrier
and the position of a captured terminal as the native window changes scale.

\input{figures/native_window}

\begin{lemma}[Eventual terminal choice]
\label{bima:terminal-choice}
For every real initial state, either the scale is zero and the update
sets the strategy to a Nash representative, or, after finitely many steps, one
legal terminal label is fixed and
\[
 q_n=c(p_n)+r(p_n)\xi
\]
holds for all subsequent iterates.
\end{lemma}
\begin{proof}
After the first update the state lies in its computational box.
Outside all active terminal tents $d=0$, so $p'=p$, $r'=r$, and
the correction $A(r')-A(r)$ cancels exactly.  The normalized state
then takes one exact carrier step.  It therefore reaches a terminal
tent in finite time by Lemma~\ref{bima:carrier}.

Inside a tent the corrected normalized successor is
\begin{equation}
 a'=\xi+\frac{r}{r'}\bigl(H(a)-\xi\bigr).               \label{bima:normalized}
\end{equation}
At a sink $H(a)=\xi$, so the unclipped value is the sink itself.
For a non-designated source $\xi=v[1/2]$, the retracted height
satisfies $|s-1/2|\le\beta$. The unclipped value is $v[s']$ with
$s'=1/2+2(r/r')(s-1/2)$. Thus
$|s'-1/2|\le8\beta/3<1/4$. Because $v\in[0,1]^3$, this point
lies in the cube even if a coordinate of $v$ is on the boundary.
Consequently no clipping occurs in either case. Any
nonzero radial height displacement from $1/2$ is then multiplied,
while the tent remains active, by
\[
 \frac{2r}{r'}\ge\frac85.
\]
It leaves the small tent after finitely many steps.  At the exit it
is still in the middle band on that source's ray, so the unperturbed carrier
sends it to the base or to the designated reset and then to a sink.
On the exiting source ray the absolute height deviation continues to
double, so the orbit cannot reenter that tent. Other source tents are
separated by the grid spacing near height $1/2$. The reset ray meets
none of them, and the base lies outside their height range. If the radial displacement is zero, the
normalized state remains at the non-designated source, a legal terminal.  Thus every orbit makes a final legal choice after a finite
transient.  This argument includes starts exactly on the critical
slice and every malformed computational input.
\end{proof}

\begin{proof}[Proof of Theorem~\ref{thm:compact-bimatrix}]
The bounded-action case was proved in \eqref{bima:small}.  Otherwise
compile \eqref{bima:pupdate}--\eqref{bima:zero} and conjugate it by
$\Psi$.  Fix a trajectory.  From a zero-scale state the update sets the strategy to a Nash
representative and fixes it thereafter.  Otherwise apply
Lemma~\ref{bima:terminal-choice} and let $z$ be the projected target
of its final terminal label.

At every positive-scale step on this terminal section, $d$ is
nonzero, coordinatewise directed toward $z$, and nonovershooting.
Consequently
\[
 \|p+d-z\|_2^2<\|p-z\|_2^2.
\]
As $z\in P$, projection preserves this strict improvement.  The
reduced map on the invariant terminal section is continuous,
including where $r=0$.  Were a positive-scale accumulation point
present, continuity would supply a strictly positive decrease on an
infinite subsequence, contradicting convergence of the nonincreasing
squared distances.  Hence every accumulation point of $p_n$ lies
in the finite set $Z_P$.

Moreover $\|p_{n+1}-p_n\|_2\le
\sqrt{d_P}\,\kappa r(p_n)\to0$, where $d_P$ counts the base coordinates.
A bounded sequence with
vanishing displacement and finite accumulation set has a single
limit: two disjoint small neighborhoods visited infinitely often
would force intervening points outside them and an additional
accumulation point.  Thus $p_n\to p_\infty\in Z_P$, and
\[
 \|q_n-c(p_n)\|_\infty\le r(p_n)\to0
\]
gives $q_n\to c(p_\infty)$.  By \eqref{bima:c}, applying $\Psi$
yields the Nash limit $\Psi(p_\infty,c(p_\infty))$. The proof allows
$p_\infty$ to be a center other than the target $z$ of the final
terminal: the window closes at every center, and $c$ supplies a Nash
completion at each of them.

For finite $\NE(G)$, a realized support pair cannot contain two
different equilibria: its two best-response polyhedra form a product,
and two points would produce a nontrivial equilibrium segment.
Likewise, two distinct equilibria with the same base coordinates $p$
have the same opponent strategy and give an equilibrium segment in the
strategy of the player whose simplex supplies the four carrier coordinates.
Therefore all Nash points occur among the chosen representatives
with distinct projections and are fixed by \eqref{bima:zero}.
Conversely every fixed point is Nash by the all-start convergence
property.

All constituent circuits have polynomial size and rational literal
coefficients of polynomial bit length. The compiler unrolls the local
Boolean subroutines on polynomial-length labels. The evaluation bounds
follow from Lemma~\ref{lem:pl-costs}.
\end{proof}

The support LP, fixed-dimensional arrangements, bit readers and PL
simulation are classical \cite{ey,cdt,bbkt}. In this construction,
the cone carrier brings every real initial state to a legal terminal.
The moving window transports the captured terminal as the four
borrowed coordinates converge to their equilibrium values.

%% file: figures/cone_routing.tex
\begin{figure}[htbp]
\centering
\begin{tikzpicture}[
  x={(.78cm,0cm)},y={(.44cm,.20cm)},z={(0cm,.65cm)},
  font=\footnotesize,text=pSevenInk,
  seg/.style={line width=.82pt,line cap=round},
  direction/.style={seg,-{Stealth[length=1.85mm,width=1.40mm]}},
  level/.style={draw=pSevenGray,densely dashed,line width=.42pt},
  labelmark/.style={inner sep=2pt}]
  \coordinate (v) at (0,0,2);
  \coordinate (a) at (0,0,4);
  \coordinate (b) at (0,4,4);
  \coordinate (c) at (0,4,0);
  \coordinate (d) at (4,4,0);
  \coordinate (w) at (4,4,2);
  \foreach \height in {0,4}{
    \draw[level] (-.70,-.80,\height) -- (4.65,-.80,\height)
      -- (4.65,5.00,\height) -- (-.70,5.00,\height) -- cycle;
  }
  \foreach \from/\to/\ink in {v/a/pSevenInk,a/b/pSevenBlue,b/c/pSevenInk,
                              c/d/pSevenTeal,d/w/pSevenInk}{
    \draw[seg,draw=\ink] (\from) -- (\to);
    \draw[direction,draw=\ink] ($(\from)!.38!(\to)$) -- ($(\from)!.60!(\to)$);
  }
  \node[circle,fill=pSevenInk,inner sep=0pt,minimum size=3pt] at (v) {};
  \node[circle,fill=pSevenInk,inner sep=0pt,minimum size=3pt] at (w) {};
  \node[labelmark,left=2pt] at (v) {$v$};
  \node[labelmark,right=2pt] at (w) {$w$};
  \node[labelmark,anchor=east] at (-.75,-.80,4) {$3M/4$};
  \node[labelmark,anchor=east] at (-.75,-.80,0) {$M/4$};
  \node[labelmark,anchor=west,xshift=7pt] at ($(b)!.49!(c)$) {$(l_v,l_w)$};
\padfigurebounds
\end{tikzpicture}
\caption{Routing a directed edge $v\to w$ between endpoints at height $M/2$
before scaling by $M^{-1}$.
The upper horizontal segment holds the first coordinate at $l_v$ and
the lower segment holds the second at $l_w$. The vertical segment
joining the two shelves carries the ordered pair $(l_v,l_w)$.}
\label{fig:cone-routing}
\end{figure}
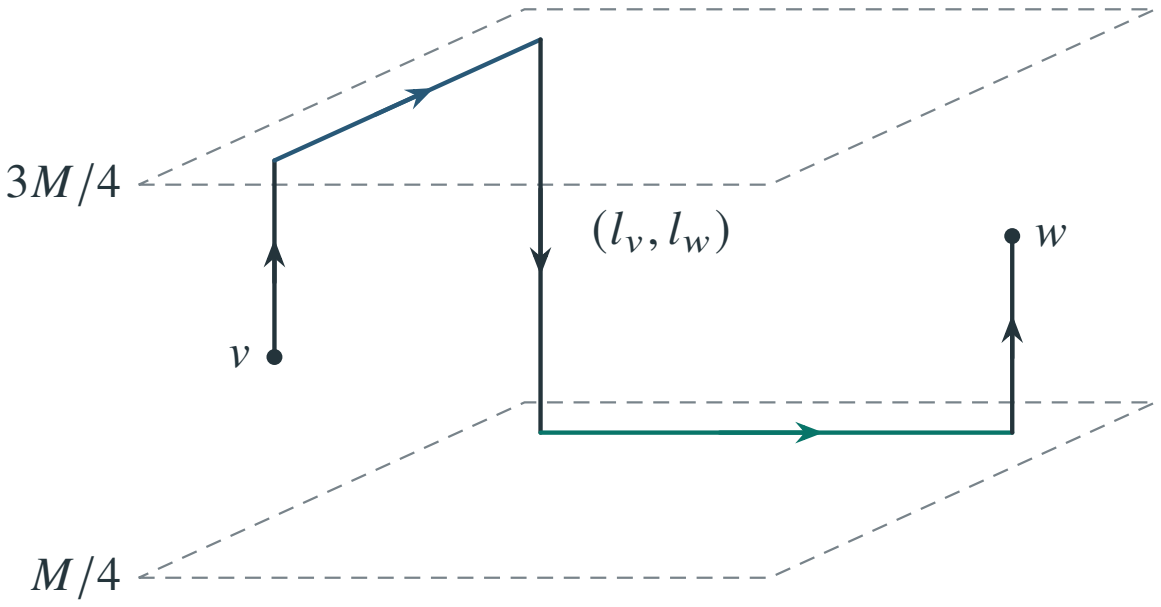

%% file: figures/native_window.tex
\begin{figure}[htbp]
\centering
\begin{tikzpicture}[
    x=1cm,y=1cm,font=\footnotesize,text=pSevenInk,
    panel/.style={font=\small\sffamily\bfseries,anchor=west,inner sep=0pt},
    tag/.style={inner sep=1.6pt},
    edge/.style={draw=pSevenInk,line width=.65pt},
    guide/.style={draw=pSevenGray,line width=.5pt,densely dashed},
    motion/.style={draw=pSevenTeal,line width=1.05pt,-{Stealth[length=1.6mm,width=1.25mm]}},
    axis/.style={draw=pSevenInk,line width=.6pt,-{Stealth[length=1.45mm]}}]
  \node[panel] at (0,5.55) {(a) Height and path index on an interior edge};
  \node[panel] at (7.72,5.55) {(b) A terminal in the moving window};
  \coordinate (o) at (1.06,.54);
  \coordinate (v) at (1.06,4.94);
  \coordinate (w) at (5.76,4.94);
  \path[fill=pSevenBlue!8] (1.06,1.64) -- (2.235,1.64)
    -- (4.585,3.84) -- (1.06,3.84) -- cycle;
  \draw[edge] (o) -- (v) -- (w) -- cycle;
  \foreach \h/\val in {.25/{1/4},.50/{1/2},.75/{3/4},.875/{7/8},1/1}{
    \draw[pSevenInk,line width=.45pt] (.98,{.54+4.40*\h}) -- (1.06,{.54+4.40*\h});
    \node[tag,anchor=east] at (.96,{.54+4.40*\h}) {$\val$};
  }
  \foreach \h in {.25,.75,.875}{
    \draw[pSevenInk!65,line width=.5pt] (1.06,{.54+4.40*\h}) --
      ({1.06+4.70*\h},{.54+4.40*\h});
  }
  \draw[pSevenBlue,line width=.8pt] (1.06,3.84) -- (2.235,1.64);
  \draw[pSevenInk!65,line width=.5pt] (4.585,3.84) -- (1.06,4.39)
    (5.1725,4.39) -- (1.06,4.94);
  \draw[guide] (1.06,2.74) -- (3.41,2.74);
  \node[tag,anchor=south] at (1.06,4.97) {$v[1]$};
  \node[tag,anchor=south] at (5.76,4.97) {$w[1]$};
  \node[tag,anchor=east] at (.45,3.30) {$s$};
  \node[tag,anchor=north] at (1.06,.48) {apex};
  \fill[pSevenInk] (o) circle[radius=1.3pt];

  \draw[motion] (4.73,4.38) -- (4.73,4.92);
  \node[tag,anchor=west,text=pSevenTeal] at (5.74,4.40) {to base};
  \draw[motion] (2.02,3.18) -- (2.02,3.62);
  \draw[motion] (1.49,2.30) -- (1.49,1.86);
  \node[tag,anchor=west] at (4.16,3.32) {$s^+=2s-\tfrac12$};

  \draw[motion] (3.23,2.74) -- (2.45,2.74);
  \node[tag,anchor=west] at (3.55,2.70) {index drops by $\ge 1$};
  \fill[pSevenBlue] (1.6475,2.74) circle[radius=1.65pt];
  \draw[pSevenBlue,line width=.45pt] (1.68,2.72) -- (2.37,2.35) -- (3.10,2.35);
  \node[tag,anchor=west] at (3.12,2.35) {$\theta=1/4$};

  \draw[motion] (1.06,1.61) -- (1.06,.59);
  \node[tag,anchor=west] at (2.10,1.16) {reset via the $c_*$ ray};

  \begin{scope}[xshift=7.72cm]
    \coordinate (origin) at (.50,2.38);
    \coordinate (upper) at (5.97,4.83);
    \coordinate (rightend) at (5.97,2.38);
    \path[fill=pSevenTeal!8] (origin) -- (rightend) -- (upper) -- cycle;
    \draw[edge] (origin) -- (upper);
    \draw[guide] (rightend) -- (upper);
    \draw[axis] (origin) -- (6.29,2.38);
    \draw[axis] (origin) -- (.50,5.02);
    \node[tag,anchor=south] at (.50,5.02) {$u_i$};
    \node[tag,anchor=west] at (6.28,2.38) {scale};
    \node[tag,anchor=east] at (.44,4.83) {$1$};
    \node[tag,anchor=north] at (.50,2.34) {$0$};
    \node[tag,anchor=north] at (5.97,2.34) {$1$};
    \path (origin) -- (upper) node[pos=.55,sloped,above=1.5pt] {$u_i=r$};
    \draw[pSevenTeal,line width=1.05pt] (origin) -- (5.97,3.605)
      node[pos=.57,sloped,above=2pt] {$u_i=r\xi_i$};
    \foreach \frac/\ticktext in {.58/{r'},.72/r}{
      \draw[guide] ({.50+5.47*\frac},2.38) --
         ({.50+5.47*\frac},{2.38+1.225*\frac});
      \fill[pSevenTeal] ({.50+5.47*\frac},{2.38+1.225*\frac}) circle[radius=1.75pt];
      \node[tag,anchor=north] at ({.50+5.47*\frac},2.34) {$\ticktext$};
    }
    \draw[motion] ({.50+5.47*.71},{2.38+1.225*.71}) --
       ({.50+5.47*.603},{2.38+1.225*.603});

    \draw[pSevenGray,line width=.55pt]
       ({.50+5.47*.54},2.01) -- ++(0,-.10) --
       ({.50+5.47*.90},1.91) -- ++(0,.10);
    \node[tag,anchor=north] at ({.50+5.47*.54},1.91) {$3r/4$};
    \node[tag,anchor=north] at ({.50+5.47*.90},1.91) {$5r/4$};

    \node[anchor=west,inner sep=0pt,font=\footnotesize\sffamily\bfseries]
       at (.12,1.33) {Radial escape near a non-designated source};
    \fill[pSevenTeal!11] (.35,.60) rectangle (2.59,.91);
    \draw[pSevenGray,line width=.45pt] (.24,.755) -- (2.70,.755);
    \fill[pSevenInk] (1.47,.755) circle[radius=1.65pt];
    \draw[motion] (1.12,.755) -- (.68,.755);
    \draw[motion] (1.82,.755) -- (2.26,.755);
    \node[tag,anchor=north] at (1.47,.56) {$\delta=0$};
    \node[tag,anchor=west] at (2.97,.78) {$\delta'=\dfrac{2r}{r'}\delta,\qquad \dfrac{2r}{r'}\ge\dfrac85$};
  \end{scope}

\padfigurebounds
\end{tikzpicture}
\caption{The cone carrier and its moving window.
In (a), arrows indicate height and path-index changes on an interior edge. The diagonal
$v[3/4]w[1/4]$ meets $s=1/2$ at edge fraction $\theta=1/4$.
Points below the middle band move to the designated ray and then to the base.
In (b), the terminal offset moves from $r\xi_i$ to $r'\xi_i$ along
the same ray. The bracket gives the allowed next scales, with $r'<r$
in the illustrated step. The inset uses the normalized height error
$\delta=s-1/2$ on the ray of a non-designated source. While the tent is active,
each nonzero error grows in magnitude by a factor of at least $8/5$ per step.}
\label{fig:native-window}
\end{figure}
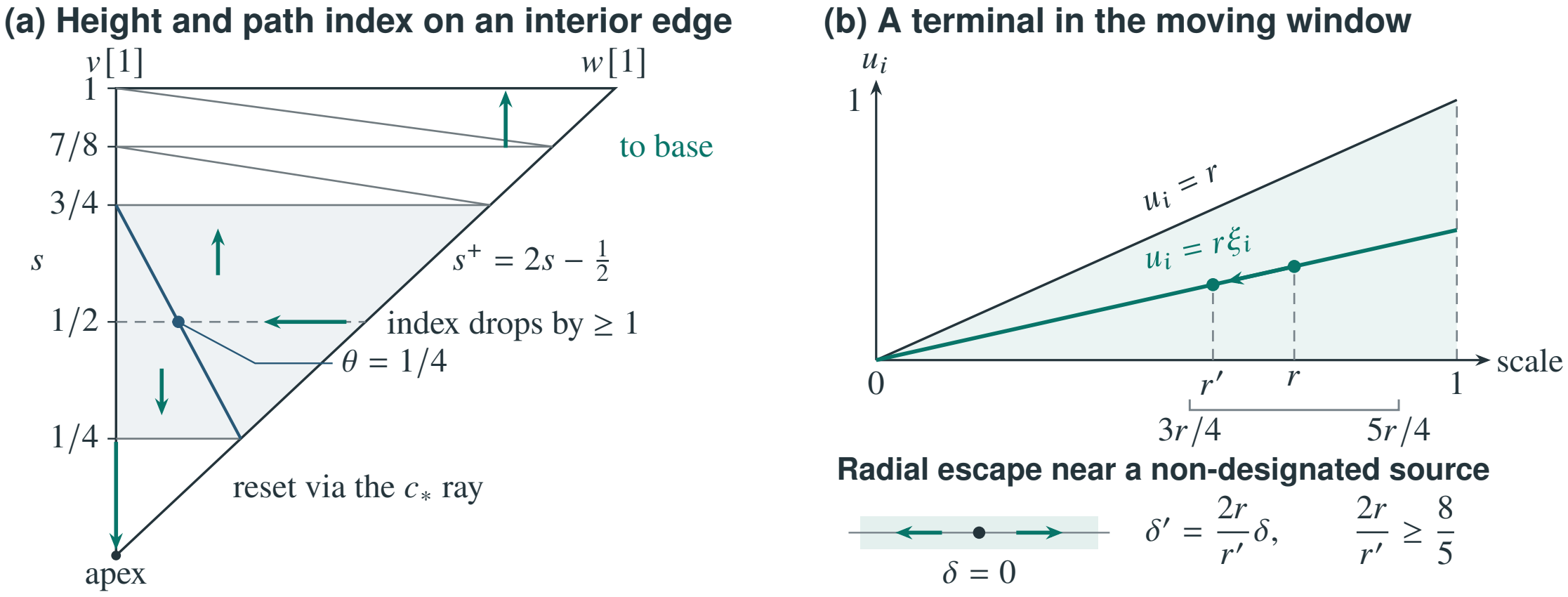

%% file: sections/auxiliary_circle.tex
\section{Compact dynamics for every finite game with one auxiliary circle}
\label{sec:distributed-circle}\label{sec:auxiliary-circle}

The construction uses a fixed polygonal circle and borrows working
registers from the strategy profile. During computation the circle is
the clock. During publication a strategy probability takes over as clock
and the circle holds the output stack. Refinement updates the strategy of one designated player. Publication
first restores the borrowed probabilities of that player's opponents.

\begin{theorem}[All finite games with one auxiliary circle]
\label{thm:one-circle-all}\label{thm:distributed-circle}
There is a deterministic polynomial-time algorithm which, given an
explicit finite rational game $G$ of binary length $L$, produces a
polynomial-size circuit over rational affine operations, multiplication,
minimum and maximum for a continuous selfmap
\[
 \widehat T_G:X_G\times S\longrightarrow X_G\times S,
\]
where $S$ is the perimeter of one fixed rational square. For every real
$(x_0,s_0)\in X_G\times S$, there are $e\in\NE(G)$ and $s_*\in S$ such that
\[
 \lim_{n\to\infty}\widehat T_G^{\,n}(x_0,s_0)=(e,s_*).
\]
The same represented function admits exact rational evaluation in the
function-output sense of Definition~\ref{def:models}, in time polynomial
in $L$ and the current rational query length. Its real-oracle evaluator
achieves absolute error $2^{-p}$ in time polynomial in $L+p$.
Every circuit literal has binary encoding length polynomial in $L$.
\end{theorem}

The proof has four interfaces. First, every projected-gradient orbit starting at sufficiently small
squared regret converges to a Nash equilibrium. Second, a
convex one-player refinement admits a summable residual budget, so a fixed
phase interval can accommodate arbitrarily many refinement steps.
Third, a resettable finite computation produces the target bits along
the orbit. Fourth, a finite bridge publishes that target and restores
every borrowed probability of the designated player's opponents.

Throughout this section payoffs are normalized to $[0,1]$. Write
$D=\sum_i(|A_i|-1)$ for the intrinsic dimension of the strategy space. We use the unnormalized squared-regret merit function
\[
 V(x)=\sum_{i,a}[g_{ia}(x)]_+^2,
\]
where $\Phi=V/d$ is the normalized squared-regret residual. Projection is Euclidean and norms in
this section are Euclidean unless another norm is displayed.

\subsection{A sublevel set for projected-gradient convergence}
\label{circle:sec-capture}

The function $V$ is nonnegative, continuously differentiable and
semialgebraic, its zero set is $\NE(G)$, and its gradient is Lipschitz
on $X_G$. Indeed, the scalar function $t\mapsto[t]_+^2$ is $C^1$ with
Lipschitz derivative and every gain is a polynomial on the compact
strategy polytope.
Termwise differentiation of the explicit payoff polynomials gives
rational bounds $M,B\ge1$ of polynomial bit length satisfying
\[
 V\le M,\quad \operatorname{Lip}(V)\le B,\quad
 \operatorname{Lip}(\nabla V)\le B,\quad
 \operatorname{diam}(X_G)^2\le B.
\]
These bounds are computable in polynomial time.
Choose a dyadic $0<\alpha\le(2B)^{-1}$ of polynomial bit length and put
\[
 R(x)=\Pi_{X_G}(x-\alpha\nabla V(x)).
\]
Euclidean projection onto a simplex is given by sorting, prefix
averages and thresholding, and therefore has a polynomial-size rational
affine/min/max circuit. The product projection uses one such circuit
for each player.

\begin{lemma}[Finite-length convergence at small squared regret]
\label{circle:lem-capture}
There is a fixed, effectively chosen polynomial $q$ such that, for
\begin{equation}
 H=2^{q(L)},\qquad \epsilon=2^{-H},
 \label{circle:eps}
\end{equation}
every $R$-orbit whose initial value satisfies $V(x_0)<8\epsilon$
has finite length and converges to one point of $\NE(G)$.
\end{lemma}
\begin{proof}
The stationary set
\[
 \mathcal S=\{x\in X_G:R(x)=x\}
 =\{x\in X_G:-\nabla V(x)\in N_{X_G}(x)\}
\]
is compact and semialgebraic. On any differentiable piece of a
semialgebraic path in $\mathcal S$, both signs of its tangent are
feasible at an interior path parameter. The normal-cone condition then
gives $\nabla V(x)\cdot x'=0$. Thus $V$ is constant on each
semialgebraic path component of $\mathcal S$. There are finitely many
such components, and consequently finitely many stationary values.

Use a fan-in-two circuit with $g$ gates for the pair $(R,V)$, sharing
subexpressions. The formula for $t\in V(\mathcal S)$ has one free
variable $t$ and one existential block consisting of the $d$ strategy
coordinates and $g$ gate values. It imposes simplex membership, the
gate equations, $R(x)=x$, and $V(x)=t$. A multiplication contributes
one quadratic equation. A minimum or maximum contributes linear
comparisons and a disjunction of two equalities. Rational affine
coefficients can be cleared separately in each gate. Thus there are
$O(g+d)$ polynomials of degree at most two, with integer coefficient
bit lengths $\tau=\operatorname{poly}(L)$, and $g+d=\operatorname{poly}(L)$.
Basu, Pollack and Roy~\cite[Theorem~14.16]{bpr} give output degrees
$2^{O(g+d)}$ and coefficient bit lengths $\tau 2^{O(g+d)}$ in this
one-block, one-free-variable case. Each isolated stationary value
is a root of at least one nonzero output polynomial, since all signs
would otherwise be locally constant. After removing factors $t^m$,
the reciprocal Cauchy bound for integer coefficients of at most
$\tau'$ bits gives $t\ge(1+2^{\tau'})^{-1}$ for each positive root.
A fixed effective polynomial $q$ can therefore be chosen so that
$2^{q(L)}>\tau'+5$ uniformly. This puts $8\epsilon$ below every positive stationary value.

For $d_x=R(x)-x$, projection optimality and the descent lemma yield
\begin{equation}
 V(x)-V(R(x))\ge(\alpha^{-1}-B/2)\|d_x\|^2.
 \label{circle:descent}
\end{equation}
The projection normal at $R(x)$ gives a subgradient of
$V+\iota_{X_G}$ with norm at most
\begin{equation}
 (\alpha^{-1}+B)\|d_x\|.
 \label{circle:relative-error}
\end{equation}
The function $V+\iota_{X_G}$ is proper lower semicontinuous and
semialgebraic, hence has the Kurdyka--\L{}ojasiewicz property.
Compactness of $X_G$ and continuity of $V$ on $X_G$ supply the
subsequence-continuity hypothesis. Thus the sufficient-decrease and
relative-error theorem of Attouch--Bolte--Svaiter
\cite[Theorem 2.9]{abs} applies to
\eqref{circle:descent}--\eqref{circle:relative-error}: the orbit has
finite length and a single stationary limit. Its limiting value is at
most $V(x_0)<8\epsilon$, so the stationary-value gap forces that value
to be zero.
\end{proof}

\subsection{A small cutoff with polynomial exact evaluation cost}
\label{circle:sec-cutoff}

\begin{lemma}[Masked cutoff]
\label{circle:lem-cutoff}\label{circle:mask}
For the number $\epsilon$ in \eqref{circle:eps}, the function
\begin{equation}
 A_\epsilon(t)=\min\{t,2[t-\epsilon]_+\},\qquad t\ge0,
 \label{circle:masked}
\end{equation}
has a circuit of size polynomial in $L$, a uniform Lipschitz constant
$2$, polynomial exact rational evaluation in $L$ and the query length,
and polynomial real requested-precision evaluation.
\end{lemma}
\begin{proof}
Repeated squaring of $1/2$, $q(L)$ times, represents $\epsilon$.
The cutoff is zero for $t\le\epsilon$, equals $2t-2\epsilon$ for
$\epsilon<t<2\epsilon$, and equals $t$ for $t\ge2\epsilon$.
In particular $|A_\epsilon(t)-t|\le\epsilon$ and the slopes are
$0,2,1$.

For a positive rational input $t=p_0/q_0$ in reduced form, let $b$ be
the binary length of $q_0$. If $H\ge b+2$, then $t>2\epsilon$ and
the evaluator returns $t$ directly. Otherwise $H\le b+1$, so the expanded denominator
of $\epsilon$ has $O(b)$ bits. The
rational minimum and maximum can then be evaluated in
polynomial time. At $t=0$ return zero. Comparing the short binary
integer $H$ with $b+2$ is inexpensive.

For absolute error $2^{-p}$, when $H\ge p+3$ use an approximation of
$t$; replacing the cutoff by its argument costs at most $\epsilon$.
Otherwise $H=O(p)$, so the constant can be expanded, and the
$2$-Lipschitz bound controls input error.
\end{proof}

Choose the polynomial $q$ in \eqref{circle:eps} with $q(L)\ge L$.
Even at a constant-length rational input, gate-by-gate evaluation of
the displayed circuit must write the denominator $2^H$, which takes
$H+1$ bits. The rational affine/min/max circuit of
Theorem~\ref{thm:compact-bimatrix} maintains polynomial bit length
at every wire.

\subsection{A summable bound on excess squared regret}

Fix one player $i$, and hold all other strategies $p=x_{-i}$ constant.
The function
\[
       \phi_p(q)=V(q,p),\qquad q\in\Delta(A_i),
\]
is convex: every deviation gain is affine in $q$, and a squared
positive part of an affine function is convex.  Let
\[
       Q_p(q)=\Pi_{\Delta(A_i)}(q-\alpha\nabla\phi_p(q)),
       \qquad \phi_* = \min\phi_p.
\]
If $q^+$ is this update and $z$ minimizes $\phi_p$, the projection
inequality, convexity and the descent lemma give
\begin{equation}
  \phi_p(q^+)-\phi_*
  \le\frac{\|q-z\|^2-\|q^+-z\|^2}{2\alpha}
        -\Bigl(\frac1{2\alpha}-\frac B2\Bigr)\|q^+-q\|^2.
 \label{circle:convex-telescope}
\end{equation}
In particular, writing $D_X^2=\operatorname{diam}(X_G)^2$,
\begin{equation}
 \sum_{n=0}^{K-1}\bigl(\phi_p(q_n)-\phi_*\bigr)
 \le M+\frac{D_X^2}{2\alpha}=:C
 \quad(K\ge1).
 \label{circle:budget}
\end{equation}
Indeed the analogous sum starting at $n=1$ telescopes directly, and
the $n=0$ excess is at most $M$.  All constants in $C$ have polynomial bit length.

Suppose now that $\phi_*<\epsilon/8$.  Until the first iterate with
$\phi_p(q_n)\le\epsilon/2$, one has
\[
 \phi_p(q_n)\le2(\phi_p(q_n)-\phi_*).
\]
Consequently a phase increment of size
\begin{equation}
                 \rho\,\phi_p(q_n)
 \label{circle:merit-speed}
\end{equation}
uses total phase length at most $2\rho C$ before the first iterate
with $\phi_p(q_n)\le\epsilon/2$. A plateau longer than the entry
overshoot plus $2\rho C$ therefore attains this threshold on every
complete traversal.

We also need a limiting case.  Every relaxed step
$(1-w)q+wQ_p(q)$, $0\le w\le1$, is Fej\'er monotone with respect
to the minimizer set, by \eqref{circle:convex-telescope} and convexity
of squared distance.  If a sequence of such steps has
$\phi_p(q_n)\to0$, compactness gives a cluster point $z$ with $\phi_p(z)=0$;
Fej\'er monotonicity with respect to $z$ then gives $q_n\to z$.
This argument covers a phase converging to the endpoint of a ramp,
where the strategy takes relaxed steps.

\subsection{A resettable finite computation in ten physical probabilities}
\label{circle:sec-machine}

Fix a deterministic symbolic algorithm to sample one Nash point
$z$, select the spare action by exact comparison (break ties by index),
and form the target words specified below. Take $k$ to be the least
power of two exceeding $H+\lceil\log_2(8BP(d))\rceil+1$, where
$P(d)=2d^2+2$. Both $H$ and $k$ have polynomial binary length.
Real univariate sampling~\cite[Theorem~13.11 and Algorithm~13.2]{bpr}
gives a joint representation of $z$ of singly exponential size.
The ratios used below are rational functions of this same algebraic
parameter. Each of the $O(dk)$ binary digit comparisons reduces
to a univariate sign determination on that representation and integers
of $O(k)$ bits. This includes zero denominators in the unreserved
stick-breaking rule, which are tested before forming the quotient.
The fixed symbolic machine, including preparation of the digits in the
order needed by its output register, takes at most
\begin{equation}
 T_{\rm sim}=2^{q_2(L)}
 \label{circle:runtime}
\end{equation}
transitions for a fixed effective polynomial $q_2$. Its reset tape
contains $G$ and the binary encoding of $k$. The compiler uses the
binary upper bound $T_{\rm sim}$ to set the clock.

A \emph{proposal} in this section is a continuous feasible target map
for the coordinates updated at a given stage. The active gate blends
the proposal with the baseline update: a register pulse holds the
current coordinates at weight zero, while the bridge advances the
phase along its current edge at weight zero.

We recall the finite-register implementation, including its behavior
between correctly encoded states. Two bounded stack registers and a
bounded finite-control register implement a fixed Turing machine.
The scanned symbol can be included in the finite control. Use a fixed
base and separated digit intervals. On a legal leading-symbol interval,
pushing a fixed digit, popping that digit and changing a fixed control
state are affine. For example, encode a finite word by trailing zeros after
its last digit in a fixed base $4a+4$, using digits $4,8,\ldots,4a$
for an alphabet of size $a$. The empty word has value zero.
The nonempty leading-symbol intervals $[j/(4a+4),(j+1)/(4a+4)]$
for $j=4,8,\ldots,4a$ and the empty code are separated; every
legal push or nonempty pop is affine on the indicated interval.
The empty-stack case reads a blank symbol. Choose continuous
piecewise-linear selector functions with disjoint supports, each
equal to one on its own legal interval; treat the finite control
codes in the same way. Products of the selectors choose a transition.
Use the remaining weight for the identity, and clip candidate register
values before mixing. This defines a bounded continuous proposal on
the entire register cube and gives exact transitions on legal codes. There are only constantly many control states and
transition cases for the fixed machine. This is the standard bounded
stack simulation underlying piecewise-affine computational dynamics
\cite{bbkt}; the reset and two-bank mechanism below are needed in
addition for arbitrary real initial data.

Two more bounded registers carry an address and an output accumulator.
The machine is programmed to halt with the address of the selected spare
action and the complete output stack described below in these registers.
All operations on them are affine or bounded-degree combinations of
constant-size continuous selector gates. A reversed binary word is
accumulated by $a\leftarrow(a+b)/2$. Halting holds all registers.

\begin{lemma}[Simulation after a full reset]\label{circle:reset}
There is a schedule on the computation arc using two banks of five
bounded registers. For every entering real register state, a traversal
of the full reset and computation plateaus leaves both banks in the
same halting configuration, with its exact address and output stack.
A traversal that begins inside a computation period is defined on all
register states.
\end{lemma}
\begin{proof}
Let $F$ be the total register proposal just constructed, with $F(z)=z$
at every legal halting configuration. A reset pulse sends both banks to
the same rational initial configuration, independently of their contents;
its full plateau makes this assignment exact. The two-bank write and
copy proposals for $(a,b)$ are $(a,F(a))$ and $(b,b)$, respectively.
Each pulse uses a convex relaxation of its proposal and has a full
plateau. On the first pulse $a$ stays constant, so after a full hit its
remaining ramp fixes $(a,F(a))$. On the second pulse $b$ stays
constant, and its full hit and tail give $(F(a),F(a))$.
Thus one complete ordered pair of pulses implements exactly one
machine transition, regardless of the number of ramp iterates.

Choose a fixed dyadic computation interval of length $w_{\rm sim}$
whose endpoints are dyadic. Use $h_{\rm sim}$ polygonal-circle doublings
with aligned endpoints and $2^{h_{\rm sim}}w_{\rm sim}\ge T_{\rm sim}+2$.
For instance, place write and copy in the first and second half of
each period, with disjoint supports, full plateaus of width at least
$2^{-h_{\rm sim}}/16$, and guards around period boundaries.
Switch on in the last boundary guard of the first period and switch
off in the first boundary guard of the last period. Thus every active
write/copy pair belongs to a complete intervening period.
The phase moves at the positive constant speed $\rho$ on this arc.
A step smaller than half every full plateau width visits each in order.
Induction hence gives at least $T_{\rm sim}$ exact transitions after
a full reset, and all subsequent pulses preserve the halted contents.
The two-bank register proposals keep arbitrary data feasible by the
physical scaling and clipping described below. A start during a period
need not have a legal tape. Its subsequent full reset, if reached,
erases both banks; Section~\ref{circle:sec-global} also treats orbits
that converge before reaching such a reset.
\end{proof}

\subsection{Native compilation in fixed dimension}
\label{circle:sec-fallback}

\begin{lemma}[Fixed-dimensional native compiler]
\label{circle:lem-fixed-dimension}
For every fixed bound $D_{\rm fix}$ on intrinsic strategy dimension,
there is a native compact compiler for games with $D\le D_{\rm fix}$.
Its running time is polynomial in the binary game length for this
fixed bound. The compiled map admits both evaluation guarantees, and
every real initial strategy generates an orbit converging to a single
Nash equilibrium.
\end{lemma}
\begin{proof}
Discard singleton coordinates from the sampling formula, substituting
their value one. There are at most $D_{\rm fix}$ nonconstant player blocks, so
the number of variables and polynomial degree are bounded in terms of
$D_{\rm fix}$. Fixed-dimensional real-algebraic sampling yields an algebraic
Nash point $z$ in polynomial time with polynomial-size representations
\cite{bpr}. For each full coordinate obtain a squarefree integer
polynomial $p_j$ and a rational isolating interval $[a_j,b_j]$ for
$z_j$ containing no zero of $p_j'$. Rational coordinates can instead be
assigned a constant coordinate map. Standard univariate isolation
and root separation give endpoints and bounds of polynomial bit length
\[
 0<\mu_j\le\sigma_jp_j'(t)\le L_j
 \quad(t\in[a_j,b_j]),\qquad \sigma_j\in\{-1,1\}.
\]
Choose a rational $0<\delta_j<L_j^{-1}$ of polynomial bit length and define
\[
 c_j(t)=\min\{b_j,\max\{a_j,t\}\},\qquad
 h_j(t)=c_j(t)-\delta_j\sigma_jp_j(c_j(t)).
\]
The mean-value theorem shows that $h_j$ points toward $z_j$ without
passing it and has Lipschitz constant at most
$1-\delta_j\mu_j<1$. Its image is contained in $[a_j,b_j]$.
Consequently $x\mapsto\Pi_{X_G}(h_j(x_j))_j$ is a contraction fixing
$z$, since Euclidean projection is nonexpansive. All degrees,
coefficient lengths, circuit sizes and logarithmic Lipschitz bounds
are polynomial. Exact rational and requested-precision evaluation have
the asserted costs. Singleton blocks can be appended as constants.
\end{proof}

In fixed dimension we leave the circle fixed, so every augmented orbit
has a single point limit. The map $(x,s)\mapsto(T_G(x),s)$ is
nonexpansive in the Euclidean product norm. Its Lipschitz constant
in the ambient maximum norm is at most $\sqrt{d+2}$, by norm
comparison. The same bound holds for the constant-strategy case below. If at most one player is nontrivial, the
constant map to a pure best reply gives an even simpler compiler.

\subsection{Choice of physical slots}

Singleton action sets contribute zero to the intrinsic dimension $D$.  If there is at most one player with more
than one action, a compiler may choose a pure best reply for that player
and use the resulting constant Nash map.  If $D<10$, fixed-dimensional
real-algebraic sampling and the coordinate contractions in Lemma~\ref{circle:lem-fixed-dimension} give a polynomial-size native convergent map.  The
effective payoff degree is at most $D+1$ after the singleton blocks
are removed, and the input formula has polynomial length.

Assume henceforth $D\ge10$ and at least two players have more than one
action.  Designate a nontrivial player $i$ with the fewest
independent coordinates.  The other players have at least $D/2\ge5$
independent coordinates in total.  Choose a nonreference probability $q$ of player $i$ for a temporary clock.  Choose a distinct nontrivial
player $j$ as the spare player, and fix one of its actions, denoted
$0$, as reference.  Write $m=|A_j|$ and set
\begin{equation}
       \sigma=\frac1{8m},\qquad C_{\rm reg}=\sigma^{-1}=8m.
 \label{dist:reserve}
\end{equation}

Ten arbitrary independent probability slots carry two copies of five
logical registers, with each slot scaled by $1/16$.  In any player
block their total assigned mass is at most $10/16$, so the remaining
mass may be put on that block's reference action.  Logical inputs are
read by scaling and clipping to $[0,1]$.  A proposal updates the assigned
slots, puts zero on the block's other nonreference actions, and assigns
the residual mass to its reference.  It is therefore a feasible
strategy proposal for all real inputs.  For arbitrary input this normalization is applied to all ten proposed
slots, including those of the logically held bank; otherwise an
uncoded held probability could exhaust its player's mass.  After a
correct reset the held bank already lies in the encoding box, so this
normalization is exactly the identity there.  The usual two-bank pulse
protocol on $S$ therefore implements exact machine steps after a
complete reset.

Arrange that the held bank's output accumulator and its final address
register occupy two of the at least five available coordinates of player
$i$'s opponents. The other copies may occupy any remaining slots. Once
computation has halted, only these two registers will be read. Player
$i$'s entire strategy can then be overwritten while preserving the output data.

\subsection{A dynamically chosen spare coordinate and a reserved output rule}

During its finite symbolic computation the machine selects an exact
Nash point $z$ and chooses a nonreference spare-player action
\[
       r\in\arg\max_{a\ne0} z_{ja}.
\]
Some action has probability at least $1/m$. Since $r$ maximizes the nonreference probabilities,
\begin{equation}
                    z_{j0}+z_{jr}\ge1/m=8\sigma.
 \label{dist:pair-mass}
\end{equation}
The chosen index $r$ is stored in the final address register and later
in the lane occupied by the native clock $q$.  There are only $m-1$
choices, so all lane-specific formulas can be compiled with polynomial
size.

For each player other than $i$ and $j$, publish the strategy by
stick-breaking.  With a fixed reference action, list its nonreference
actions in a fixed order, and let $R$ be the remaining target mass
before publishing action $a$.  If $R>0$, set $\theta_a=z_a/R$; if
$R=0$, set $\theta_a=0$.  The coordinate is allocated the fraction
$\theta_a$ of the currently remaining mass.

For player $j$, list all nonreference actions except $r$.  If its
remaining target mass is $R$, set instead
\begin{equation}
                         \theta_a=\frac{z_{ja}}{R-\sigma}.
 \label{dist:reserved-ratio}
\end{equation}
The denominator is at least $7\sigma$ by \eqref{dist:pair-mass}.
Thus $0\le\theta_a\le1$, and this rule leaves the pair $\{0,r\}$
with its intended mass while retaining a reserve of $\sigma$ throughout
the output computation.

Compute lower $k$-bit dyadic approximations $\widehat\theta_a$ to all
these fractions, and a lower $k$-bit dyadic approximation
$u\le z_{jr}$ to the final spare coordinate.  Here $k$ is the word length fixed in Section~\ref{circle:sec-machine}.  The target profile of player $i$'s opponents, denoted
$\widehat p$, is obtained by using these fractions and then setting
the spare coordinate to $u$.

Precisely, for every target $\xi\in[0,1]$ use
\[
 \operatorname{lower}_k(\xi)
 =2^{-k}\min\{2^k-1,\lfloor 2^k\xi\rfloor\}.
\]
Thus $0\le\operatorname{lower}_k(\xi)<1$ and the error is at most
$2^{-k}$, including $\xi=1$.  Every output consequently has exactly
$k$ fractional bits, with leading zeroes when necessary.  The floor
and the cap are carried out by finite symbolic algebraic comparison
in the encoded machine.  This convention also applies to $u$.

The resulting profile is feasible.  In the spare block, if $R'$ is
the next remaining mass, then
\[
 R'-\sigma=(1-\widehat\theta_a)(R-\sigma).
\]
Since the approximations are lower, the final pair mass is at least
$z_{j0}+z_{jr}\ge8\sigma$, and hence can accommodate $u$.
The standard product telescoping inequality
\[
 \left|\prod_{a\le t}(1-\widehat\theta_a)
       -\prod_{a\le t}(1-\theta_a)\right|
 \le\sum_{a\le t}|\widehat\theta_a-\theta_a|
\]
shows, for example with the bound $P(d)=2d^2+2$,
\begin{equation}
                         \|\widehat p-z_{-i}\|_1\le P(d)2^{-k}.
 \label{dist:output-error}
\end{equation}
The spare rule is the same calculation after subtracting the fixed
reserve $\sigma$.  The last replacement of its work coordinate by $u$
adds at most $2\cdot2^{-k}$ to the block's $\ell^1$ error.

The choice of $k$ in Section~\ref{circle:sec-machine} gives $B P(d)2^{-k}<\epsilon/8$.  Exact algebraic comparisons select $r$
and handle zero remaining masses.  Singly exponential existential
sampling followed by algebraic arithmetic and approximation computes
all this in $2^{\mathrm{poly}(L)}$ binary operations.  The precision
$k$ is written in binary on the initial tape.

\subsection{A stack whose tail is the last probability to restore}

List all published nonreference coordinates, excluding player $i$'s
coordinates and the chosen spare coordinate $r$.  Each fraction
$\widehat\theta_a$ is represented by exactly $k$ bits, read least
significant bit first.  Let $K$ be the total number of these bits.
Its binary length is polynomial in $L$.

Use base $B_0=8C_{\rm reg}$ and digit values $D_0=2C_{\rm reg}$, $D_1=5C_{\rm reg}$.  Set the tail
to $u/\sigma=C_{\rm reg}u$.  Prepend the $K$ output bits in reverse order using
\begin{equation}
                         t\longleftarrow\frac{D_b+t}{B_0}.
 \label{dist:push}
\end{equation}
Every nonempty prefix is at most $3/4$, and all tails lie in $[0,C_{\rm reg}]$.
A legal leading zero belongs to $[1/4,3/8]$ and a legal leading one
to $[5/8,3/4]$.  Define the everywhere continuous decoder and popper
\begin{equation}
 \begin{split}
 b(t)&=\min\{1,\max\{0,4(t-3/8)\}\},\\
 \operatorname{pop}(t)&=\min\{C_{\rm reg},\max\{0,8C_{\rm reg}t-2C_{\rm reg}-3C_{\rm reg}b(t)\}\}.
 \end{split}
 \label{dist:pop}
\end{equation}
They return the correct bit and tail on every legal code and remain
bounded on every real input.

The fifth logical register, normalized as $a=t/C_{\rm reg}\in[0,1]$, builds
this output stack.  First it builds $u$ from its reversed binary digits.
The push operation on this normalized accumulator is
$a\leftarrow(a+D_b/C_{\rm reg})/B_0$.  Thus it uses only rational
coefficients of polynomial bit length and remains in $[0,1]$.  After $K$ pops, the raw stack is
exactly $C_{\rm reg}u$. This final tail restores the last work probability.

\subsection{Four idempotent phases publish one bit}

During the bridge, player $i$'s probability $q$ serves as the clock. The
circle stores the raw stack $t\in[0,C_{\rm reg}]$. Write $v=x_{jr}$ for
the spare probability.
Each opponent of player $i$ starts at its pure reference action, so $v=0$.
The circle encodes $t$ affinely into a fixed closed interval $I$ in
one edge of its polygonal perimeter.

For the currently addressed coordinate $y=x_{a}$, use four disjoint
pulses, with the source of each proposal held throughout that pulse:

\begin{enumerate}
\item Snapshot: write $v=\sigma y$, adjusting the spare reference
coordinate to preserve $v+x_{j0}$.
\item Publish: hold $v$ and $S$ fixed.  For a nonspare player, let
$M=y+x_{\mathrm{ref}}$ and write
\[
                    y^+=\frac{v/\sigma+b(t)M}{2}.
\]
For a coordinate of the spare player other than $r$, let
$M=y+x_{j0}+v$ and write instead
\[
                    y^+=\frac{v/\sigma+b(t)(M-\sigma)}2.
\]
Adjust its reference probability to conserve the relevant total mass.
\item Pop into the spare: write $v=\sigma\operatorname{pop}(t)$,
again conserving $v+x_{j0}$.
\item Copy: hold $v$ fixed and set the circle's raw stack to $v/\sigma$.
\end{enumerate}

On arbitrary real inputs all proposed updates to strategy probabilities are
clipped to the mass available in their action/reference pair; use
$[M-\sigma]_+$ where necessary, and clip the decoded snapshot value to
$[0,1]$.  This gives feasible continuous proposals everywhere.  On a
valid run these updates lie within the clipping intervals. Until the last
pop, $v\le\sigma$.
For a spare-block publication, the invariant
$v+x_{j0}\ge\sigma$ gives $y\le M-\sigma$, and the proposed new
$y$ also belongs to $[0,M-\sigma]$.  Thus the pair $\{0,r\}$ retains
mass at least $\sigma$.  A snapshot or a nonfinal pop fits in that
pair.  At the last pop all other spare coordinates have been fully
published.  Their reserved stick-breaking construction gives pair
mass at least $z_{j0}+z_{jr}$, so the proposed value
$v=\sigma(C_{\rm reg}u)=u\le z_{jr}$ also fits.  The last copy therefore leaves
$v=u$ and the circle holding $C_{\rm reg}u$ at the end of publication.

Each of the four pulses is idempotent while its source is held.  In
the publish pulse the saved value $v/\sigma$, bit $b(t)$ and conserved
mass $M$ are constant.  The other three proposals are equally constant
after accounting for their conserved pair mass.  Consequently arbitrary
fractional ramps followed by a full plateau perform exactly one
logical operation for every clock offset that reaches the plateau.

For a fixed coordinate the recurrence is exactly
$a_{n+1}=(a_n+d_n)/2$ in its available mass, so $k$ bits in least
significant order publish the prescribed dyadic fraction.  The current
coordinate itself is the accumulator.  The single spare probability
alternates between an accumulator snapshot and the second stack bank;
the last raw tail restores it.  Hence the full strategy profile of player $i$'s opponents,
including the coordinates used for their machine registers, equals $\widehat p$.

\subsection{Native clock lanes and the finite protocol}

Let $N_{\rm lane}$ be the least power of two at least $m-1$, and partition
$[0,1]$ into $N_{\rm lane}$ dyadic lanes with boundaries $b_\ell=\ell/N_{\rm lane}$.
Lane $r$ corresponds to the chosen spare action.  Unused lanes are
exit lanes.  Define
\begin{equation}
 d_q(q)=\min_{0\le\ell\le N_{\rm lane}}|q-b_\ell|,
 \qquad \delta(q)=\eta d_q(q),\qquad 0<\eta<1/2.
 \label{dist:clock}
\end{equation}
This is a short continuous piecewise-linear function.  The full clock
proposal is $q^+=q+\delta(q)$, with all other nonreference
probabilities of player $i$ set to zero and the reference action holding the remainder.
This proposal preserves each lane. Its increment is positive in the
interior and zero at each boundary.

In each used lane reserve, in increasing order, a left exit cap, a
seed and holding region, a stack-loading pulse, an opponents-reset
pulse, a bit-processing interval, and a right exit cap.  All separation
and load/reset plateau widths are fixed positive dyadic multiples of
the lane width.  The seed lies strictly after the left exit cap.

For an explicit layout, use normalized coordinates in each lane.
Put its seed at $1/8$, a left exit cap below $1/16$, a load support
$[1/4,3/8]$ with full plateau $[9/32,11/32]$, and a reset support
$[7/16,1/2]$ with a nonempty inner full plateau.  Start the bit
interval at $5/8$ and choose $h_{\rm bit}$ so that its total physical length
$K2^{-h_{\rm bit}}$ is at most $1/(64N_{\rm lane})$.  Put the full right exit cap above
$7/8$.  Join these stage gates by piecewise-affine ramps with
disjoint supports and positive intervening guards.  Unused lanes
use the exit proposal everywhere.  All endpoints are thus dyadic rationals of polynomial bit length.

The loading pulse copies the held machine output into $S$, leaving
the probabilities of player $i$'s opponents unchanged. The later reset pulse
sets those opponents to their pure reference strategies, giving $v=0$.  It occurs only after the loading pulse and a guard.  The held
machine output and address may therefore be erased during this reset.
The chosen spare action remains known from the lane of $q$.

The bit-processing interval has exactly $K$ fast periods.  Choose
$h_{\rm bit}=\mathrm{poly}(L)$ so that its length $K2^{-h_{\rm bit}}$ is at most $1/64$ of
the lane width; all its endpoints have
polynomial-bit dyadic representations. Put the four pulses in
four disjoint subintervals of each period, with full plateaus of width
at least $2^{-h_{\rm bit}}/64$ and guards at every period boundary.

To obtain the fast phase $2^{h_{\rm bit}} q\bmod 1$, map $q$ continuously around
a polygonal circle once and compose $h_{\rm bit}$ circle doublings. Four pulse
supports can be $[1,7]/32$, $[9,15]/32$, $[17,23]/32$ and
$[25,31]/32$ in the resulting period coordinate, with smaller full
plateaus.  At every word boundary change the address only within a
physical distance $2^{-h_{\rm bit}}/64$, where all these pulses vanish.
The first bit interval starts at a period boundary because
the lane and layout endpoints are dyadic and $h_{\rm bit}$ may be increased.

The current coordinate is determined by its word block of $k$ periods.
Address gates are constant on the supports of the four pulses; they
change only inside the zero-pulse guards at word boundaries.  There
are polynomially many word blocks, so these gates have polynomial-size
descriptions with polynomial logarithmic slopes.  Turn the entire bit
protocol on and off in the guards around its first and last period.
For every initial clock offset, the bound
\begin{equation}
                          \eta<2^{-h_{\rm bit}}/256
 \label{dist:fast-bound}
\end{equation}
ensures that every full plateau of every traversed period is hit.
Figure~\ref{fig:circle-publication} follows one bit through these
pulses. The circle holds the stack, and the clock lane identifies
the spare action.

\input{figures/circle_publication}

The phase proposal in either exit cap is a fixed point $s_e$ beyond
the bridge.  It is the same on neighborhoods of both sides of every
lane boundary; hence the complete protocol is continuous across lane
boundaries.  In other guards the phase is held, and the strategy
proposal is identity except for the clock update in player $i$'s block.  Each pulse proposal
is a feasible map, and the pulse supports are disjoint.  Thus the
full lane protocol is a continuous feasible map on all real data.

Near a lane boundary all spare-specific and address-specific data operations
vanish.  Player $i$'s block uses the same global formula $q\mapsto q+\delta(q)$
and sets its other nonreference coordinates to zero. The increment
$\delta$ vanishes at the boundary. The opponents' data are held, and
the circle has the same exit target on both sides. This reset is feasible
from every initial strategy of player $i$, including those with positive
unassigned coordinates.

\subsection{Finite exit from the publication bridge}

The bridge permits backward stack copies while ensuring finite exit
for every initial clock and stack.

\begin{lemma}[Finite bridge]
\label{lem:finite-bridge}
Let $[u_0,v_0]$ be an interval in one edge of the polygonal circle.
Let $w:[u_0,v_0]\to[0,1]$ be continuous, vanish at its endpoints, and be one on
$[u_1,v_1]\subset(u_0,v_0)$.  Let the stack interval satisfy
$I=[u_2,v_2]\subset(u_1,v_1)$, and let $s_e>v_0$ lie on the same edge.
Suppose a protocol phase proposal $D_s$ always lies in
$[u_0,s_e]$, never lies below $\min\{s,u_2\}$, and equals $s_e$ on
the right exit cap of every native-clock lane and at every lane
boundary.  Set, in this edge coordinate,
\begin{equation}
 \begin{split}
 q^+&=q+w(s)\delta(q),\\
 s^+&=(1-w(s))(s+\rho_{\rm br})+w(s)D_s,
 \end{split}
 \label{dist:bridge}
\end{equation}
where $\rho_{\rm br}>0$ is small enough that $s+\rho_{\rm br}$ stays on
the edge whenever $w(s)>0$.  Then every real state entering this
bridge exits it to the right after finitely many iterations.
\end{lemma}

\begin{proof}
Both terms in the phase mixture are at least $u_0$, so any exit is to
the right. The clock remains in its initial
lane and is nondecreasing.  If it starts at a boundary, $D_s=s_e$ and
\[
 s^+-s=(1-w)\rho_{\rm br}+w(s_e-s)
       \ge\min\{\rho_{\rm br},s_e-v_0\}>0
\]
while it stays in the bridge, so it exits in finite time.

Otherwise suppose, for contradiction, that the orbit stays in the
bridge forever.  Write $q_*$ for its increasing limit and $b$ for the
right endpoint of its lane.  If $q_*<b$, the values of $\delta(q_n)$
are bounded below by a positive number after finitely many steps.
The finite total variation of $q_n$ then implies $\sum_nw(s_n)<\infty$.
The phase displacement satisfies $|D_s-s|\le D_{\rm br}:=s_e-u_0$.  Summing
\eqref{dist:bridge} gives
\[
 s_n-s_0\ge n\rho_{\rm br}-(\rho_{\rm br}+D_{\rm br})\sum_{t<n}w(s_t)\longrightarrow+\infty,
\]
contrary to $s_n\in[u_0,v_0]$.  This estimate explicitly permits
arbitrarily many backward stack-copy movements; their total negative
contribution is bounded by $D_{\rm br}\sum w$.

It follows that $q_*=b$.  Eventually $q_n$ is in the lane's right exit
cap, where $D_s=s_e$.  The strict increment bound from the boundary
case again forces finite exit.  This is a contradiction.
\end{proof}

For the concrete protocol, a hold proposal is $D_s=s$, a load or stack
copy is a convex combination of $s$ and a point of $I$, and an exit
proposal is a convex combination of $s$ and $s_e$, becoming exactly
$s_e$ on the right cap. These proposals satisfy the lemma for every real
clock and stack state.

\subsection{Exact loading after preparation}

Insert the bridge after the reset/computation arc and before
refinement of player $i$'s strategy. On a preparation plateau of the circle
clock, initialize player $i$'s block with the lane seed selected from the held
address register. Keep the opponents' two output registers fixed. For an
explicit everywhere continuous selector, encode the legal address $r$
as $a_r=r/N_{\rm lane}$ and assign it the seed
$q_r=(r-1+1/8)/N_{\rm lane}$. Use the clipped affine map
\[
 a\longmapsto
 \min\{q_{m-1},\max\{q_1,a-7/(8N_{\rm lane})\}\}
\]
on the clipped logical address register. For $m=2$ this is the constant
seed $q_1$. The selector has polynomial-bit dyadic coefficients, gives every legal address
its exact seed, and is continuous and feasible throughout. For all other
real addresses, Lemma~\ref{lem:finite-bridge} ensures finite exit,
including when the selected clock value is a lane boundary. The circle increment is small enough
to hit the full plateau.  Subsequent preparation ramps preserve
the seed, and the following guard holds it.  A correctly reset
computation thus reaches the bridge with exact lane seed and a held
correct output stack.

Inside the bridge blend the identity strategy proposal and the full
lane protocol with weight $w(s)$.  This produces exactly the clock
update in \eqref{dist:bridge}, while remaining feasible on every
player block.  During a load, copy or exit pulse, the circle proposal
and the baseline phase proposal lie on the same edge, so their displayed
mixture is also a valid point of $S$.

We check that entry through a partially active ramp preserves the held output.  Choose $w$ to rise linearly on $[u_0,u_1]$.
Before a valid orbit reaches $w\ge1/2$, the protocol is still in its
initial holding region, provided $\eta$ is sufficiently small compared
with $\rho_{\rm br}$ and the width of the initial holding region.  Indeed in that
region
\[
 s^+-s=(1-w)\rho_{\rm br}\ge\rho_{\rm br}/2,
 \qquad q^+-q\le\eta.
\]
The number of such iterations is at most
$2(u_1-u_0)/\rho_{\rm br}+2$.  Choosing $\eta$ so that this step count times $\eta$ is less than the
distance from the seed to the load pulse keeps $q$ before that pulse.  If $s$ enters
the full bridge core first, the phase is held there until the loading
pulse.

On the full plateau of the loading pulse, and while $s<u_1$ with
$w\ge1/2$, its target lies at least $u_2-u_1>0$ to the right of
$s$.  Equation~\eqref{dist:bridge} then increases $s$ by at least
$(u_2-u_1)/2$ each step.  Within a fixed number of steps it
enters $[u_1,v_1]$.  Choose $\eta$ so that the load plateau contains
more than that number plus two clock steps.  The next full-weight
load writes $S$ exactly to the encoded output stack.  Both the
baseline drift and the load target lie below $v_1$ during this entry,
after decreasing $\rho_{\rm br}$ if necessary, so there is no jump past the
core.

The source output register was held throughout.  Once $S$ equals its
load target, later load relaxations preserve equality.  Now $S\in I$
and $w=1$.  The subsequent reset pulse and every bit pulse are executed
with full outer weight; $S$ remains in $I$ until the exit cap.  The
native clock is strictly increasing through the finite protocol and
has step size small enough to hit every full plateau.  The four-phase
argument consequently publishes all words exactly.  The last tail
restores the spare coordinate, and the output opponents are
$\widehat p$ before the circle leaves the bridge.

The fast widths are $2^{-\mathrm{poly}(L)}$, all other gaps have
polynomial-bit dyadic lengths, and $\rho_{\rm br}$ is a positive dyadic of polynomial bit length.  A uniformly chosen
$\eta=2^{-\mathrm{poly}(L)}$ satisfies them.

One may specify the bridge constants explicitly in
an affine coordinate along a single edge.  For example take
\[
 u_0=1/16,\quad u_1=1/8,\quad u_2=1/4,\quad v_2=3/8,
 \quad v_1=1/2,\quad v_0=9/16,\quad s_e=5/8,
\]
and choose $\rho_{\rm br}<1/32$. Place an identity guard after the
bridge up to edge coordinate $3/4$, before entry to refinement. Every
right exit lands in this guard, since both $s+\rho_{\rm br}$ and $D_s$
are at most $s_e=5/8$ while the orbit is on the bridge. With the edge coordinate ranging over $[0,1]$ and the full
perimeter parametrized by $\mathbb R/\mathbb Z$, the baseline increment
on one edge is $\rho_{\rm br}=4\rho$.  During the first hold,
before $w\ge1/2$, at most $2(u_1-u_0)/\rho_{\rm br}+2$ steps occur; taking
$\eta$ below the holding-width divided by four times this bound
keeps the native clock before load.  A full load with $w\ge1/2$
reaches the core in at most
$N_0=2+\lceil 2(u_1-u_0)/(u_2-u_1)\rceil$ steps.  Take $\eta$
smaller also than the full load-plateau width divided by
$4(N_0+2)$.  Since before core entry both $s+\rho_{\rm br}$ and the load
target lie below $v_1$, entry lands in the core. These rational bounds
have polynomial bit length and admit dyadic choices of $\eta$ and
$\rho_{\rm br}$ of polynomial bit length.

\subsection{The phase schedule}

Take $S$ to be the perimeter of a rational square, with oriented
arclength $s\in\mathbb R/\mathbb Z$. The circuit represents points of
$S$ by their Cartesian perimeter coordinates.  The
maps $\operatorname{Rot}(s,h)=s+h\pmod1$ for $0\le h\le1$ and
$s\mapsto2s\pmod1$ are continuous piecewise-affine maps on a fixed
finite polyhedral subdivision, hence admit constant-size rational
affine/min/max circuits.  Periodic piecewise-linear phase gates are
implemented in the same way.

To make the perimeter implementation precise, parametrize the four
successive sides of $[0,1]^2$ by
\[
 e(t)=\begin{cases}
 (4t,0),&0\le t\le1/4,\\
 (1,4t-1),&1/4\le t\le1/2,\\
 (3-4t,1),&1/2\le t\le3/4,\\
 (0,4-4t),&3/4\le t\le1.
 \end{cases}
\]
The endpoint values agree periodically. On a fixed source side, $t$
is affine in its Cartesian coordinates. Subdivide the side times the
increment interval at the finitely many rational hyperplanes where
$t+h$ crosses a quarter-integer. On each cell
$\operatorname{Rot}(e(t),h)=e(t+h\bmod1)$ is affine. The adjacent
formulas agree at source vertices and at quarter-integer boundaries.
The same argument applies to $e(t)\mapsto e(2t\bmod1)$.
Both perimeter maps therefore have constant-size rational
piecewise-affine descriptions.
For oracle inputs near the square perimeter we give uniform bounds
on ambient extensions. The length of a shortest perimeter path between
two square points is at most twice their Cartesian $\ell^1$ distance:
on adjacent sides one can pass through the common vertex, and on
opposite sides the shorter path has length at most two while the
distance is at least one. Rotation by a common increment preserves
perimeter distance; varying $h$ adds at most $4|h-h'|$ in physical
arclength. Doubling increases path length by at most two. Thus each
Cartesian output of either map is $4$-Lipschitz in the joint $\ell^1$
metric on its domain. For a scalar output $f$ on the original compact
polyhedron $U$, use the extension
\[
   \widetilde f(y)=\min_{u\in U}\{f(u)+4\|y-u\|_1\},
\]
clipped to $[0,1]$. It agrees with $f$ on $U$ and is $4$-Lipschitz
on the ambient box. It is rational piecewise affine: on each of the
finitely many rational cells of $U$, introduce slack variables for
the absolute values; the resulting linear program has a piecewise-affine
optimal value in $y$, obtained from its finite list of bases.
The minimum over cells preserves this property. The dimensions and
cell lists are fixed, so each extension has a fixed affine/min/max
circuit. In the maximum norm, the vector outputs are therefore
$8$-Lipschitz for doubling and $12$-Lipschitz for rotation.
Fixed scalar pulse shapes admit the same extension with their own
fixed slope bound. Thus the Lipschitz factors from successive doublings
are at most $8^{h_{\rm sim}}$ for the simulation clock and
$8^{h_{\rm bit}}$ for the publication clock, including at approximate
Cartesian inputs away from the perimeter.

Reserve disjoint arcs, in cyclic order, for reset, computation, preparation,
the finite bridge, entry to refinement of player $i$'s strategy, a refinement plateau, a
transition from refinement to full descent, and full descent with a stopping interval.
The formulas in this subsection apply outside the bridge. Within it
use \eqref{dist:bridge}; its entry and exit match the base phase
advance because the bridge gate vanishes at both endpoints.  Guard arcs and
all macroscopic widths are fixed positive dyadic constants.  The
refinement plateau has length $\ell>0$.  Apart from the fast pulses,
the slopes of all phase gates are bounded by a fixed constant. On the entry ramp
the strategy update is $(1-w)I+wC_i$, with $w$ increasing from zero
to one; here $C_i$ applies $Q_p$ to player $i$'s strategy and holds the opponents' strategies fixed.
On the plateau it is $C_i$.  On the handoff it is
$(1-w)C_i+wR$.  On a neighborhood of the whole stopping interval and
its two ramps it is exactly $R$.  The return to reset is a feasible
convex blend, located where the base phase speed is one.

Choose continuous nonnegative piecewise-linear gates $d,c,a$ with
the following values; joining arcs have the indicated affine blends:
\begin{equation}
\begin{array}{c|ccc}
\text{arc}&d&c&a\\ \hline
\text{reset, computation, preparation, guards}&1&0&0\\
\text{entry to refinement}&1-w&w&0\\
\text{refinement plateau}&0&1&0\\
\text{transition to full descent}&w&1-w&0\\
\text{full-descent guards}&1&0&w_{\rm on/off}\\
\text{full descent, including stopping ramps}&D_{\rm stop}&0&1.
\end{array}
\label{circle:gates}
\end{equation}
On the two full-descent guards the strategy already uses $R$, $d=1$, and $w_{\rm on/off}$ ramps from zero to one on entry and from one to zero on exit. Between these guards $a=1$.  The function
$D_{\rm stop}$ is one before the stopping ramp, decreases linearly to zero,
vanishes on a closed interval of positive length, and rises back to
one before the strategy rule leaves the full-descent region.
The zero set of $d$ is the union of the closed refinement plateau and the
closed stopping interval.  There $c=1,a=0$
and $c=0,a=1$, respectively.

The phase increment is
\begin{equation}
 \Delta(s,x)=\rho\bigl(d(s)+c(s)V(x)+a(s)A_\epsilon(V(x))\bigr).
 \label{circle:speed}
\end{equation}
In particular $0\le\Delta\le\rho M_{\rm clk}$, where one may take the
bound $M_{\rm clk}=1+2M$. Choose a dyadic
$\rho=2^{-r(L)}$, with $r$ polynomial, satisfying all of:
\begin{equation}
 \begin{split}
 &\rho M_{\rm clk} < \text{one half of every guard or full fast plateau width},\\
 &\rho(M_{\rm clk}+2C)<\ell/2,\\
 &\rho\,\operatorname{Lip}(D_{\rm stop})<1/2.
 \end{split}
 \label{circle:rho}
\end{equation}
Also require $\rho M_{\rm clk}$ to be smaller than half the distance between
each zero set of $d$ and the boundary of the surrounding strategy-rule
region.  Such a polynomial $r$ exists: fast widths have logarithm
$O(h_{\rm sim}+h_{\rm bit})$ and $C,M_{\rm clk}$ have polynomial bit length.

The strategy and phase outputs both use the current $(x,s)$.

\begin{table}[htbp]
\centering\small
\begin{tabularx}{\linewidth}{@{}L{.205\linewidth}Y@{}}
\toprule
Parameters & Choice in dependency order and role in the proof\\
\midrule
$M,B,\alpha,C$ &
Use the payoff and derivative bounds and $0<\alpha\le(2B)^{-1}$.
Equation~\eqref{circle:budget} gives a rational budget $C$ (one may
replace $D_X^2$ there by $B$).\\[2pt]
$H,\epsilon,k,T_{\rm sim}$ &
Choose $H$ by Lemma~\ref{circle:lem-capture}; $\epsilon=2^{-H}$.
Choose $k$ by the output accuracy bound, then $T_{\rm sim}$ by
\eqref{circle:runtime}; both are integers given in binary.\\[2pt]
$N_{\rm lane},\sigma,K,B_0$ &
The spare player's action count fixes the number $N_{\rm lane}$ of lanes, reserve
$\sigma$, and stack radix $B_0$. The number of published fractions
times $k$ gives $K$.\\[2pt]
$\ell,u_0,u_1,u_2,$
$v_2,v_1,v_0,s_e$ &
Fix the macroscopic arcs, guards and stopping ramps once. The bridge
endpoints and exit target are the dyadics above. They fix all slopes
on the macroscopic arcs, the refinement length $\ell$, and the bound
$N_0$ for entry to the bridge core.\\[2pt]
$h_{\rm sim},h_{\rm bit}$ &
The first count fits at least $T_{\rm sim}+2$ periods on the computation
arc. The second aligns all lane starts and gives
$K2^{-h_{\rm bit}}\le1/(64N_{\rm lane})$. Both counts are polynomial in $L$.\\[2pt]
$\rho,\rho_{\rm br}$ &
With $M_{\rm clk}=1+2M$, use a positive dyadic $\rho$ satisfying
\eqref{circle:rho}, the stated separations around the zero-speed regions,
and $\rho_{\rm br}=4\rho<1/32$.
The shortest full computational plateau has width at least
$2^{-h_{\rm sim}}/16$.\\[2pt]
$\eta$ &
Put $N_{\rm ent}=2(u_1-u_0)/\rho_{\rm br}+2$.
In the displayed layout the distance from seed to load is
$W_s=1/(8N_{\rm lane})$ and the full load width is $W_l=1/(16N_{\rm lane})$.
Take a positive dyadic strictly below
$\min\{1/2,2^{-h_{\rm bit}}/256,W_s/(4N_{\rm ent}),
W_l/(4(N_0+2))\}$. This gives exact loading and all four bit pulses.\\
\bottomrule
\end{tabularx}
\caption{Parameters for the circle construction. The finite schedule
and all listed integers and rationals have polynomial binary descriptions,
except that $\epsilon$ is represented by $q(L)$ squaring gates. For
each small dyadic choice one can take the largest power of two strictly
below the indicated positive upper bound. All bounds for $\rho$ are fixed
before $\eta$ is selected.}
\label{tab:circle-parameters}
\end{table}

\subsection{Global single-point convergence}
\label{circle:sec-global}

We now prove the convergence assertion of
Theorem~\ref{thm:one-circle-all}. First consider a traversal after a
complete reset. Lemma~\ref{circle:reset}, preparation and the complete bridge protocol publish
opponents $p=\widehat p$ with
\[
 \min_{x_i}V(x_i,\widehat p)
 \le V(z_i,\widehat p)<\epsilon/8.
\]
They remain fixed during entry to refinement and throughout refinement. Suppose a valid
run traverses the entire refinement plateau without attaining $V(x_n)\le\epsilon/2$. Equations
\eqref{circle:budget}--\eqref{circle:merit-speed} bound the sum of its
full-plateau increments by $2\rho C$. Its first point on the plateau
overshoots the entrance by at most $\rho M_{\rm clk}$. It can therefore
advance by at most $\rho M_{\rm clk}+2\rho C<\ell/2$, contradicting a
traversal of length $\ell$. Every completed traversal has thus achieved
$V\le\epsilon/2$.

Refinement steps preserve that inequality. For the handoff, each displacement $v$
of either $C_i$ or $R$ satisfies
\[
 \nabla V(x)\cdot v\le-\|v\|^2/\alpha.
\]
A convex mixture of these displacements satisfies the same inequality
by convexity of the squared norm. The descent lemma and
$\alpha\le(2B)^{-1}$ imply nonincrease of $V$ for the mixed update.

On the following full-descent arc $A_\epsilon(V)=0$, so the phase
increment is $\rho D_{\rm stop}(s)$. On its decreasing ramp, with first zero
$s_*$, write $D_{\rm stop}(s)=\gamma(s_*-s)$. Since $\rho\gamma<1/2$,
\[
 s+\rho D_{\rm stop}(s)\le s_*.
\]
The increment bounds prevent skipping the ramp on entry. This orbit cannot complete the
revolution. It either stays in refinement with finite phase advance or
reaches full descent and cannot cross the first stopping zero.

Now begin at an arbitrary real augmented state. Every visit to the
bridge ends after finitely many iterations and exits to its right by
Lemma~\ref{lem:finite-bridge}. Outside the bridge, phase advances are
nonnegative. Between a right exit and the next visit, the phase must
traverse the complementary arc in the positive direction. Infinitely many
visits would therefore require infinitely many full revolutions around
$S$, even with backward movements inside the bridge. One such revolution
contains a full reset, a completed valid computation, preparation,
and a valid bridge pass because the
upper increment bound prevents skipping any full reset or fast plateau.
The preceding argument shows that this revolution cannot finish. Therefore
there are only finitely many bridge visits.

After the last visit, lift the nonnegative phase increments to the
real line. Their sum is finite, since an unbounded lift would force
another bridge visit. Thus $s_n\to s_\infty$ and each nonnegative
term in the speed tends to zero:
\begin{equation}
 d(s_n)\to0,\qquad c(s_n)V(x_n)\to0,\qquad
 a(s_n)A_\epsilon(V(x_n))\to0.
 \label{circle:finite-phase}
\end{equation}
There are two possible zero-speed limit regions.

If $s_\infty$ lies on the closed refinement plateau, opponents are
ultimately held fixed and the strategy sequence consists of full or
relaxed refinement steps. At the entrance endpoint the entry weights tend
to one. At the exit endpoint a nondecreasing lifted phase approaches
from within the refinement plateau; if an iterate reaches that endpoint and phase
advance becomes zero, the speed formula forces $V=0$. In every case
\eqref{circle:finite-phase} gives $V(x_n)\to0$. The Fej\'er argument
following \eqref{circle:budget} then gives convergence to one Nash
point.

If $s_\infty$ lies in the closed stopping interval, a whole neighborhood
of that interval uses exactly $R$. Equation
\eqref{circle:finite-phase} gives $A_\epsilon(V(x_n))\to0$.
Since $A_\epsilon(t)=t$ for $t\ge2\epsilon$, eventually
$V(x_n)<2\epsilon$. Lemma~\ref{circle:lem-capture} gives finite length
and a single Nash limit for the strategy tail.

In both cases the strategy converges to a Nash point and the phase to
$s_\infty$, giving the asserted limit in $X_G\times S$.

\subsection{Compilation and actual bit costs}

The ten machine registers occupy strategy coordinates. Publication
uses player $i$'s clock coordinate $q$, one spare probability $v$, and the circle
as the output stack. The clock lane identifies $v$. All choices can
be duplicated over at most $2(m-1)$ lanes with polynomial circuit
growth.  Publication has polynomially many word-address gates.

The integers $C_{\rm reg},B_0,D_0,D_1,K$ and the two doubling counts $h_{\rm sim},h_{\rm bit}$ have polynomial
binary descriptions.  The constants $\sigma$, $\rho$, $\eta$, clock
boundaries and pulse widths have binary encoding length polynomial in $L$.
The popper, snapshot, publication and copy formulas have bounded
arithmetic degree and rational coefficients of polynomial bit length.  Clock-distance and fast
phase circuits are piecewise affine.  The program constructs its
exponentially long output stack over exponentially many inexpensive
updates. For a legal publication stack, an unreduced common denominator
divides $2^k B_0^K$ before the fixed register scaling, since the final
tail is $C_{\rm reg}u$ and the $K$ preceding operations have the form
\eqref{dist:push}. Its reduced denominator actually has at least $K$ binary digits
for $K\ge1$. To see this, the first push gives $(2+u)/8$ or
$(5+u)/8$. For $u=0$ both are nonintegral dyadics; for
$0<u<1$ dyadic their reduced denominators are also even. Each subsequent
push adds an integer, preserving the negative $2$-adic valuation, and
then divides by the even base $B_0$. Thus the exponent of two in the
denominator increases at every push. The held accumulator $t/C_{\rm reg}$
and its physical scaling by $1/16$ retain this lower bound. There is
at least one published fraction since the opponents provide at least
five independent coordinates, only one of which is the spare. Thus
$K\ge k$ and legal intermediate states may require exponentially many
bits as $L$ grows. The compiler writes gate descriptions
for pushes and pops, while the orbit builds the stack.

On a rational query, payoff evaluation and differentiation have polynomial
formal degree on the bounded strategy domain. Projection and fast-phase
gates are piecewise affine. The fixed machine decoder and the publication
formulas have bounded multiplication depth per operation. A machine
proposal evaluates one layer of the fixed transition formulas. The intermediate
and output bit lengths of these arithmetic operations are consequently
polynomial in $L$ and the current rational query length, uniformly in
the register contents.
Lemma~\ref{circle:lem-cutoff} gives the exact value of the masked cutoff
within the same time bound.

For real-oracle evaluation the popper has Lipschitz constant
$O(C_{\rm reg})$, and polynomially many polygon doublings implement the
rapid periodic gates with a combined Lipschitz constant of the form $2^{\operatorname{poly}(L)}$.
The composition of all submaps other than the cutoff has a Lipschitz bound of the form
$2^{\operatorname{poly}(L)}$. The cutoff is $2$-Lipschitz and
Lemma~\ref{circle:lem-cutoff} evaluates it to $p+\operatorname{poly}(L)$
bits. Thus polynomially many guard bits suffice for the complete update.

This completes the proof of Theorem~\ref{thm:one-circle-all}.

%% file: figures/circle_publication.tex
\begin{figure}[htbp]
\centering
\begin{tikzpicture}[
  x=1cm,y=1cm,font=\footnotesize,text=pSevenInk,
  every node/.style={inner sep=1.3pt},
  panel/.style={font=\small\sffamily\bfseries,anchor=west},
  guide/.style={draw=pSevenGray,densely dotted,line width=.45pt},
  edge/.style={draw=pSevenInk,line width=.65pt},
  direction/.style={draw=pSevenInk,line width=.72pt,-{Stealth[length=1.6mm]}},
  stack/.style={draw=pSevenBlue,line width=2pt},
  core/.style={draw=pSevenTeal,line width=2.9pt},
  pulse/.style={draw=pSevenTeal,fill=pSevenTeal!12,line width=.7pt}
]
  \node[panel] at (.02,5.26) {(a) Phase schedule on $S$};
  \node[panel] at (4.78,5.26) {(b) One-bit publication in a native clock lane};

  \begin{scope}[shift={(.37,1.03)},x=3.36cm,y=3.36cm]
    \draw[edge] (0,0) rectangle (1,1);
    \draw[direction] (0,.88) -- (0,.77);
    \draw[direction] (0,.55) -- (0,.44);
    \draw[direction] (0,.23) -- (0,.12);
    \draw[direction] (.71,0) -- (.86,0);
    \draw[direction] (1,.1) -- (1,.24);
    \draw[direction] (1,.7) -- (1,.84);
    \draw[direction] (.84,1) -- (.69,1);
    \draw[direction] (.27,1) -- (.12,1);
    \node[right] at (.025,.77) {register reset};
    \node[right] at (.025,.48) {compute};
    \node[right] at (.025,.19) {prepare};
    \node[left] at (.975,.18) {entry};
    \node[left,align=right] at (.972,.49) {refinement\\[-1pt]plateau};
    \node[left] at (.975,.77) {handoff};
    \node[above] at (.50,1.033) {full descent};
    \node[below] at (.50,.977) {stop};
    \draw[core] (1,.35) -- (1,.63);
    \draw[core] (.38,1) -- (.62,1);

    \draw[draw=pSevenBlue!50,line width=1.15pt] (.0625,0) -- (.5625,0);
    \foreach \xx in {.0625,.5625}
      \draw[pSevenBlue!75,line width=.65pt] (\xx,-.028) -- (\xx,.028);
    \draw[stack] (.25,0) -- (.375,0);
    \node[above,text=pSevenBlue] at (.3125,.014) {$I$};
    \node[below,anchor=north west,text=pSevenBlue] at (.59,-.015) {bridge};
    \draw[draw=pSevenBlue!70,line width=.45pt] (.558,-.028) -- (.59,-.064);

    \draw[guide] (.25,-.025) -- (.015,-.23);
    \draw[guide] (.375,-.025) -- (.72,-.23);
    \draw[stack] (.015,-.26) -- (.72,-.26);
    \foreach \xx in {.015,.72}
      \draw[pSevenBlue] (\xx,-.285) -- (\xx,-.235);
    \node[above,text=pSevenBlue] at (.366,-.248) {raw stack $t$};
    \node[below] at (.015,-.29) {$0$};
    \node[below] at (.72,-.29) {$C_{\rm reg}$};
  \end{scope}

  \begin{scope}[shift={(4.86,0)},x=10.45cm]
    \draw[edge] (0,3.75) -- (1,3.75);
    \foreach \xx in {0,1}
      \draw[pSevenInk] (\xx,3.66) -- (\xx,3.84);
    \node[below] at (0,3.65) {$b_{r-1}$};
    \node[below] at (1,3.65) {$b_r$};
    \draw[draw=pSevenGray,line width=2.2pt] (0,3.75) -- (.053,3.75);
    \draw[draw=pSevenGray,line width=2.2pt] (.88,3.75) -- (1,3.75);
    \draw[direction] (.70,3.75) -- (.817,3.75);
    \fill[pSevenInk] (.125,3.75) circle (1.65pt);
    \foreach \start/\finish in {.25/.375,.4375/.5,.625/.639}
      \draw[draw=pSevenTeal,line width=2.1pt] (\start,3.75) -- (\finish,3.75);
    \foreach \xx/\name in {.025/exit,.125/seed,.3125/load,.46875/{opponent reset},.632/{$K$ bits},.94/exit}
      \node[above] at (\xx,3.86) {\name};
    \node at (.5,4.57) {$q^+=q+\delta(q)$\quad on the bridge core $w(s)=1$};
    \draw[guide] (.6318,3.67) -- (.025,2.62);
    \draw[guide] (.6322,3.67) -- (.975,2.62);
    \node[fill=white] at (.50,2.91) {one of the $K$ bit periods};

    \draw[draw=pSevenGray,line width=.45pt] (0,1.92) -- (1,1.92);
    \foreach \off in {0,.25,.5,.75}{
      \draw[pulse] ({\off+1/32},1.92)
        -- ({\off+2.5/32},2.42) -- ({\off+5.5/32},2.42)
        -- ({\off+7/32},1.92) -- cycle;
    }
    \foreach \xx/\name in {.125/Snapshot,.375/Publish,.625/Pop,.875/Copy}
      \node[font=\footnotesize\bfseries] at (\xx,1.48) {\name};
    \node[anchor=base] at (.125,.91) {$v\gets\sigma y$};
    \node[anchor=base] at (.375,.91) {$y\gets\tfrac12(v/\sigma+b(t)M')$};
    \node[anchor=base] at (.625,.91) {$v\gets\sigma\operatorname{pop}(t)$};
    \node[anchor=base] at (.875,.91) {$t\gets v/\sigma$};
  \end{scope}

\padfigurebounds
\end{tikzpicture}
\caption{In (a), arrows order the stages around the square. The register
reset initializes both machine banks. The thick teal arcs
are the zeros of $d(s)$. The phase stops there when $V=0$ on the refinement
plateau or $V\le\epsilon$ on the stopping interval. The stack interval $I$
lies inside the bridge. A stack copy can decrease $s$, while every entry
exits to the right in finite time by Lemma~\ref{lem:finite-bridge}.
In (b), native clock $q$ advances in the selected lane while the circle stores
the stack. After loading the stack, the opponent reset assigns each
opponent of player $i$ its pure reference strategy. Four pulses write the leading bit $b(t)$ to $y$ using the spare
probability $v$. The publish pulse uses $M'=M$ for a nonspare player and
$M'=M-\sigma$ for the spare player. The final pop restores $v=u$.}
\label{fig:circle-publication}
\end{figure}
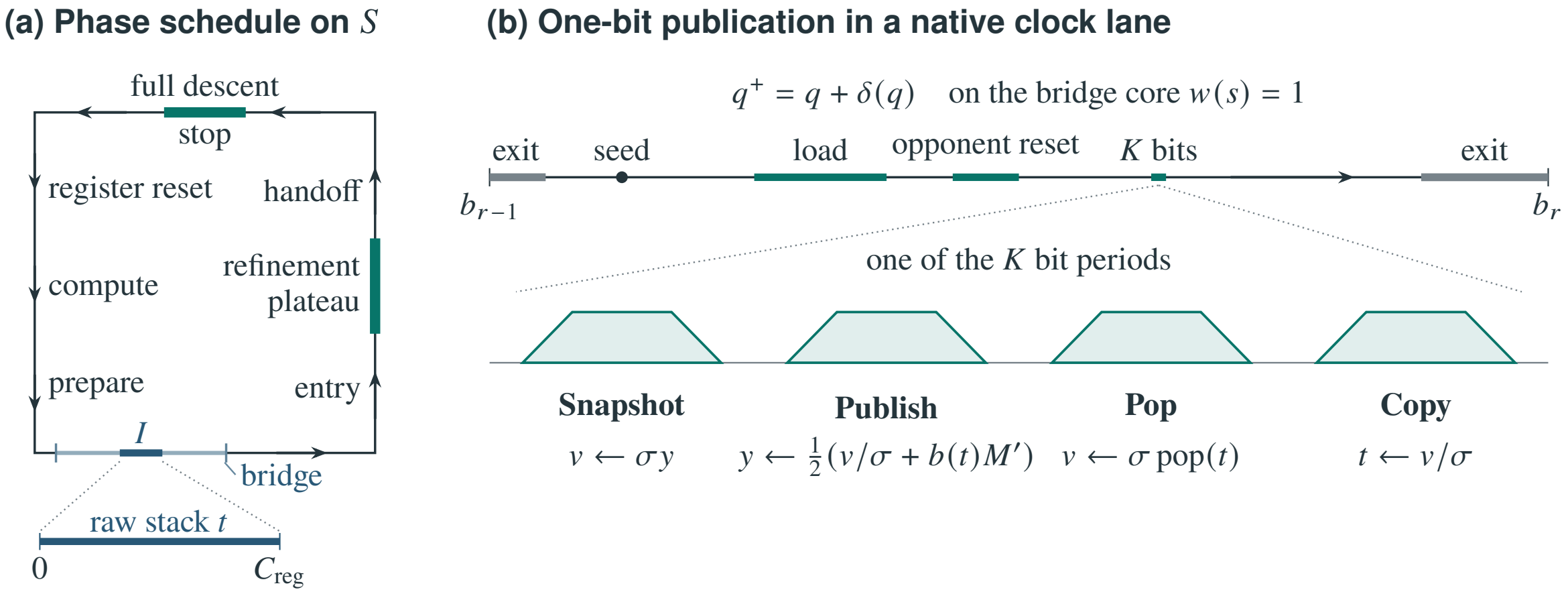

%% file: sections/representation_limits.tex
\section{Representation limits and finite observations}
\label{sec:representation-limits}

\subsection{Why a purely piecewise-affine extension cannot cover all games}
The bimatrix theorem uses rational piecewise-affine computation.
The fixed-point geometry of this gate basis restricts the games it can cover.

\begin{proposition}[Rational fixed points of piecewise-affine selfmaps]
\label{prop:rational-pl-fixed}
Let $X$ be a nonempty compact rational polytope. Every continuous
rational piecewise-affine selfmap $T:X\to X$ has a rational fixed point.
Consequently, Nash point-convergence of such a map implies that the game
has a rational Nash equilibrium.
\end{proposition}
\begin{proof}
Brouwer's theorem gives a fixed point $z$. Refine the finite piecewise-affine
description to a cover by closed rational polyhedra. On a cell containing
$z$, write $T(x)=Ax+c$ with rational $A,c$. The system consisting of
the cell inequalities, the inequalities for $X$, and $(I-A)x=c$ is a
nonempty rational polyhedron. It contains a rational point, which is
fixed by $T$. A fixed orbit must itself lie in the target set whenever
every orbit converges to that set.
\end{proof}

Consider three binary players with action-one probabilities $x,y,z$.
Specify their advantages of action one over action zero by
\begin{equation}
 D_1(y,z)=\tfrac14+\tfrac12z-y,\quad
 D_2(x,z)=x-\tfrac14-\tfrac12z,\quad
 D_3(x,y)=\tfrac12-(2x-\tfrac12)(2y-\tfrac12).
 \label{eq:irrational-game}
\end{equation}
Each expression is separately affine in its opponents, so assigning
action-zero payoff zero and action-one payoff $D_i$ at each pure opponent
profile defines an explicit rational game. Positive affine payoff
normalization preserves its equilibria.

\begin{example}[A rational game with no rational Nash point]
\label{ex:irrational-ne}
The game in \eqref{eq:irrational-game} has the unique Nash profile
\[
 z=1/\sqrt2,\qquad x=y=\tfrac14+\frac{1}{2\sqrt2}.
\]
It therefore admits no rational piecewise-affine Nash point-convergent
selfmap of its original strategy cube.
\end{example}
\begin{proof}
For fixed $z$, put $b=1/4+z/2\in[1/4,3/4]$. If $x=0$, the second
player's strictly negative advantage forces $y=0$, contradicting the
first player's strictly positive advantage $b$. If $x=1$, it forces
$y=1$, contradicting the first player's strictly negative advantage
$b-1$. Hence $0<x<1$, so the first player's indifference gives $y=b$.
Since $0<y<1$, the second player's indifference gives $x=b$. At this
pair $D_3=1/2-z^2$. At $z=0$ it is positive and at $z=1$ it is
negative, so the third player must be mixed and $z=1/\sqrt2$.
Conversely these coordinates make all advantages zero. The fixed-point
proposition proves the dynamical assertion.
\end{proof}

Within the gate basis of Definition~\ref{def:models}, a native
Nash point-convergent circuit for this game must use multiplication
of nonconstant quantities: affine, minimum and maximum gates alone
give a rational piecewise-affine map. A quadratic update suffices. Put
$f(s)=s+(1/2-s^2)/4$ and define the rational polynomial map
\[
 T(x,y,z)=\bigl(\tfrac14+\tfrac12 f(z),\
                 \tfrac14+\tfrac12 f(z),\ f(z)\bigr).
\]
For $z_*=1/\sqrt2$, the identity
$f(s)-z_*=(s-z_*)\bigl(1-(s+z_*)/4\bigr)$ places $f(s)$ between $s$
and $z_*$ for $s\in[0,1]$ and reduces the error by a factor at most
$1-z_*/4<1$. Thus $T$ preserves the strategy cube and $z_n\to z_*$.
Since $x_n=y_n=1/4+z_n/2$ for $n\ge1$, every orbit converges to the
equilibrium in Example~\ref{ex:irrational-ne}.

\subsection{What a fixed number of exact updates can reveal}
Fixed-dimensional affine Nash search gives a complexity consequence
when finitely many exact updates expose an equilibrium.

\begin{proposition}[Finite affine visibility]\label{prop:finite-visibility}
Fix an integer $k\ge0$. Suppose $G\mapsto T_G$ has a uniform exact
rational evaluator of cost polynomial in $L+b(r)$. If every rational
bimatrix game has a pure profile $x$ for which
\[
 \aff\{x,T_G(x),\ldots,T_G^k(x)\}\cap\NE(G)\ne\varnothing,
\]
then $\PPAD\subseteq\FP$.
\end{proposition}
\begin{proof}
Enumerate the pure profiles, whose number is bounded by the explicit
table size. For each, compute the first $k$ updates. A fixed number of
polynomial-time evaluations has polynomial output length and cost.
Gaussian elimination gives a rational parametrization of the affine span
with at most $k$ real variables and polynomial-bit coefficients. In those
variables, simplex feasibility and all Nash inequalities have degree at
most two and polynomial description size. Fixed-dimensional real
algebraic sampling decides feasibility and provides an algebraic sample
in polynomial time\cite{basu,bpr}. See also the affine-search result
in~\cite[Theorem~4.1]{bpp}. At least one pure probe succeeds.
Exact sign tests on its algebraic sample identify the two supports.
The support linear program of Lemma~\ref{bima:targets} then returns a
rational equilibrium with those supports in polynomial time. This solves
the PPAD-complete exact bimatrix search problem~\cite{cdt}.
\end{proof}

Under $\PPAD\not\subseteq\FP$, for every such evaluator and every
fixed $k$ there is a bimatrix game in which each pure profile,
together with its first $k$ iterates, spans an affine space disjoint
from $\NE(G)$.

\subsection{The cost of reaching small regret}
\label{sec:orbit-cost}

For rational $n\times n$ games with payoffs in $[0,1]$, Chen, Deng
and Teng~\cite[Theorem~1.2]{cdt} prove that finding an additive
$1/n$-Nash equilibrium is PPAD-complete. For an update $T_G$ write
\[
 \tau_G(x,\varepsilon)=\min\{k\ge0:J(T_G^k(x))\le\varepsilon\},
\]
with value $+\infty$ if the set is empty. Point convergence to a Nash
equilibrium makes each such hitting time finite for $\varepsilon>0$.

\begin{proposition}[A conditional lower bound on the time to small regret]
\label{prop:orbit-hitting-barrier}
Let $T_G$ be the compiled bimatrix map of Theorem~\ref{thm:compact-bimatrix}.
If a polynomial $p$ satisfies
\[
   \min_{x\ \mathrm{pure}}\tau_G(x,1/n)\le p(|G|)
\]
for every rational $n\times n$ game with payoffs in $[0,1]$, then
$\PPAD\subseteq\FP$. The implication also holds with the minimum replaced
by $\tau_G(s(G),1/n)$ for any polynomial-time computable rational start
$s(G)$.
\end{proposition}
\begin{proof}
Compile the affine/min/max circuit and let $D_C$ be the product of
the denominators of its rational coefficient occurrences, including
affine constants. Its binary length is polynomial in $L=|G|$.
If $q_0$ is a common denominator of the initial coordinates, all
coordinates after $k$ steps admit the common denominator $q_0D_C^k$.
Indeed, after resolving minima and maxima at a given input, each
coefficient path in one circuit evaluation uses each coefficient
occurrence at most once, as in Lemma~\ref{lem:pl-costs}. Every output
denominator therefore divides the input common denominator times $D_C$.
Since all profile coordinates belong to $[0,1]$, their numerators in
this representation are at most $q_0D_C^k$. Thus each coordinate has
bit length $O(1+\log q_0+k\log D_C)$ and exact simulation of any
polynomial number of steps takes polynomial time. For a pure start
$q_0=1$; for $s(G)$, the product of the input denominators has
polynomial bit length.

Run the $n^2$ pure starts in parallel rounds, testing $J\le1/n$ exactly
after each round, including round zero. Under the hypothesis a test
succeeds in polynomial time. For the prescribed start a single run
suffices. The accepted rational profile solves the approximation
problem above.
\end{proof}

Under $\PPAD\not\subseteq\FP$, for every polynomial $p$ some normalized
square bimatrix game requires more than $p(L)$ steps from \emph{every}
pure start to attain regret $1/n$. This concerns a first visit, so it
also applies to any time after which the regret stays below that level.

\paragraph{The other representations.}
For $H_G$, consider an $n\times n$ game ($n\ge2$) in which each player
earns $1$ for choosing the first action and $0$ otherwise. Start both
players at their last action. Regret at most $1/2$ requires both
first-action probabilities to rise from $0$ to at least $1/2$. By
\eqref{approx:definition}, each coordinate changes by at most
$\delta_G=2^{-T(G)-2}$ per step. Hence $\tau_G(x_0,1/2)\ge
1/(2\delta_G)=2^{T(G)+1}$. The specified preprocessing machine writes
data for all $2n$ coordinates, so $T(G)=\Omega(n)$ without artificial
delay. The two binary-payoff tables have encoding length $L=\Theta(n^2)$,
giving an unconditional $2^{\Omega(\sqrt L)}$ lower bound from this start.

For the exact rational evaluator of Theorem~\ref{thm:universal-rational},
a polynomial bound on both the first hitting time and the bit lengths
of the queried states would again give a polynomial search algorithm
from a computable start. Its one-step bit bound alone supplies no
analogue of $q_0D_C^k$ for the whole trajectory. The one-circle compiler
also uses products. For instance, after $j$ legal pushes in
\eqref{dist:push}, the stack has a representation with denominator
$q B_0^j$ if the initial tail has denominator $q$. Its binary length
is $O(1+\log q+j\log B_0)$, with $j$ ranging up to the programmed
output length $K$, which can be exponential in $L$.

The real evaluator gives a separate finite-horizon argument for the
one-circle compiler. Its proof bounds the Lipschitz constant of the
complete update in maximum norm by $\Lambda_L=2^{\mathrm{poly}(L)}$,
which we take at least two. From a rational start, simulate $m$ steps
at absolute precision $2^{-b}$, rounding each output to a feasible
rational state. This is achieved by Euclidean projection of each
strategy block and selection of a nearest point on the four rational
edges for the phase. Given a dyadic approximation to a feasible output,
these operations add at most a polynomial dimension factor $C$ to the
error bound and have polynomial bit cost. The accumulated error is at
most $C2^{-b}\sum_{j=0}^{m-1}\Lambda_L^j$. Taking
$b=O(m\log\Lambda_L+\log(Cdn))$ with a sufficient absolute constant
makes the error at most $1/(4dn)$. By~\eqref{approx:regret}, an exact
iterate with regret at most $1/(2n)$ then yields a computed profile with
regret at most $1/n$. Testing each computed profile for the latter
inequality proves that a polynomial first-hitting bound for $1/(2n)$
from a polynomial-time computable augmented start on all normalized
square bimatrix games would imply $\PPAD\subseteq\FP$.

\paragraph{The equilibrium selected by an orbit.}
Proposition~\ref{prop:orbit-hitting-barrier} asks for any profile of
small regret. Predicting the equilibrium selected by a prescribed
orbit is a different search problem. Goldberg, Papadimitriou and
Savani~\cite{gps} prove PSPACE-completeness results for
specified selection procedures, including finding an equilibrium
obtainable by Lemke--Howson. For the moving-window update, the final
terminal label specifies a direction toward a projected representative,
while the window can close at any limiting center reached along that
motion. A PSPACE-hardness result for predicting this update's limit
from a specified rational start would require a reduction for its own
selection rule.

%% file: sections/bpp_conclusions.tex
\section{Mathematical conclusions and the local-tractability conjecture}
\label{sec:discussion}

\subsection{The exact-rational-query antecedent}

Let $\Aloc^{\mathrm{rat},\mathcal G}$ denote the following form of (A):
a uniform algorithm computes a continuous, rational-preserving native
successor exactly on rational inputs in time polynomial in the game and
query lengths, and its iterates converge to a Nash point from every real
profile in every game of $\mathcal G$. For a continuous-time version,
the queried object is the vector field.

\begin{theorem}[The local-tractability hypothesis for exact rational queries]
\label{thm:bpp-rational-interface}
The map $K_G$ of Theorem~\ref{thm:universal-rational} establishes
$\Aloc^{\mathrm{rat},\mathrm{finite}}$ and fixes every Nash profile.
Its displacement field generates a flow satisfying (A+) on the same
game class. For every fixed polynomial $p$ and every feasible rational
$r$ with $b(r)\le p(L)$, the following operations take polynomial time in $L$:
\begin{enumerate}
\item writing the successor $K_G(r)$ and the vector $d_G(r)=K_G(r)-r$,
\item testing whether $d_G(r)=0$ and, if it is nonzero, writing
$d_G(r)/\|d_G(r)\|_\infty$ exactly.
\end{enumerate}
Any polynomial-time adaptive procedure making polynomially many such
queries has a polynomial-time simulation without the local-update oracle.
\end{theorem}
\begin{proof}
Theorem~\ref{thm:universal-rational} gives point convergence for the
iterates and the flow, the fixed-point identity, and an exact evaluator
of cost $q(L+b(r))$ for a fixed polynomial $q$. Its cost on the stated
queries is at most $q(L+p(L))$, which also bounds output length.
Rational subtraction, zero testing, maximum absolute value and division
by a nonzero rational all take polynomial time at these bit lengths.
Substitution of the evaluator for each oracle call reproduces the
adaptive transcript exactly.
\end{proof}

In continuous time, $d_G(r)$ is the velocity of the displacement flow
$\dot x=K_G(x)-x$ at $r$. The bit bound also gives a fixed
polynomial $Q$ such that $d_G(r)\ne0$ implies
$\|d_G(r)\|_\infty\ge 2^{-Q(L+b(r))}$, by bounding a nonzero
coordinate's reduced denominator.

\begin{corollary}[Consequences for explicit local models]
\label{cor:bpp-existing-interfaces}
In the exact rational model, the implication of
\cite[Conjecture~5.1]{bpp} for all explicit finite rational games is
equivalent to $\PPAD\subseteq\FP$, for either the discrete update or
the continuous-time vector field. This remains true with (A+) as the
dynamical hypothesis. Under $\PPAD\not\subseteq\FP$ these
model-specific implications are false.

In the requested-precision model, $H_G$ and its displacement field
satisfy (B+) for every explicit finite rational game. In the uniformly
compiled affine/min/max model, $T_G$ satisfies (A) in discrete time
for every rational bimatrix game.
\end{corollary}
\begin{proof}
Theorem~\ref{thm:bpp-rational-interface} establishes the exact-query
antecedents without a complexity assumption. An implication with one
of those antecedents therefore has the truth value of its consequent.
Theorem~\ref{thm:universal-approx} gives convergence, Nash
stationarity and strict decrease of $L_G$ for both time conventions.
Subtracting an approximation of $x$ from one of $H_G(x)$ with one extra
bit of accuracy gives the field to the requested precision.
Theorem~\ref{thm:compact-bimatrix} gives the discrete-time conclusion.
Appending affine subtraction computes its displacement. The convergence
proof applies to iterates of $T_G$.
\end{proof}

\subsection{Dynamics, progress certificates and black-box queries}

\begin{table}[htbp]
\centering\small
\setlength{\tabcolsep}{4pt}
\begin{tabularx}{\linewidth}{@{}l l c c c c c Y@{}}
\toprule
Family & Time & (A) & (A+) & (B) & (B+) & (C) & Finite arrival / bounded state \\
\midrule
$H_G$ & discrete & yes & yes & yes & yes & no & finite arrival fails \\
      & flow     & yes & yes & yes & yes & no & discrete model \\
$K_G$ & discrete & yes & yes & open & open & no & finite arrival fails in general \\
      & flow     & yes & yes & open & open & no & discrete model \\
$T_G$ & discrete & yes & finite $E$ & open & no & no & no certificate proved \\
      & flow     & open & no & open & no & no & discrete model \\
$\widehat T_G$ & discrete & \multicolumn{5}{l}{point convergence on $X_G\times S$} & augmented space \\
\bottomrule
\end{tabularx}
\caption{Dynamical clauses of \cite[Definition~2.1]{bpp} and the
finite-state hypotheses of \cite[Sec.~4.4]{bpp}. Here $E=\NE(G)$.
An entry marked \emph{no} fails on the full game class, and
\emph{open} denotes a property unproved here. For $T_G$, discrete
(A+) holds for finite $E$ and fails in general.}
\label{tab:bpp-clauses}
\end{table}

\paragraph{Stationarity and Lyapunov functions.}
Both $H_G$ and $K_G$ have precisely the Nash set as their fixed points.
For $H_G$, \eqref{approx:strict-descent} and its differential estimate
supply the strict decrease in (B). The definition allows positive
values at Nash profiles. If $E$ is finite, its connected components are
singletons, so $H_G$ also satisfies (C) on this subclass.

The distinction between (B+) and (C) already appears on the degenerate
$3\times3$ game of Milionis, Papadimitriou, Piliouras and Spendlove
\cite{mpps}, whose Nash set is a topological circle. The selected
algebraic point $z$ belongs to this circle. Each $g_j$ in
Lemma~\ref{approx:algebraic-contraction} vanishes at $z_j$ and has
secant slope at least $m>0$. Integration yields
$f(e)-f(z)\ge m\|e-z\|_2^2/2$ at every other Nash profile $e$.
Thus $L_G$ varies on the component. A change of witness or update
cannot establish (C) for all games. For this same game,
\cite[Definition~1 and Theorems~1--2]{mpps} rules out a continuous
Lyapunov function that decreases strictly off Nash and is constant on
each Nash component for any Nash-stationary semiflow or discrete
dynamic. Clause (C) would furnish such a witness.

The same game uses the bounded-action branch \eqref{bima:small} of
$T_G$. Its finite set $Z$ of representatives is strictly smaller than
the Nash circle. At every $x\in E\setminus Z$ the squared distance to
$z_0$ decreases strictly after one step, so $T_G(x)\ne x$. Thus the
discrete update and its displacement field both fail Nash stationarity
there. For $\widehat T_G$, projecting to the strategy profile removes
a persistent phase on which the next update can depend.

\paragraph{Bounded encodings and finite arrival.}
In the finite encoding of \cite[Sec.~4.4]{bpp}, one polynomial in
$L$ bounds the state length throughout iteration. Uniform circuits
compute a successor on the encoded rational profiles and a
polynomial-bit integer rank that increases at each non-Nash update.
Every encoded orbit reaches a Nash equilibrium in finitely many steps.
The reduction in \cite[Theorem~4.4]{bpp} takes encoded equilibria
to be fixed and uses these hypotheses for bimatrix games to obtain $\PPAD=\mathsf{CLS}$. Polynomial-bit inputs
in Theorem~\ref{thm:bpp-rational-interface} guarantee polynomial-bit
answers to each query, while iterating the answer can increase its
encoding length. The real-valued $L_G$ in
Theorem~\ref{thm:universal-approx} is available to absolute precision.
Its strict decrease does not supply an integer progress unit.

Even for a bimatrix game with a unique equilibrium $z$, $H_G$ cannot
reach $z$ in finitely many steps from $x\ne z$. Indeed
\[
 \|H_G(x)-z\|_2
 \ge [1-a_G(x)(1+\kappa)]\|x-z\|_2>0
\]
by \eqref{approx:definition}, contraction of $U$ about $z$, and
$a_G(x)\le\delta_G\le 1/8$. On the full finite-game class,
Example~\ref{ex:irrational-ne} gives a separate obstruction: its
unique Nash point is irrational, so a rational-preserving update
cannot reach it in finite time from a rational start. For rational
bimatrix games, it remains open whether a uniform pair of successor
and rank circuits can satisfy the finite-encoding and finite-arrival
requirements of \cite[Sec.~4.4]{bpp}.

\paragraph{The Proving Game.}
In \cite[Sec.~5.1, Theorem~5.3]{bpp}, a polynomial-time player queries
a claimed discrete dynamic on a bimatrix game. The adversary may
exhibit a compatible convergent dynamic after the transcript is known.
Under $\PPAD\not\subseteq\FP$ the adversary has a winning strategy.
Theorem~\ref{thm:bpp-rational-interface} gives a concrete witness for
the explicitly encoded rational-query version: the family $K_G$ is
fixed before the first query and implements every answer in polynomial
time. If a polynomial-time player using these answers always found the
inverse-polynomial approximation required by the Proving Game, the
simulation would solve that PPAD-complete bimatrix problem in
polynomial time.

\subsection{Open problem: compact synthesis on the strategy space}

Does every explicit finite rational game admit a uniformly compiled
polynomial-size update on $X_G$ satisfying both evaluation guarantees
of Definition~\ref{def:models} and Nash point convergence from every
real start? Multiplication is allowed in this question:
Proposition~\ref{prop:rational-pl-fixed} excludes a universal rational
piecewise-affine construction. Theorem~\ref{thm:circle-homology} rules
out factoring the particular auxiliary-circle update through $X_G$.
A different native construction remains possible.

%% file: sections/weighted_recovery.tex
\section{Residual-weighted native recovery}\label{sec:weighted-recovery}\label{weighted:sec:weighted-recovery}

Write the strategy profile in base coordinates $p$ and fiber coordinates $q$. Given a map on the base, we bound the accumulated error in a projected-gradient update on the fiber. The first construction allows the mass of the fiber simplex to vary with $p$. The base map and its Nash-completion hypothesis are inputs to these reductions. The second chooses the fiber weight from a power-law bound on the decrease in base distance.

\subsection{A common residual weight, including varying mass}
Group $m+1$ probabilities from the designated player's simplex into one mass coordinate $S(p)\in[0,1]$. Denote the remaining $m$ independent probabilities by $q$. The native domain is exactly
\[
 X=\{(p,q):p\in P,\ q\in Q(S(p))\},\qquad
 Q(s)=\{q\in\R^m:q\ge0,\ \mathbf 1^\top q\le s\}.
\]
The omitted grouped probability is $S(p)-\mathbf 1^\top q$. Here $P$ is the base, a product of simplexes, and $S$ is affine on $P$. For fixed $p$, every gain is affine in $q$ because only the designated player's strategy varies. Use these affine formulas also outside the feasible fiber. The function $\phi_p(q)=\Phi(p,q)$ on $\R^m$ is convex, nonnegative and differentiable, with a gradient Lipschitz bound $L_q$ uniform on $P$. Write each gain as $a_\ell^\top q+c_\ell$. Substitution of the omitted probability gives $|(a_\ell)_j|\le2$ because each coefficient is a difference of two payoff differences in $[-1,1]$. Hence $\|a_\ell\|^2\le4m$. The positive-part function is $1$-Lipschitz, so the gradient of $d^{-1}\sum_\ell[a_\ell^\top q+c_\ell]_+^2$ is Lipschitz with constant at most $(2/d)\sum_\ell\|a_\ell\|^2\le8m\le8d$, including at zero gains. Fix $h=1/(16d)$. The projections admit exact circuits over rational affine, minimum, and maximum gates. These clip and sort the coordinates, form the prefix thresholds using fixed integer reciprocals, and take their maximum with zero.

\begin{lemma}[Projected-gradient inequality on a fiber]
For $C=Q(S(p))$, let $R_p(q)=\Pi_C(q-h\nabla\phi_p(q))$. For every $q\in\R^m$ and $z\in\argmin_C\phi_p$,
\begin{equation}\label{weighted:eq:fejer}
 \|R_p(q)-z\|^2\le \|q-z\|^2-(1-hL_q)\|R_p(q)-q\|^2-2h(\phi_p(R_p(q))-\phi_p(z)).
\end{equation}
\end{lemma}
\begin{proof}
Write $v=R_p(q)$. Convexity and smoothness give $\phi_p(v)-\phi_p(z)\le\nabla\phi_p(q)^\top(v-z)+(L_q/2)\|v-q\|^2$. The projection inequality at $z\in C$ bounds the gradient term multiplied by $h$ by $(q-v)^\top(v-z)$. Expanding the squared distances proves the claim. The projection optimality condition also gives $\operatorname{Fix}(R_p)=\argmin_C\phi_p$.
\end{proof}
\begin{theorem}[Limits of the residual-weighted update]\label{weighted:thm:common}
Let $B:P\to P$ be continuous. Suppose there exist $b\in P$ and $\vartheta<1$ such that
\begin{equation}\label{weighted:eq:contract}
 \|B(p)-b\|\le\vartheta\|p-b\|\quad(p\in P).
\end{equation}
Define $w=\Phi(p,q)/2$ and the autonomous native update
\begin{equation}\label{weighted:eq:transfer}
 \boxed{\quad p^+=(1-w)p+wB(p),\qquad
 q^+=(1-w)q+w\Pi_{Q(S(B(p)))}(q-h\nabla_q\Phi(p,q)).\quad}
\end{equation}
Every orbit from a real feasible initial state has a single limit. The limit is either a Nash equilibrium or a point $(b,q_\infty)$ with $q_\infty\in\argmin_{Q(S(b))}\phi_b$. In particular, if the fiber over $b$ contains a Nash equilibrium, every orbit converges to a Nash equilibrium. A uniform compiler for $B$ with the synthesis and evaluation guarantees of Definition~\ref{def:models}(iv) on $P$ yields the same guarantees for \eqref{weighted:eq:transfer} on $X$.
\end{theorem}
\begin{proof}
The two endpoints of the update are feasible in the fibers at $p$ and $B(p)$. Since $S$ is affine, their convex combination is feasible at $p^+$. Let $w_n=\Phi(p_n,q_n)/2$ and $D_n=\|p_n-b\|$. Both displacements are bounded by a fixed diameter times $w_n$. If $\sum_nw_n<\infty$, the orbit has finite total length. Continuity and $w_n\to0$ make its limit Nash.

Otherwise, by \eqref{weighted:eq:contract},
\begin{equation}\label{weighted:eq:budget}
 D_{n+1}\le D_n-(1-\vartheta)w_nD_n,\qquad
 \sum_nw_nD_n\le\frac{D_0}{1-\vartheta},\qquad D_n\to0.
\end{equation}
The last conclusion follows from monotonicity of $D_n$ and divergence of $\sum_n w_n$.

Write $R_*=R_b$. For projections on the mass simplexes, the threshold formula gives $\|\Pi_{Q(s)}u-\Pi_{Q(t)}u\|\le |s-t|$. Indeed all projected components are nondecreasing in $s$, and their total increment is at most the mass increment. The payoff formulas and their partial derivatives are Lipschitz on the bounded coordinate boxes relevant here. Hence, for a finite constant $C_1$,
\[
 \left\|\Pi_{Q(S(B(p_n)))}(q_n-h\nabla_q\Phi(p_n,q_n))-R_*(q_n)\right\|\le C_1 D_n.
\]
This uses \eqref{weighted:eq:contract} to bound the mass change. The ambient definition of $R_*$ permits this comparison for every $q_n$.

For every $z\in\argmin_{Q(S(b))}\phi_b$, apply \eqref{weighted:eq:fejer}, convexity of squared distance, and the last perturbation estimate on a bounded domain. With a finite constant $C_2$ one obtains
\begin{align*}
 \|q_{n+1}-z\|^2\le{}&\|q_n-z\|^2-w_n(1-hL_q)\|R_*(q_n)-q_n\|^2\\
 &-2hw_n(\phi_b(R_*(q_n))-\phi_b(z))+C_2w_nD_n.
\end{align*}
By \eqref{weighted:eq:budget}, the positive errors are summable. This quasi-Fej\'er estimate implies that the distance to every such $z$ has a limit and both nonnegative weighted residual series are finite. Since $\sum w_n=\infty$, some subsequence has $\|R_*(q_n)-q_n\|\to0$. Compactness supplies a cluster point $q_\infty$, and continuity of $R_*$ gives $R_*(q_\infty)=q_\infty$. It is therefore a minimizer. Using this same point as comparator forces the full sequence to converge to it.

For the computational assertion, each payoff, derivative and projection in the coupled update is a polynomial-size circuit with formal degree in the strategy probabilities polynomial in $|G|$ and rational constants of bit length polynomial in $|G|$. The compiler uses the supplied evaluators for $B$. Subsequent exact rational arithmetic has polynomial cost. The remaining bounded-domain operations have a Lipschitz bound with polynomial logarithm, so polynomial guard precision suffices for real evaluation. Both evaluators return the updated native profile.\qedhere
\end{proof}
\begin{corollary}[Minimization on a prescribed fiber]\label{weighted:cor:specified}
For any base point $b$ given in standard binary rational encoding, take $B(p)=b$ in \eqref{weighted:eq:transfer}. Every orbit converges either to a Nash equilibrium or to a global minimizer of the residual on the fiber over $b$. For every $\delta>\min_q\Phi(b,q)$, every orbit eventually has $\Phi(p_n,q_n)<\delta$ because the limiting residual is either zero or $\min_q\Phi(b,q)$. If $\min_q\Phi(b,q)=0$, the coupled update converges to a Nash equilibrium from every initial state. The input length includes the binary encoding length of $b$.
\end{corollary}

Figure~\ref{fig:moving-fiber-recovery} illustrates the constant base map
in Corollary~\ref{weighted:cor:specified}. The grouped mass converges
to the same value for all the displayed starts, while the initial split
can select different Nash points in the limiting fiber.

\input{figures/recovery}

\subsection{Power weights for a power-law decrease in base distance}
Now take $Q=\Delta(A_i)$ to be the entire strategy simplex of the designated player and $P$ the product of the other players' simplexes. Write $\mathcal K(b)=\{q\in Q:\Phi(b,q)=0\}$ for the set of Nash completions of $b$. Define $R_p(q)=\Pi_Q(q-h\nabla_q\Phi(p,q))$ with $h=1/(16d)$ as before.
\begin{theorem}[Nash convergence with a power-law decrease in base distance]\label{weighted:thm:power}
Suppose a continuous base map $B:P\to P$ has a fixed point $b$ with $\mathcal K(b)\ne\varnothing$ and satisfies, for constants $c>0$, $r\ge1$,
\begin{equation}\label{weighted:eq:power}
 \|B(p)-b\|\le\|p-b\|-c\|p-b\|^r\qquad(p\in P).
\end{equation}
Choose an integer $k\ge1$ with $2k\ge r$. Write $w=\Phi/2$, $v=\Phi^k/2$. Then the native update
\begin{equation}\label{weighted:eq:power-update}
 \boxed{\quad p^+=(1-w)p+wB(p),\qquad q^+=(1-v)q+vR_p(q)\quad}
\end{equation}
converges to a single Nash point from every real initial state. It also satisfies $\sum_{n\ge0}\Phi(p_n,q_n)^{k+1}<\infty$ on each orbit. If the compiler for $B$ has the synthesis and evaluation guarantees of Definition~\ref{def:models}(iv) on $P$ and $k$ is a uniformly chosen positive integer whose value is polynomially bounded in the input length, the update has the same two polynomial one-step costs and polynomial circuit size.
\end{theorem}
\begin{proof}
The finite-$\sum w_n$ case follows as before because $0\le v_n\le w_n$. It also implies summability of $\Phi_n^{k+1}$ since $\Phi_n\le1$. For an infinite sum, put $D_n=\|p_n-b\|$. Convexity of the norm and \eqref{weighted:eq:power} give
\begin{equation}\label{weighted:eq:budget-power}
 D_{n+1}\le D_n-cw_nD_n^r,\qquad D_n\to0,\qquad \sum_nw_nD_n^r\le D_0/c.
\end{equation}
Fix an arbitrary $z\in\mathcal K(b)$. By Lipschitz continuity of the gains and $g_{ia}(b,z)\le0$, there exists $C\ge1$, uniform in $z$, such that $\Phi(p,z)\le C\|p-b\|^2$. The quadratic order follows by squaring the positive gain increments from the feasible point $(b,z)$.

Apply the descent lemma to the nonnegative squared-hinge extension $\phi_p$ on $\R^{|A_i|}$ at $q-\nabla\phi_p(q)/L_q$. This gives $\|\nabla\phi_p(q)\|^2\le2L_q\phi_p(q)$. By nonexpansiveness of projection against $z\in Q$ and convexity of $\phi_p$,
\begin{align*}
 \|R_p(q)-z\|^2
 &\le\|q-z\|^2-2h(\phi_p(q)-\phi_p(z))+2h^2L_q\phi_p(q)\\
 &\le\|q-z\|^2-h\Phi(p,q)+2hC\|p-b\|^2.
\end{align*}
Thus with $E_n(z)=\|q_n-z\|^2$,
\begin{equation}\label{weighted:eq:goodbad}
 E_{n+1}(z)\le E_n(z)-h v_n\Phi_n+2hC v_nD_n^2.
\end{equation}
Call an index good if $\Phi_n\ge4CD_n^2$. Its increment in \eqref{weighted:eq:goodbad} is at most $-(h/2)v_n\Phi_n$. On the remaining indices, the possible positive increment is at most
\[
 2hC v_nD_n^2=2hCw_n\Phi_n^{k-1}D_n^2
 \le 2hC(4C)^{k-1}w_nD_n^{2k}.
\]
The right side is summable by \eqref{weighted:eq:budget-power}, since $2k\ge r$ and $D_n$ is bounded. On the same remaining indices $v_n\Phi_n=w_n\Phi_n^k\le(4C)^kw_nD_n^{2k}$, also summable. Telescoping \eqref{weighted:eq:goodbad} proves summability of $v_n\Phi_n=\Phi_n^{k+1}/2$ over the good indices as well. Therefore $\Phi_n\to0$, and $E_n(z)$ has a limit for every $z\in\mathcal K(b)$.

A cluster point $q_\infty$ exists by compactness. Because $p_n\to b$ and $\Phi_n\to0$, it lies in $\mathcal K(b)$. The existence of the distance limit with $z=q_\infty$ gives $q_n\to q_\infty$. This proves single-point convergence, including degenerate or positive-dimensional completion fibers.

All feasibility and circuit assertions follow as for \eqref{weighted:eq:transfer}. Computing the power uses at most $O(k)$ multiplications and degree $O(k)$ relative to the residual. The polynomial bound on $k$ therefore bounds the bit length of its value at rational queries by a polynomial in the input and query lengths.
\end{proof}
\paragraph{A base map with a cubic decrease in distance.}
The distance estimate \eqref{weighted:eq:power} allows sublinear convergence. For instance on $[0,1]$, the rational polynomial $B(p)=p-p^3/2$ has fixed point $b=0$ and $r=3$. Its unrelaxed orbit from $p_0\in(0,1]$ satisfies $p_n=\Theta(n^{-1/2})$ for $n\ge1$, since the recurrence $p_{n+1}=p_n(1-p_n^2/2)$ bounds the increments of $p_n^{-2}$ above and below by positive constants. Hence $\sum_n p_n=\infty$. Theorem~\ref{weighted:thm:power} applies with $k=2$ when the fiber over $0$ contains a Nash equilibrium.

%% file: figures/recovery.tex
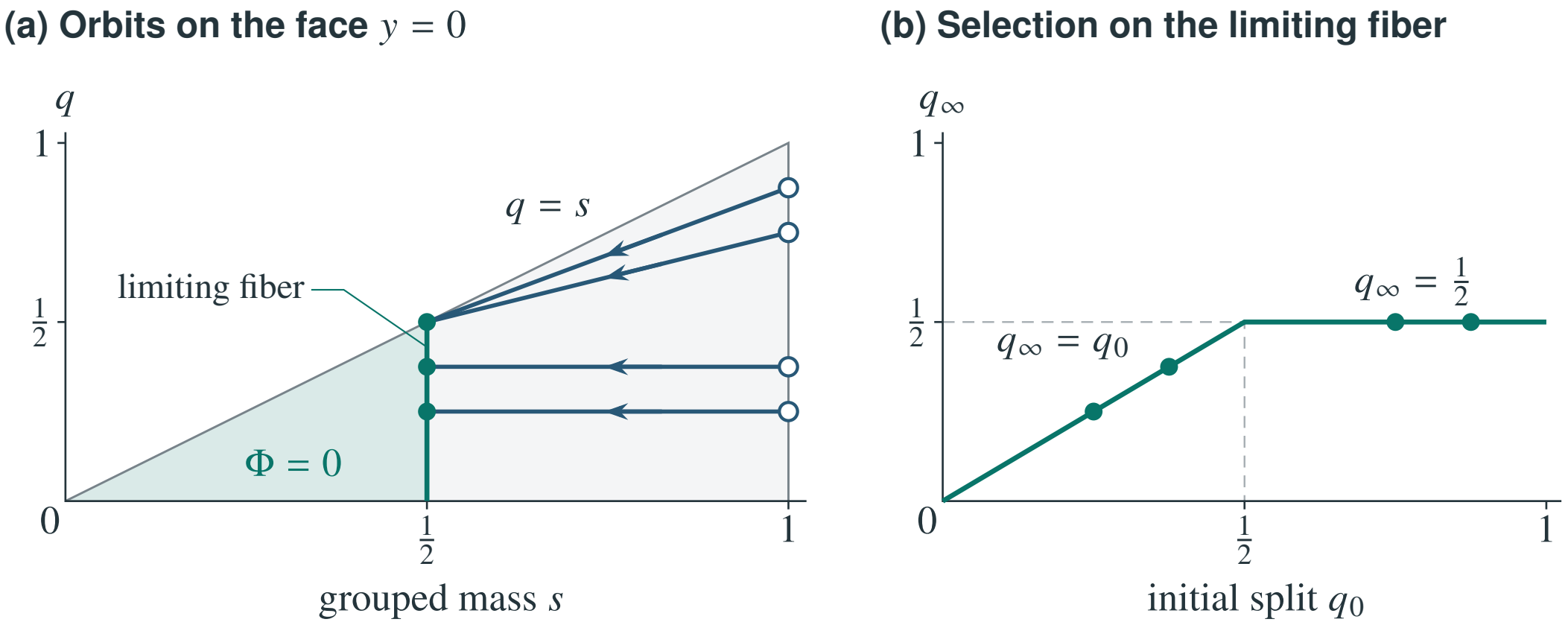
\begin{figure}[H]
\centering
\begin{tikzpicture}[
    font=\small,
    every node/.style={text=pSevenInk,inner sep=1.2pt},
    heading/.style={font=\small\sffamily\bfseries,anchor=west,inner sep=0pt},
    axis/.style={draw=pSevenInk,line width=.5pt},
    ordinate/.style={anchor=base,inner sep=0pt,yshift=6pt},
    guide/.style={draw=pSevenGray!65,line width=.45pt,densely dashed},
    orbit/.style={draw=pSevenBlue,line width=1.05pt},
    direction/.style={orbit,-{Stealth[length=2.1mm,width=1.45mm]}},
    limit set/.style={draw=pSevenTeal,line width=1.25pt},
    start/.style={circle,draw=pSevenBlue,fill=white,line width=.8pt,
        inner sep=0pt,minimum size=4.6pt},
    limit point/.style={circle,draw=pSevenTeal,fill=pSevenTeal,
        inner sep=0pt,minimum size=4.1pt}
]
\node[heading] at (0,4.72) {(a) Orbits on the face $y=0$};
\node[heading] at (7.78,4.72) {(b) Selection on the limiting fiber};

\begin{scope}[shift={(0.55,0.52)},x=6.42cm,y=3.18cm]
    \fill[pSevenGray!8] (0,0) -- (1,0) -- (1,1) -- cycle;
    \fill[pSevenTeal!15] (0,0) -- (.5,0) -- (.5,.5) -- cycle;
    \draw[draw=pSevenGray,line width=.55pt] (0,0) -- (1,1) -- (1,0);
    \coordinate (left-axis-tip) at (0,1.03);
    \draw[axis] (left-axis-tip) -- (0,0) -- (1.025,0);
    \draw[limit set] (.5,0) -- (.5,.5);
    \draw[pSevenTeal,line width=.4pt] (.5,.43) -- (.385,.59) -- (.34,.59)
        node[anchor=east,font=\footnotesize,inner sep=1.5pt] {limiting fiber};
    \node[text=pSevenTeal] at (.315,.107) {$\Phi=0$};
    \node[above left,yshift=2pt] at (.735,.735) {$q=s$};

    \foreach \initial/\terminal in {.25/.25,.375/.375,.75/.5,.875/.5}{
        \coordinate (a) at (1,\initial);
        \coordinate (z) at (.5,\terminal);
        \draw[orbit] (a) -- (z);
        \draw[direction] ($(a)!.35!(z)$) -- ($(a)!.51!(z)$);
        \node[start] at (a) {};
    }
    \foreach \terminal in {.25,.375,.5}{\node[limit point] at (.5,\terminal) {};}
    \node[below left] at (0,0) {$0$};
    \foreach \v/\name in {.5/{\tfrac12},1/{1}}{
        \draw[axis] (\v,0) -- ++(0,-.023) node[below] {$\name$};
        \draw[axis] (0,\v) -- ++(-.011,0) node[left] {$\name$};
    }
    \node[below] at (.52,-.215) {grouped mass $s$};
    \node[ordinate] at (left-axis-tip) {$q$};
\end{scope}

\begin{scope}[shift={(8.34,0.52)},x=5.36cm,y=3.18cm]
    \draw[guide] (0,.5) -- (.5,.5) -- (.5,0);
    \coordinate (right-axis-tip) at (0,1.03);
    \draw[axis] (right-axis-tip) -- (0,0) -- (1.025,0);
    \draw[limit set] (0,0) -- (.5,.5) -- (1,.5);
    \foreach \initial/\terminal in {.25/.25,.375/.375,.75/.5,.875/.5}{
        \node[limit point] at (\initial,\terminal) {};
    }
    \node[above left] at (.32,.38) {$q_\infty=q_0$};
    \node[above] at (.78,.53) {$q_\infty=\tfrac12$};
    \node[below left] at (0,0) {$0$};
    \foreach \v/\name in {.5/{\tfrac12},1/{1}}{
        \draw[axis] (\v,0) -- ++(0,-.023) node[below] {$\name$};
        \draw[axis] (0,\v) -- ++(-.014,0) node[left] {$\name$};
    }
    \node[below] at (.52,-.215) {initial split $q_0$};
    \node[ordinate] at (right-axis-tip) {$q_\infty$};
\end{scope}

\padfigurebounds[6pt]
\end{tikzpicture}
\caption{Fiber recovery with varying mass under Theorem~\ref{weighted:thm:common}.
Player~1 has probabilities $(q,s-q,1-s)$ and zero payoffs. Player~2's two
actions earn $s$ and $1/2$, with $y$ the probability of the first.
The base map is $B(s,y)=(1/2,0)$.
In (a), on the face $y=0$ with $s>1/2$, the weight is
$w=(s-1/2)^2/10$ and the projected fiber coordinate is $\min(q,1/2)$.
Each orbit from an open circle stays on its segment and converges
to the filled endpoint. In (b), the limit for $s_0=1$, $y_0=0$ is
$q_\infty=\min(q_0,1/2)$. Above $q_0=1/2$ the ratio
$(q_n-1/2)/(s_n-1/2)$ is constant. Below it the split stays fixed.}
\label{fig:moving-fiber-recovery}
\end{figure}

%% file: sections/masked_recovery.tex
\section{Native fiber recovery with masked high powers}
\label{sec:masked-recovery}

Theorem~\ref{weighted:thm:power} couples a base map to a fiber update under a power-law decrease in distance to a fixed point. Direct evaluation of the power requires a polynomial bound on the exponent itself.
A mask permits a binary exponent of polynomial bit length. An effective
semialgebraic inequality bounds the required exponent from the graph of
the base map. The resulting construction requires only strict decrease of the distance to the fixed point.

\subsection{A high power whose exact rational cost is polynomial}

Let $K,H$ be binary integers with $1\le K\le H$ and $H\ge1$, and set
$\epsilon=2^{-H}$.  For $0\le t\le1$, put
\begin{equation}
 A_\epsilon(t)=\min\{t,2[t-\epsilon]_+\},\qquad
 \chi_{K,H}(t)=A_\epsilon(t)
                    +(t-A_\epsilon(t))^K.
 \label{eq:masked-high-power}
\end{equation}

\begin{lemma}[Polynomial-time evaluation of a masked power]
\label{lem:masked-high-power}
The function in \eqref{eq:masked-high-power} has a circuit over the basis of Definition~\ref{def:models}(iv)
of size $O(\log H+\log K)$, with rational constants of bounded bit length.  It satisfies
\[
 0\le\chi_{K,H}(t)\le t,\qquad
 \chi_{K,H}(t)>0\quad(t>0),
\]
\[
 \chi_{K,H}(t)=t^K\quad(0\le t\le\epsilon),\qquad
 \chi_{K,H}(t)=t\quad(2\epsilon\le t\le1).
\]
It is nondecreasing and $2$-Lipschitz, uniformly in $K,H$, and
$|\chi_{K,H}(t)-t|\le\epsilon$.  Its exact rational value can be
computed in time polynomial in $\log H+\log K+b$, where $b$ is the
length of the query in standard binary rational encoding.  It has polynomial real
requested-precision evaluation cost in $\log H+\log K+p$.
\end{lemma}

\begin{proof}
Repeated squaring constructs $(1/2)^H$ and the $K$th power with the
stated gate count.  Let $a=A_\epsilon(t)$ and $u=t-a$.
Then $0\le u\le\min(t,\epsilon)$ and $0\le a\le t$. Hence
$0\le u^K\le u$, proving the range, positivity and approximation
statements.  The two exact pieces follow immediately.  If $K=1$ the
function is the identity.  If $K\ge2$, on the three open pieces its
derivatives are, respectively,
\[
 Kt^{K-1},\qquad 2-K(2\epsilon-t)^{K-1},\qquad1.
\]
Since $\epsilon\le1/2$ and $K2^{1-K}\le1$, these derivatives lie in
$[0,2]$.  Continuity proves the global Lipschitz bound.

For exact evaluation as in Definition~\ref{def:models}, write a positive
input $t=a_0/b_0$ in lowest terms and let $\ell$
be the binary length of $b_0$.  If $H\ge\ell+2$, then
$t>2\epsilon$. The exact evaluator can therefore return $t$
directly, skipping both the cutoff and the high-power gates.  Otherwise $H\le\ell+1$ and $K\le H$.
Expanding $\epsilon$, computing $A_\epsilon(t)$, and reducing
$u=t-A_\epsilon(t)$ use $O(b)$ bits.  The numerator and denominator
of $u^K$ have $O(bK)=O(b^2)$ bits. Repeated squaring uses polynomially many bit operations on these integers.  The zero query returns
zero directly.

For real precision $2^{-p}$, if $H\ge p+3$, use an approximation to
$t$, since the difference is at most $\epsilon$.  Otherwise $H$ and
$K$ are $O(p)$, so the cutoff and power can be evaluated to the
requested precision with polynomial work.  The uniform Lipschitz
bound controls input error.  Clipping approximate queries to $[0,1]$
preserves this estimate.
\end{proof}

\subsection{A power-law distance bound from the circuit graph}

Basu and Mohammad-Nezhad~\cite[Theorem~2.2]{basu-mohammad2024} prove that if $C\subset\mathbb R^n$ is
compact semialgebraic and $f,g:C\to\mathbb R$ are continuous
semialgebraic functions, all described by quantifier-free formulas
using polynomials of degree at most $d\ge2$, and
$f^{-1}(0)\subset g^{-1}(0)$, then
\[
 |g|^N\le C_0|f|\quad\hbox{on }C,
 \qquad N\le(8d)^{2(n+7)}
\]
for some finite $C_0$. The compiler uses the bound on $N$, which is
uniform over real coefficients of all heights. The constant $C_0$
enters only the proof of the distance bound.

\begin{lemma}[A power-law bound for strict decrease toward a fixed point]
\label{lem:centered-exponent}
Let $P$ be a compact rational polytope and $B:P\to P$ a map represented by a circuit over the basis of Definition~\ref{def:models}(iv).  Suppose there is a point $b\in P$ such that
\begin{equation}
 B(b)=b,\qquad
 \|B(p)-b\|<\|p-b\|\quad(p\ne b).
 \label{eq:strict-centered}
\end{equation}
Let $n$ be the number of input-coordinate and gate-value variables
in the graph of the given circuit.  Put
\[
 K=2^{8(n+7)}.
\]
There exist $c>0$ and an integer $N\le K$ such that
\begin{equation}
 \|B(p)-b\|\le\|p-b\|-c\|p-b\|^{2N}
 \quad(p\in P).
 \label{eq:automatic-power}
\end{equation}
The circuit description alone determines $K$, whose binary length is
$O(n)$.
\end{lemma}

\begin{proof}
If $P$ is a singleton the statement is immediate.  Otherwise introduce
one proof variable for every gate value.  The graph $\Gamma_B$ of
the whole circuit over $P$ is compact because each gate is continuous
on the compact input set.  Multiplication gates give degree-two
equalities.  Affine gates give linear equalities, and a minimum or
maximum gate is given by the corresponding linear inequalities and
a disjunction of the two equalities.  Thus $\Gamma_B$ has a
quantifier-free description of degree at most two in $n$ variables.

On this graph define the degree-two polynomials
\[
 f=\|p-b\|^2-\|B(p)-b\|^2,\qquad g=\|p-b\|^2.
\]
Condition \eqref{eq:strict-centered} says $f\ge0$ and
$f^{-1}(0)=g^{-1}(0)$.  Their graphs also have degree-two
descriptions.  The cited theorem gives $g^N\le C_0 f$ for an
integer $N\le16^{2(n+7)}=K$.  Take
$D_{\max}=\max\{1,\operatorname{diam}(P)\}$.  For $p\ne b$,
\[
 \|p-b\|-\|B(p)-b\|
 =\frac{f}{\|p-b\|+\|B(p)-b\|}
 \ge\frac{\|p-b\|^{2N}}{2C_0D_{\max}}.
\]
This proves \eqref{eq:automatic-power}. The coordinates of $b$ are real coefficients in $f$ and $g$, so the exponent bound is uniform in $b$.
\end{proof}

\subsection{Native recovery under strict decrease toward a fixed point}

Normalize the game's payoffs to $[0,1]$.  Let $d$ be the total number
of actions and split the native strategy as $(p,q)\in P\times Q$,
where $P$ is the base and $Q$ is the designated player's strategy simplex.  Put
\[
 \Phi(p,q)=\frac1d\sum_{i,a}[g_{ia}(p,q)]_+^2,
 \qquad \mathcal K(p)=\{q\in Q:\Phi(p,q)=0\}.
\]
Then $0\le\Phi\le1$.  For fixed $p$, the gain functions are affine
in $q$ and $\phi_p=\Phi(p,\cdot)$ extends to a nonnegative convex
smooth function on the Euclidean space containing $Q$.  A uniform
gradient Lipschitz bound $L_q=8d$ is sufficient.  Set $h=1/(16d)$
and
\[
 R_p(q)=\Pi_Q(q-h\nabla_q\Phi(p,q)).
\]

\begin{theorem}[Native Nash convergence under strict decrease toward a fixed point]
\label{thm:masked-centered-recovery}
Let $B:P\to P$ be a base map represented by a circuit over the basis of Definition~\ref{def:models}(iv). Suppose that $B$ satisfies \eqref{eq:strict-centered} for some $b$ with $\mathcal K(b)\ne\varnothing$ in the given game $G$. Choose $K$ as in
Lemma~\ref{lem:centered-exponent}, set $H=K$, and define
\begin{equation}
 w=\frac{\Phi(p,q)}2,\qquad
 v=\frac{\chi_{K,K}(\Phi(p,q))}2,
 \qquad
 \begin{cases}
 p^+=(1-w)p+wB(p),\\
 q^+=(1-v)q+vR_p(q).
 \end{cases}
 \label{eq:masked-native-wrapper}
\end{equation}
From every real initial strategy, the orbit converges to a Nash equilibrium. The construction compiles in polynomial time from the descriptions
of $G$ and $B$ alone.  If the supplied map $B$ comes with polynomial exact rational and
requested-precision real evaluators from a given uniform algorithm family,
with costs polynomial in $|G|+|B|$ and the current query length or
requested precision, the same two guarantees hold
for the coupled update \eqref{eq:masked-native-wrapper}.  All persistent
state is the original strategy profile.
\end{theorem}

\begin{proof}
Both blocks are feasible convex combinations and $0\le v\le w\le1/2$.
Write $D_j=\|p_j-b\|$, $\Phi_j=\Phi(p_j,q_j)$.  If
$\sum_jw_j<\infty$, each block has finite total variation because
its displacement is bounded by its weight times a fixed diameter.
The full strategy therefore has a single limit, and
$\Phi_j=2w_j\to0$ makes it Nash.

Suppose $\sum_jw_j=\infty$.  Lemma~\ref{lem:centered-exponent}
and convexity of the norm give
\begin{equation}
 D_{j+1}\le D_j-cw_jD_j^{2N},\qquad
 D_j\to0,\qquad
 \sum_jw_jD_j^{2N}\le D_0/c.
 \label{eq:masked-distance-budget}
\end{equation}
The limit assertion follows since a positive limiting $D_j$ would
contradict divergence of $\sum w_j$.  Because $K\ge N$ and $D_j$
is bounded, \eqref{eq:masked-distance-budget} also gives
$\sum_jw_jD_j^{2K}<\infty$.

Fix any $z\in \mathcal K(b)$.  Uniform Lipschitz bounds on the gains give
$\Phi(p,z)\le C\|p-b\|^2$ for a finite $C\ge1$. The gains at
$(b,z)$ are nonpositive and their positive parts at $(p,z)$ are
$O(\|p-b\|)$.  Nonnegative convex $L_q$-smoothness on the Euclidean space containing $Q$ implies
$\|\nabla\phi_p(q)\|^2\le2L_q\phi_p(q)$, by applying the
descent lemma to $q-\nabla\phi_p(q)/L_q$.  Consequently projection
nonexpansiveness and convexity yield
\[
 \|R_p(q)-z\|^2
 \le\|q-z\|^2-h\Phi(p,q)+2hC\|p-b\|^2.
\]
Convexity of squared distance after relaxation gives
\begin{equation}
 \|q_{j+1}-z\|^2
 \le\|q_j-z\|^2-hv_j\Phi_j+2hCv_jD_j^2.
 \label{eq:masked-fejer}
\end{equation}

Call an index good if $\Phi_j\ge4CD_j^2$.  Its increment in
\eqref{eq:masked-fejer} is at most $-(h/2)v_j\Phi_j$.
At each remaining index $\Phi_j<4CD_j^2$.  Since $D_j\to0$,
all but finitely many of these indices satisfy
$\Phi_j\le\epsilon=2^{-K}$.  On those indices the mask is
exactly its high-power branch, $v_j=\Phi_j^K/2$, and
\[
 v_jD_j^2=w_j\Phi_j^{K-1}D_j^2
 \le(4C)^{K-1}w_jD_j^{2K},\qquad
 v_j\Phi_j\le(4C)^Kw_jD_j^{2K}.
\]
Both series are finite by \eqref{eq:masked-distance-budget}. Adding
the finitely many initial terms preserves summability.  Telescoping \eqref{eq:masked-fejer} therefore proves
$\sum_jv_j\Phi_j<\infty$ and existence of the distance limit
$\|q_j-z\|$ for every $z\in \mathcal K(b)$.

The continuous function $t\chi_{K,K}(t)$ is strictly positive for
$t>0$, so $v_j\Phi_j\to0$ implies $\Phi_j\to0$.  Compactness
gives a cluster point $q_*$ of the fiber coordinates.  Since $p_j\to b$, continuity
gives $q_*\in \mathcal K(b)$.  The distance limit for this particular $q_*$
has a subsequence tending to zero, forcing $q_j\to q_*$.  This
proves the required single Nash limit, including nonisolated and
degenerate completion fibers.

Each high-exponent subcircuit uses $O(n)$ squarings. The coupled update evaluates $B$ with its supplied evaluators.  The payoff and gradient circuits have formal degree in the strategy probabilities polynomial in $|G|$. Simplex projection is piecewise affine, and all three circuits use rational constants of bit length polynomial in $|G|$.
Lemma~\ref{lem:masked-high-power} evaluates the only high-power
part with polynomial exact output size and precision cost.  A fixed
number of the remaining bounded-domain affine and product operations
preserves both bounds.
\end{proof}

\paragraph{Base maps from cyclic compositions.}
A finite composition through auxiliary spaces may give a return map $B$ on the base. The coupled update uses its exact rational and requested-precision evaluators. When the return is constructed from a payoff table,
Lemma~\ref{lem:centered-exponent} determines a sufficient exponent
from its circuit. Applying this construction requires the strict distance decrease in \eqref{eq:strict-centered} and a Nash completion at
the fixed point $b$.

\subsection{A common fixed point of block coordinate updates}

\begin{proposition}[A spurious fixed point of playerwise residual minimization]
\label{prop:cyclic-fiber-false-fixed}
There is a rational two-player game for which every finite composition
of playerwise squared-regret minimization steps, or projected-gradient
steps, fixes a non-Nash profile.  The same is true after arbitrary
nonnegative relaxations and convex mixtures of these steps.
\end{proposition}

\begin{proof}
Each player has actions $0,1$.  Both players receive payoff $1$ at
$(1,1)$ and $0$ at all other pure profiles.  Let $x,y$ be the
probabilities of action $1$.  The unnormalized squared-regret residual is
\[
 V(x,y)=(1-x)^2y^2+(1-y)^2x^2.
\]
Its zero set is exactly the two Nash profiles $(0,0),(1,1)$.
At $c=(1/2,1/2)$ one has $V(c)=1/8>0$.  Fixing either coordinate
to $1/2$, the residual as a function of the other coordinate is
$\frac14((1-t)^2+t^2)$, whose unique minimizer is $t=1/2$.
Thus each exact fiber minimizer and each projected-gradient step
fixes $c$ individually.  Relaxation, convex mixing, and finite
composition preserve a common fixed point. Positive rescaling of $V$
preserves both its minimizers and its stationary points.
\end{proof}

%% file: sections/cyclic_descent.tex
\section{Factor maps and cyclic compositions}
\label{sec:cyclic-geometry}

A continuous surjection from a compact metric space defines a factor system on its metric target when the observed successor is constant on each observation fiber. Cyclic compositions give a second way to transfer convergence. First homology obstructs a factorization of the circular update through the native strategy space.

\subsection{Semiconjugacy under a continuous observation}
The following quotient-map criterion also gives the autonomous case
of the controlled-congruence condition in~\cite[Theorem~6.1]{pse}.

\begin{proposition}[Criterion for a continuous factor map]\label{prop:exact-descent}
Let $Y$ and $X$ be compact metric spaces, $O:Y\to X$ a continuous
surjection, and $H:Y\to Y$ continuous. There is a unique continuous map
$T:X\to X$ satisfying $OH=TO$ if and only if
\[
 O(y)=O(z)\quad\Longrightarrow\quad OH(y)=OH(z).
\]
When this condition holds, $O$ is a semiconjugacy from $(Y,H)$ onto $(X,T)$. If all observed sequences $OH^n(y)$ converge to points of a closed set
$E\subseteq X$, then $T$ is point-convergent to $E$ from every $x\in X$.
If a section $K:X\to Y$ with $OK=I_X$ is given, then $T=OHK$.
This formula preserves the local computational guarantees whenever the
three-function composition has the required output-length and precision
bounds.
\end{proposition}
\begin{proof}
The commuting identity implies constancy on each fiber. Conversely define
$T(x)=OH(y)$ for any $y$ with $O(y)=x$. The condition makes this
well-defined, and surjectivity gives uniqueness. A continuous surjection from a compact space to a Hausdorff
space is a quotient map. Continuity of $OH$ therefore implies continuity
of $T$. Induction gives $T^nO=OH^n$. Surjectivity supplies a lift for
every initial $x$, proving convergence. The section formula follows from
$OK=I_X$.
\end{proof}

\subsection{Convergence under cyclic composition}
\begin{lemma}[Point convergence for cyclic compositions]
\label{lem:cyclic-return}
Let $A:X\to Y$ and $B:Y\to X$ be continuous, and put $T=BA$,
$H=AB$. For every $n\ge1$,
\[
             T^n=B H^{n-1}A,\qquad H^n=A T^{n-1}B.
\]
For a prescribed target set $E\subseteq X$, all native iterates converge
to a point of $E$ if and only if, for every $x\in X$, the observed
sequence $B H^n A(x)$ converges to a point of $E$. It is sufficient to
prove convergence of $H^nA(x)$ to some $y_*$ with $B(y_*)\in E$.

More generally, if a supplied auxiliary map $K:Y\to Y$ satisfies
$K^m=AB$ for an integer $m\ge1$, then
$T^n=B K^{m(n-1)}A$. The same observation criterion applies to the
sampled auxiliary trajectory. If $K^m=AB$ holds only on a set $C$,
it suffices that $A(X)\subseteq C$ and $K^m(C)\subseteq C$.
\end{lemma}
\begin{proof}
The identities follow by associativity and induction. The observed
sequence is exactly $T^{n+1}(x)$, so the convergence criterion is an
equivalence. In the restricted case, invariance keeps each sampled
iterate in $C$.
\end{proof}

For a finite cycle $X_0\xrightarrow{A_0}X_1\to\cdots\to
X_k\xrightarrow{A_k}X_0$, cut at any one space $X_j$. Let $A$
be the composition from $X_0$ to $X_j$ and $B$ the remaining
composition. The return maps are precisely $BA$ and $AB$, so the
lemma applies at every cut of the cycle.

For a fixed number of factors with the required evaluation guarantees,
composition preserves polynomial exact rational and requested-precision
cost. A polynomially growing number of factors needs a separate
bit-length analysis. For example, $x\mapsto x^2$ has a constant-size
circuit. At $x=1/2$ its $m$-fold iterate equals $2^{-2^m}$, whose
reduced denominator requires $2^m+1$ binary digits.

\subsection{A homological obstruction for the circular update}

Let $X$ be the original strategy polytope and $S$ the fixed polygonal
circle. The update in Section~\ref{sec:auxiliary-circle} has the form
\[
 K(x,s)=\bigl(U(x,s),\operatorname{Rot}(s,\Delta(x,s))\bigr),
 \qquad U(x,s)\in X,
\]
where $U$ and the real-valued phase increment $\Delta$ are continuous.
On the bridge the increment is signed. In edge coordinates it is
\[
 \Delta_{\rm bridge}=(1-w(s))\rho_{\rm br}+w(s)(D_s-s).
\]
Here $\rho_{\rm br}=4\rho$ in unit-edge coordinates. Multiplication by the fixed edge-to-arclength scale gives a continuous
real lift of that phase update. At each bridge endpoint $w=0$, so it
agrees with the phase increment outside the bridge. This gives a continuous
real increment across both endpoints, including traversals with
backward stack-copy steps.

\begin{theorem}[Obstruction to factorization of the circular update]
\label{thm:circle-homology}
For every positive integer $m$, there do not exist continuous maps
$A:X\to X\times S$ and $B:X\times S\to X$ with
$K^m=AB$ on all of $X\times S$. The same conclusion holds for a
finite cyclic factorization of $K^m$ that passes through any
contractible space, including $X$.
\end{theorem}
\begin{proof}
The explicit homotopy
\[
 (x,s,t)\longmapsto
 \bigl((1-t)x+tU(x,s),\operatorname{Rot}(s,t\Delta(x,s))\bigr)
\]
is a selfmap of $X\times S$ for each $t\in[0,1]$, and joins the
identity to $K$. Hence $K^m$ induces the identity on
$H_1(X\times S;\mathbb Z)\cong\mathbb Z$.
Every map $AB$ through the contractible space $X$ is null-homotopic.
For fixed $x_*\in X$, the homotopy
$y\mapsto A((1-t)B(y)+tx_*)$ joins it to the constant $A(x_*)$.
It consequently induces the zero map on first homology, a contradiction.
For a longer cycle, combine all factors before and after its
contractible cut to obtain the same argument.
\end{proof}

For a factorization of this $K^m$ on a reachable subset, the same
homotopy gives a necessary condition on the inclusion of that subset.

\begin{corollary}[Null-homotopic inclusion of a factored subset]
\label{cor:reachable-null}
If $C\subseteq X\times S$ and $K^m|_C=A\circ B|_C$ with the same
types of globally continuous $A,B$, the inclusion
$\iota:C\hookrightarrow X\times S$ is null-homotopic. In particular,
no loop in $C$ can have a nonzero winding number in the circle factor.
\end{corollary}
\begin{proof}
The restricted factorization is null-homotopic by the contraction of
$X$. Since $K^m\simeq I$, its restriction $K^m\iota$ is homotopic
to $\iota$. Compose the two homotopies.
\end{proof}

A fixed-phase slice $X\times\{s_0\}$ has null-homotopic inclusion.
Section~\ref{sec:restricted-reachable} examines the trajectories from
such a slice. For a proposed invariant set $C$, the condition concerns
its inclusion in $X\times S$ and allows $C$ itself to have nontrivial
topology.

\subsection{Restricted reachable sets}
\label{sec:restricted-reachable}

For a fixed game let $K$ be the constructed update and
$\pi_X:X\times S\to X$ the strategy projection. A sufficient
factorization problem is to find $m\ge1$, a subset $C\subseteq X\times S$
and continuous maps $A:X\to X\times S$, $B:X\times S\to X$ such that
\[
 A(X)\subseteq C,\qquad K^m(C)\subseteq C,\qquad
 K^m|_C=AB|_C.
\]
Require also $B(y)\in\NE(G)$ whenever $y$ is a limit of
$K^{mn}A(x)$, and require $BA$ to admit uniform compact synthesis and
both evaluators on $X$. Lemma~\ref{lem:cyclic-return} would then give
native point convergence. A slice immediately before a full reset
suggests a choice of initial phase. Corollary~\ref{cor:reachable-null}
places a necessary restriction on any invariant set $C$ containing
its encoded starts. Whether such data can be constructed uniformly
for arbitrary finite rational games remains open.

For the homotopy and induced-homology facts used in Theorem~\ref{thm:circle-homology}, see
Hatcher~\cite{hatcher}.

%% file: sections/boundaries.tex
\section{Point convergence and the geometry of the Nash set}
\label{sec:boundaries}\label{ed:composition}
\subsection{Vanishing residuals and point convergence}
The geometry of the Nash set and the action of a discrete update on
that set determine when a vanishing residual suffices for point convergence.
Throughout this section $X$ is the compact strategy
polytope, $J:X\to[0,\infty)$ is continuous and $E=J^{-1}(0)$.
One may take $J$ to be maximum unilateral regret. For any trajectory,
$J(x)\to0$ if and only if $\operatorname{dist}(x,E)\to0$, by
compactness. Write $\omega(x)$ for its set of subsequential limits
at unbounded times.

\begin{theorem}[Point limits for trajectories with vanishing residual]\label{ed:residual-cycle}
Suppose $J$ tends to zero along a trajectory.
\begin{enumerate}[label=\textup{(\roman*)}]
\item For a continuous discrete successor $T$ and finite $E$,
$\omega(x)$ consists of a single periodic cycle of $T$ contained in
$E$. Thus, if the residual tends to zero from every initial profile,
all-start point convergence is equivalent to absence of nonconstant
periodic cycles in $E$. In particular it follows if $T$ fixes $E$.
\item For general compact $E$, $\omega(x)$ is connected if the
trajectory is continuous in time, or if the discrete successor is
continuous and fixes $E$. If every connected subset of $E$ is a
singleton, the trajectory converges to a point in $E$.
\item More generally, in the setting of \textup{(ii)}, let $Q:X\to
\mathbb R^m$ be a continuous observable with a limit along the trajectory.
If each fiber of $Q|_E$ has only singleton connected components, the
trajectory converges to one point of $E$.
\end{enumerate}
\end{theorem}
\begin{proof}
For a discrete orbit $x_k$, the nonempty compact set $K=\omega(x)$ lies
in $E$ and $T(K)=K$. Forward inclusion follows by continuity, and
a convergent subsequence of predecessors gives the reverse inclusion.
When $K$ is finite, $T$ permutes it. Choose $a_k\in K$ nearest to $x_k$;
then $d(x_k,a_k)\to0$. Uniform continuity gives
$d(Ta_k,a_{k+1})\to0$. Distinct points of $K$ have a positive
minimum separation when $|K|>1$, so eventually $a_{k+1}=T a_k$.
The tail labels lie on one cycle, and their accumulation points are
exactly $K$. A cycle of length greater than one obstructs convergence
when started on that cycle. This proves \textup{(i)}.

For a continuous-time trajectory, the closures of its tails form a
nested family of compact connected sets with intersection $K$.
For a discrete map fixing $E$ pointwise, $\|T(x_k)-x_k\|\to0$: the displacement
is continuous and vanishes on $E$. If $K$ were disconnected it could
be split into disjoint nonempty compact sets at positive distance.
The orbit eventually lies in the union of two separated neighborhoods
of those sets. Its vanishing steps would prevent visits to both
neighborhoods arbitrarily late. Thus $K$ is connected in both cases.
In \textup{(iii)}, $K\subset E\cap Q^{-1}(\lim Q(x))$ by continuity,
so $K$ is a singleton. A compact-space trajectory with a single
cluster point converges to it.
\end{proof}

For finite games $E$ is compact semialgebraic and has finitely many
connected components. Under the hypotheses of part~\textup{(ii)}, the trajectory approaches one component, even when that component contains a continuum.
The finite-target assertion covers regular games: all their equilibria
are isolated, and a compact set all of whose points are isolated is
finite. The minimum separation is a proof constant for the fixed game.
Consequently, when the Nash set is finite, a compact circuit for a continuous update fixing $E$ pointwise gives point convergence whenever regret tends to zero from every initial state.

The discrete cycle alternative occurs on a coordination table. Give two
binary players payoff one for agreement and zero for disagreement,
set $s=(p+q)/2$, $h(s)=3s^2-2s^3$, and write
$T(p,q)=(1-h(s),1-h(s))$. The two pure agreements and the mixed
midpoint are the Nash profiles. Since $h(1-s)=1-h(s)$ and
$h(s)-s=s(1-s)(2s-1)$, every orbit outside $s=1/2$ alternates
asymptotically between the pure agreements; the midpoint slice maps
to the midpoint. All residuals tend to zero, and the two pure
equilibria form a nonconstant cycle.

Here is one way to verify the tangential condition in part~\textup{(iii)}.
Suppose that on a tail $J_k\downarrow0$, and, for some $C>0$ and
$0\le\theta<1$, the updates at positive regret satisfy
\[
 \|Q(x_{k+1})-Q(x_k)\|
 \le C J_k^{-\theta}(J_k-J_{k+1}).
\]
If zero regret is reached, assume that the observable remains constant thereafter.
Each right side is bounded by
$C(J_k^{1-\theta}-J_{k+1}^{1-\theta})/(1-\theta)$, by integration on
$[J_{k+1},J_k]$. The observable has finite variation and converges.
In continuous time, assume that $J\circ x$ and $Q\circ x$ are locally
absolutely continuous on the tail, that $J\circ x$ decreases to zero,
and that $Q\circ x$ remains constant once zero regret is reached. If
$\|(Q\circ x)'\|\le C(J\circ x)^{-\theta}(-(J\circ x)')$ almost
everywhere while $J\circ x>0$, integration gives the same
finite-variation bound for the observable in part~\textup{(iii)}.

\begin{example}[A stationary Nash plane with persistent tangential motion]
\label{ed:spiral}
In a three-player binary game with action-one probabilities $(p,q,z)$
take the three pure payoff advantages to be $(z,z,-1)$, assigning
zero payoff to action zero. Their regrets are $z(1-p)$, $z(1-q)$
and $z$. Thus $J=z$ and $E=\{z=0\}$. Put
$w=(p-1/2)+\mathrm i(q-1/2)$,
$M=\max(|\operatorname{Re}w|,|\operatorname{Im}w|)$ and
$\psi=[1-4M]_+$. In complex notation the planar update and the update of $z$ are
\[
 w^+=(1+\mathrm i z\psi/2)w,\qquad z^+=z-z^2/2.
\]
This is a division-free rational circuit of constant size. For
$M\ge1/4$ the planar coordinates remain fixed. Otherwise their new
absolute centered coordinates are at most $(1+z/2)M<3/8$, which
ensures feasibility. When $z>0$, player one best responds at $p=1$ and player two at $q=1$. In either case the corresponding displacement is zero. Player three best responds at $z=0$,
where every coordinate is fixed. Under iteration and along the displacement flow, $J$ strictly decreases
at every positive-regret state and tends to zero from every start.

Take $w_0=1/16$ and $z_0=1/2$. In iteration,
$\sum_k z_k^2=2z_0$ by telescoping, whereas
$z_{k+1}^{-1}-z_k^{-1}=1/(2-z_k)\le1$ implies $\sum_k z_k=\infty$.
The radius is nondecreasing and
$|w_k|\le |w_0|\exp(\sum_j z_j^2/8)<1/8$. Thus $\psi\ge1/2$.
The phase increments $\arctan(z_k\psi/2)$ tend to zero
and have infinite sum. Every angle is approached along a subsequence:
take the first crossing of that angle plus $2\pi n$ and bound its
overshoot by the last increment. The cluster set is a positive-radius
circle in $E$. For the displacement flow the radius is constant,
$z(t)=z_0/(1+tz_0/2)$, and the angular velocity is
$z\psi/2\ge z/4$; the phase again makes infinitely many turns.
In discrete and continuous time the orbit accumulates on a circle of equilibria.

\end{example}

\begin{proposition}[Boundaries of the selected basins]\label{ed:boundary-filtration}
Let $X$ be compact, metric and connected. Suppose a continuous
successor $T$ has a Nash point limit $L(x)=\lim_k T^k x$ at every
$x$, and its set of attained limits $A=L(X)$ is finite.
The open interiors of the basins $B_a=L^{-1}(a)$ have dense union.
If $|A|\ge2$, their complement $D$ is nonempty, compact, nowhere
dense and forward invariant. Every orbit in $D$ converges to a fixed
Nash point in $D$. The assertion also holds for a continuous semiflow
with point limits.
\end{proposition}
\begin{proof}
For $|A|>1$ choose $\epsilon$ less than half its minimum separation.
The basin of $a$ equals
$\bigcup_{m\ge0}\bigcap_{k\ge m}\{x:d(T^kx,a)\le\epsilon\}$.
Each inner intersection is closed. In any nonempty relatively open
subset of $X$, these countably many closed pieces for all $a,m$ cover
that subset. The Baire category theorem on the open subset of the
compact metric space gives one such piece with nonempty relative
interior there. This proves density. A disjoint open cover by the
basins' interiors would contradict connectedness when at least two
limits occur (if all points are interior then each attained basin is
open). Hence $D\ne\varnothing$. Because $L\circ T=L$, the preimage
of an open subset of a single basin is open and in the same basin.
Thus $T$ sends $D$ into $D$; its compactness retains every limit of
such an orbit. Continuity gives $T(a)=a$ for every attained limit.
For a semiflow apply the basin argument to the time-one map, then
use $L\circ\phi_t=L$ for each $t\ge0$ to obtain full forward
invariance and stationarity of limit points. For a single attained
limit the density statement is immediate.
\end{proof}

There is also an elementary version allowing infinitely many
equilibria. If two or more distinct limits each attract a whole
relative neighborhood of themselves, let $U$ be the union of the
full basins of any chosen collection of at least two such limits.
Each basin is open: it is the union of the iterated preimages of
its attracting neighborhood, chosen open and contained in the basin.
Connectedness forces $K=X\setminus U$ to be a nonempty closed set.
Since $L\circ T=L$, $T^{-1}(K)=K$ and trajectories in $K$ must
converge to other Nash points. Every path joining two chosen basins
meets $K$. In particular a global extension of a local corrector
that attracts every one of finitely many equilibria is impossible
when it preserves their full attracting neighborhoods and there is more
than one equilibrium.

\subsection{A tangential correction on the same game}
\label{ed:repair-section}
In the displacement flow of Example~\ref{ed:spiral}, the planar component has angular speed
$z\psi/2$. An extra factor of $z$ makes the total tangential motion finite.
\begin{proposition}[A tangential update of finite total variation]\label{ed:tangential}
In the game and notation of Example~\ref{ed:spiral}, retain the update
$z^+=z-z^2/2$ and replace the planar update by
\[
                     w^+=(1+\mathrm i z^2\psi/2)w .
\]
The new successor has constant circuit size, leaves each current best responder's strategy fixed, and converges to a single Nash profile from
every real initial point under both iteration and the displacement
flow. Its regret trajectory agrees exactly with that of the example
under the same choice of discrete or continuous time.
\end{proposition}
\begin{proof}
Feasibility and stationarity of best responders' strategies follow from the bounds for the previous update, since $0\le z^2\le z\le1$. Write $C=\sup_X|w|$.
In iteration the planar step length is bounded by
$C z_k^2/2=C(z_k-z_{k+1})$. Thus for $j>k$,
$|w_j-w_k|\le C(z_k-z_j)$, and $w_k$ has a limit while $z_k\to0$.
For the displacement flow the integrand $|\dot w|$ is bounded
by $Cz^2/2=-C\dot z$. Integrating gives the same tail estimate.
The resulting point belongs to the Nash plane. Both rules give the
identical scalar regret $J=z$ and its identical recurrence or
differential equation.
\end{proof}
Multiplying the whole original continuous vector field by any bounded
continuous factor strictly positive off the Nash plane preserves its
winding orbit from $w_0=1/16$, $z_0=1/2$ whenever the rescaled vector
field retains local uniqueness along that trajectory.
Every finite segment of the old orbit is disjoint from the Nash plane,
so the factor there has a positive minimum and traversal takes finite
new time. The bounded factor prevents traversal of infinite old time
in finite new time. The two parametrizations therefore have the same
cluster circle. The ratio of tangential speed to normal speed is
bounded on $X\setminus E$ for the quadratic update and unbounded on the winding
orbit. For the initial conditions in Figure~\ref{ed:fig-tangent}, both
flows have radius $1/16$. Set $u=\log(1+t/4)$ and
$\psi_*(\theta)=1-\tfrac14\max\{|\cos\theta|,|\sin\theta|\}$.
The angles start at zero and satisfy
\[
 \frac{d\theta_{\rm lin}}{du}=\psi_*(\theta_{\rm lin}),\qquad
 \frac{d\theta_{\rm quad}}{du}
       =\tfrac12e^{-u}\psi_*(\theta_{\rm quad}).
\]
Since $3/4\le\psi_*\le1$, the linear rate gives
$\theta_{\rm lin}(u)\ge 3u/4$, and the quadratic rate gives
$\theta_{\rm quad}(u)\le(1-e^{-u})/2$.

\input{figures/tangential}

%% file: figures/tangential.tex
\begin{figure}[H]
\centering
\input{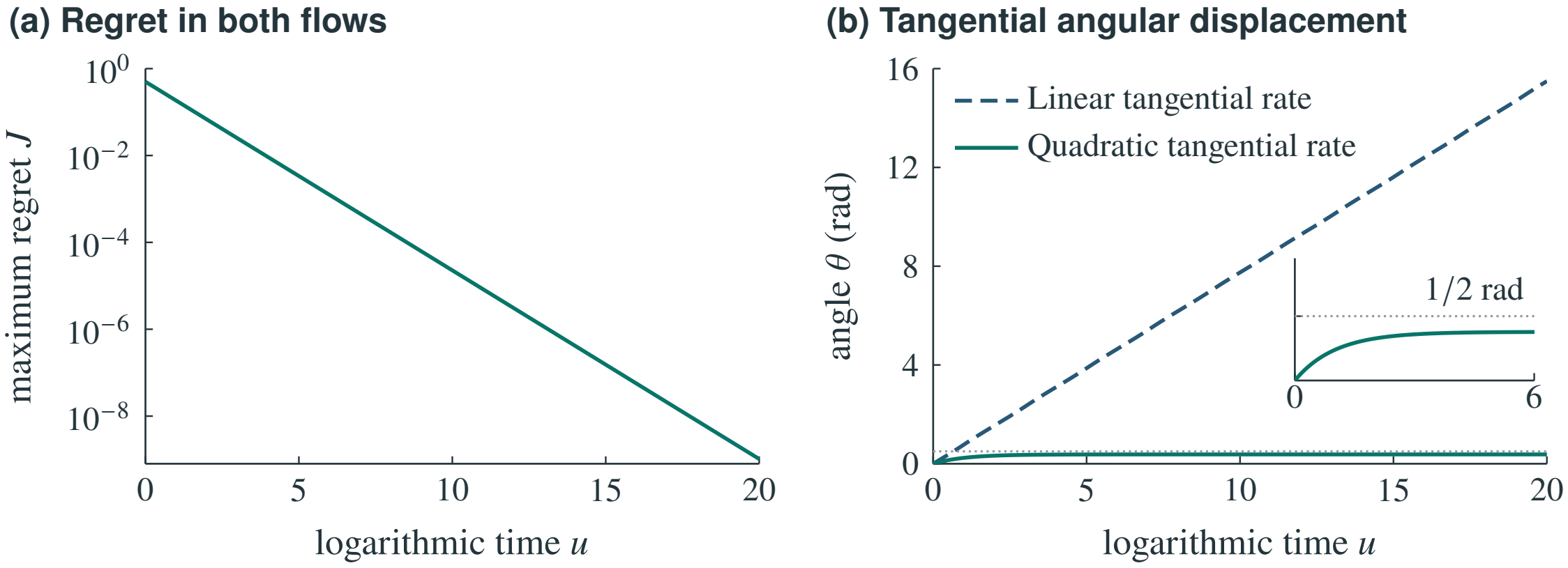}
\begin{tikzpicture}[
  heading/.style={font=\small\sffamily\bfseries,anchor=west,
    inner sep=0pt,text=pSevenInk}]
  \pgfplotsset{
    flow axis/.style={
      scale only axis,anchor=south west,
      width=5.82cm,height=3.75cm,
      axis lines*=left,axis line style={draw=pSevenInk,line width=.5pt},
      tick align=inside,tick style={draw=pSevenInk,line width=.45pt},
      major tick length=2pt,minor tick num=0,
      tick label style={font=\footnotesize,text=pSevenInk},
      label style={font=\small,text=pSevenInk},
      xlabel={logarithmic time $u$},xmin=0,xmax=20,
      xtick={0,5,10,15,20},scaled ticks=false,
      every axis plot/.append style={no marks,line join=round}
    },
    linear rate/.style={draw=pSevenBlue,line width=1.05pt,
      dash pattern=on 4.6pt off 2.3pt},
    quadratic rate/.style={draw=pSevenTeal,line width=1.05pt},
    angle bound/.style={draw=pSevenGray!80,line width=.6pt,densely dotted}
  }
  \node[heading] at (0,4.73) {(a) Regret in both flows};
  \node[heading] at (7.75,4.73) {(b) Tangential angular displacement};
  \begin{semilogyaxis}[
    flow axis,at={(1.30cm,.55cm)},
    ylabel={maximum regret $J$},
    ymin=8e-10,ymax=1,
    ytick={1,1e-2,1e-4,1e-6,1e-8},
    yticklabels={$10^0$,$10^{-2}$,$10^{-4}$,$10^{-6}$,$10^{-8}$}]
    \addplot[quadratic rate] table[x=u,y=regret] {\flowAngleData};
  \end{semilogyaxis}
  \begin{axis}[
    flow axis,at={(8.77cm,.55cm)},
    ylabel={angle $\theta$ (rad)},ymin=0,ymax=16,ytick={0,4,8,12,16},
    legend style={at={(.025,.985)},anchor=north west,draw=none,
      fill=none,font=\footnotesize,text=pSevenInk,inner sep=1pt,
      row sep=1pt},
    legend cell align=left]
    \addplot[linear rate] table[x=u,y=linear] {\flowAngleData};
    \addlegendentry{Linear tangential rate}
    \addplot[quadratic rate] table[x=u,y=quadratic] {\flowAngleData};
    \addlegendentry{Quadratic tangential rate}
    \addplot[angle bound,forget plot] coordinates {(0,.5) (20,.5)};
  \end{axis}

  \begin{axis}[
    flow axis,at={(12.20cm,1.34cm)},width=2.27cm,height=1.16cm,
    xmin=0,xmax=6,ymin=0,ymax=.95,
    xlabel={},xtick={0,6},xticklabels={$0$,$6$},
    ytick={.5},yticklabels={},
    tick label style={font=\footnotesize,text=pSevenInk,inner sep=1pt}]
    \addplot[angle bound] coordinates {(0,.5) (6,.5)};
    \coordinate (inset-bound) at (axis cs:5.9,.53);
    \addplot[quadratic rate] table[x=u,y=quadratic] {\flowAngleData};
  \end{axis}
  \node[anchor=south east,inner sep=1.5pt,font=\footnotesize,text=pSevenInk]
    at (inset-bound) {$1/2$ rad};
\padfigurebounds
\end{tikzpicture}
\caption{Displacement flows from $(w_0,z_0)=(1/16,1/2)$ in logarithmic time
$u=\log(1+t/4)$. In (a), both flows have maximum unilateral regret
$J=z=\tfrac12e^{-u}$. In (b), the angular displacement grows without bound
for the linear tangential rate. The dotted line marks the $1/2$-radian
upper bound for the quadratic rate. The inset enlarges that curve on $0\le u\le6$.
The angular curves integrate the scalar equations of
Example~\ref{ed:spiral} and Proposition~\ref{ed:tangential}.}
\label{ed:fig-tangent}
\end{figure}

%% file: references.tex
\begingroup\fontsize{9.5}{11.1}\selectfont
\setlength{\bibsep}{2pt}

\endgroup

%% file: main.bbl
\begin{thebibliography}{99}
\bibitem{abs}
H. Attouch, J. Bolte, and B. F. Svaiter.
Convergence of descent methods for semi-algebraic and tame problems:
proximal algorithms, forward--backward splitting, and regularized
Gauss--Seidel methods.
\emph{Mathematical Programming} 137 (2013), 91--129.
\url{https://doi.org/10.1007/s10107-011-0484-9}.

\bibitem{basu}
S. Basu. Algorithms in real algebraic geometry: A survey.
\emph{Panoramas et Synthèses} 51 (2017), 107--153.
\href{https://smf.emath.fr/node/44883}{Société Mathématique de France}.

\bibitem{basu-mohammad2024}
S. Basu and A. Mohammad-Nezhad.
Improved effective \L{}ojasiewicz inequality and applications.
\emph{Forum of Mathematics, Sigma} 12 (2024), e115.
\url{https://doi.org/10.1017/fms.2024.66}.

\bibitem{bpr}
S. Basu, R. Pollack, and M.-F. Roy.
\emph{Algorithms in Real Algebraic Geometry}, second edition.
Springer, 2006.
\url{https://doi.org/10.1007/3-540-33099-2}.

\bibitem{bpp}
O. Biggar, C. H. Papadimitriou, and G. Piliouras.
On the complexity of learning Nash equilibria.
\href{https://focs.computer.org/2026/accepted-papers/}{FOCS 2026}.
Numbering follows \href{https://arxiv.org/abs/2602.16016v2}{arXiv:2602.16016v2},
15 April 2026.

\bibitem{bbkt}
V. D. Blondel, O. Bournez, P. Koiran, and J. N. Tsitsiklis.
The stability of saturated linear dynamical systems is undecidable.
\emph{Journal of Computer and System Sciences} 62 (2001), 442--462.
\url{https://doi.org/10.1006/jcss.2000.1737}.

\bibitem{bgp}
O. Bournez, D. S. Gra\c ca, and A. Pouly.
Polynomial time corresponds to solutions of polynomial ordinary
differential equations of polynomial length.
\emph{Journal of the ACM} 64(6) (2017), Article 38.
\url{https://doi.org/10.1145/3127496}.

\bibitem{cdt}
X. Chen, X. Deng, and S.-H. Teng.
Settling the complexity of computing two-player Nash equilibria.
\emph{Journal of the ACM} 56(3) (2009), Article 14.
\url{https://doi.org/10.1145/1516512.1516516}.

\bibitem{dgp}
C. Daskalakis, P. W. Goldberg, and C. H. Papadimitriou.
The complexity of computing a Nash equilibrium.
\emph{SIAM Journal on Computing} 39(1) (2009), 195--259.
\url{https://doi.org/10.1137/070699652}.

\bibitem{ey}
K. Etessami and M. Yannakakis.
On the complexity of Nash equilibria and other fixed points.
\emph{SIAM Journal on Computing} 39(6) (2010), 2531--2597.
\url{https://doi.org/10.1137/080720826}.

\bibitem{germano}
F. Germano and G. Lugosi.
Global Nash convergence of Foster and Young's regret testing.
\emph{Games and Economic Behavior} 60(1) (2007), 135--154.
\url{https://doi.org/10.1016/j.geb.2006.06.001}.

\bibitem{gps}
P. W. Goldberg, C. H. Papadimitriou, and R. Savani.
The complexity of the homotopy method, equilibrium selection, and
Lemke--Howson solutions.
\emph{ACM Transactions on Economics and Computation} 1(2) (2013), Article 9.
\url{https://doi.org/10.1145/2465769.2465774}.

\bibitem{gw}
S. Govindan and R. Wilson.
A global Newton method to compute Nash equilibria.
\emph{Journal of Economic Theory} 110(1) (2003), 65--86.
\url{https://doi.org/10.1016/S0022-0531(03)00005-X}.

\bibitem{gls}
M. Gr\"otschel, L. Lov\'asz, and A. Schrijver.
\emph{Geometric Algorithms and Combinatorial Optimization}.
Springer, 1988, Chapter 6.

\bibitem{hart03}
S. Hart and A. Mas-Colell.
Uncoupled dynamics do not lead to Nash equilibrium.
\emph{American Economic Review} 93(5) (2003), 1830--1836.
\url{https://doi.org/10.1257/000282803322655581}.

\bibitem{hart06}
S. Hart and A. Mas-Colell.
Stochastic uncoupled dynamics and Nash equilibrium.
\emph{Games and Economic Behavior} 57 (2006), 286--303.
\url{https://math.huji.ac.il/hart/papers/uncoupl-st.pdf}.

\bibitem{hatcher}
A. Hatcher. \href{https://pi.math.cornell.edu/~hatcher/AT/AT.pdf}{\emph{Algebraic Topology}}.
Cambridge University Press, 2002, Sections 1.1 and 2.1.

\bibitem{hpv}
M. D. Hirsch, C. H. Papadimitriou, and S. A. Vavasis.
Exponential lower bounds for finding Brouwer fix points.
\emph{Journal of Complexity} 5(4) (1989), 379--416.
\url{https://doi.org/10.1016/0885-064X(89)90017-4}.

\bibitem{ko}
K.-I. Ko and H. Friedman.
Computational complexity of real functions.
\emph{Theoretical Computer Science} 20 (1982), 323--352.
\url{https://doi.org/10.1016/S0304-3975(82)80003-0}.

\bibitem{kcg}
P. Koiran, M. Cosnard, and M. Garzon.
Computability with low-dimensional dynamical systems.
\emph{Theoretical Computer Science} 132 (1994), 113--128.
\url{https://doi.org/10.1016/0304-3975(94)90229-1}.

\bibitem{mpps-long}
J. Milionis, C. H. Papadimitriou, G. Piliouras, and K. Spendlove.
Nash, Conley, and computation: impossibility and incompleteness in game dynamics.
\href{https://arxiv.org/abs/2203.14129}{arXiv:2203.14129}, 2022.

\bibitem{mpps}
J. Milionis, C. H. Papadimitriou, G. Piliouras, and K. Spendlove.
An impossibility theorem in game dynamics.
\emph{Proceedings of the National Academy of Sciences USA} 120(41)
(2023), e2305349120.
\url{https://doi.org/10.1073/pnas.2305349120}.

\bibitem{moore}
C. Moore. Generalized shifts: unpredictability and undecidability in dynamical systems.
\emph{Nonlinearity} 4 (1991), 199--230.
\url{https://doi.org/10.1088/0951-7715/4/2/002}.

\bibitem{svs}
R. Savani and B. von Stengel. Hard-to-solve bimatrix games.
\emph{Econometrica} 74(2) (2006), 397--429.
\url{https://doi.org/10.1111/j.1468-0262.2006.00667.x}.

\bibitem{toonsi23}
S. A. Toonsi and J. S. Shamma.
\href{https://proceedings.neurips.cc/paper_files/paper/2023/file/605e02ae04cba1ebf6a08206299e76b9-Paper-Conference.pdf}{Higher-order uncoupled dynamics do not lead to Nash equilibrium---except
when they do}.
\emph{Advances in Neural Information Processing Systems} 36 (2023).

\bibitem{pse}
Q. Wang. Dynamics of Protected State Evolution.
\href{https://arxiv.org/abs/2611.25541v1}{arXiv:2611.25541v1}, 2026.
\end{thebibliography}
